\documentclass[12pt]{article}

\newenvironment{keywords}{\begin{center} Keywords:}{\end{center}}

\usepackage{amssymb, amsmath, amsfonts}
\usepackage{mathtools}
\usepackage{ulem}
\usepackage{graphicx}
\usepackage{setspace} 
\usepackage{rotating}
\usepackage[utf8]{inputenc}
\usepackage{cancel}
\usepackage[authoryear]{natbib}
\usepackage{array, epsfig, fancyheadings, rotating}
\usepackage{caption}
\usepackage{verbatim}
\usepackage{caption}
\usepackage{lineno}
\usepackage{subcaption}
\usepackage{hyperref}
\usepackage{mathrsfs}
\usepackage{titling}
\newcommand{\cP}{\mathbb{P}}
\usepackage{booktabs}
\usepackage{multirow}
\usepackage{threeparttable}
\usepackage{adjustbox}
\usepackage[dvipsnames]{xcolor}
\usepackage{amsthm}
\usepackage{lscape}
\usepackage{afterpage}
\usepackage{enumitem}
\usepackage{algorithm}
\usepackage{algpseudocode}
\usepackage{authblk}
\usepackage{geometry}
\usepackage{arydshln}
\hypersetup{
  colorlinks=true,
  linkcolor=blue,
  urlcolor=blue,
  citecolor=blue,
}

\theoremstyle{plain}
\newtheorem{theorem}{Theorem}[section]

\newtheorem{proposition}[theorem]{Proposition}

\theoremstyle{definition}
\newtheorem{problem}{Problem}

\newtheorem{remark}{Remark}

\newcommand{\bI}{\mathbf{I}}

\newcommand{\bX}{\mathbf{X}}
\newcommand{\bY}{\mathbf{Y}}

\newcommand{\bq}{\mathbf{q}}

\newcommand{\bu}{\mathbf{u}}

\newcommand{\bx}{\mathbf{x}}
\newcommand{\by}{\mathbf{y}}
\newcommand{\bz}{\mathbf{z}}
\newcommand{\zero}{\mathbf{0}}

\newcommand{\sA}{\mathcal{A}}

\newcommand{\sC}{\mathcal{C}}

\newcommand{\sF}{\mathcal{F}}

\newcommand{\sH}{\mathcal{H}}

\newcommand{\sS}{\mathcal{S}}

\newcommand{\sX}{\mathcal{X}}
\newcommand{\sY}{\mathcal{Y}}

\newcommand{\bbB}{\mathbb{B}}

\newcommand{\bbP}{\mathbb{P}}
\newcommand{\bbQ}{\mathbb{Q}}
\newcommand{\bbR}{\mathbb{R}}

\newcommand{\E}{\mathbb{E}}
\newcommand{\Var}{\text{Var}}

\newcommand{\tp}{\text{T}}

\newcommand{\balpha}{\boldsymbol{\alpha}}

\newcommand{\bmu}{\boldsymbol{\mu}}

\newcommand{\btau}{\boldsymbol{\tau}}

\newcommand{\bSigma}{\boldsymbol{\Sigma}}

\newcommand{\bDelta}{\boldsymbol{\Delta}}

\newcommand{\bOmega}{\boldsymbol{\Omega}}

\newcommand{\bPsi}{\boldsymbol{\Psi}}

\newcommand{\DDD}{\text{DDD}}
\newcommand{\KS}{\text{KS}}
\newcommand{\CvM}{\text{CvM}}

\newcommand{\Op}{O_p}\newcommand{\Dmap}{\mathcal D}
\newcommand{\Tspace}{\mathbb T}
\newcommand{\norm}[1]{\left\lVert#1\right\rVert}
\newcommand{\abs}[1]{\left\lvert#1\right\rvert}
\newcommand{\ind}{\mathbf 1}

\title{\vspace{-2em}
  \Large Inspecting discrepancy between multivariate distributions using half-space depth-based information criteria
  \vspace{-0.6em}
}

\author[1]{Pratim Guha Niyogi%
  \thanks{\texttt{pguhaniyogi@umc.edu}}}

\author[2]{Subhra Sankar Dhar%
  \thanks{\texttt{subhra@iitk.ac.in}}%
  \thanks{The second author acknowledges financial support under core research grant CRG/2022/001489, Government of India.
  }}

\affil[1]{Department of Data Science, University of Mississippi Medical Center, Jackson, MS, USA}
\affil[2]{Department of Statistics and Data Science, Indian Institute of Technology, Kanpur, India}

\date{\vspace{-1.5em}}

\begin{document}

\maketitle

\vspace{-1.0cm}

\begin{abstract}
This article investigates whether a multivariate distribution differs from a specified distribution and tests the equality of two multivariate distributions using the graphical tool-kit based on half-space depth. While the exact computation of half-space depth becomes computationally challenging as the dimension increases, random half-space depth provides a computationally feasible approximation in higher-dimensional settings. We propose a graphical toolkit based on half-space depth discrepancies, providing a two-dimensional representation regardless of the dimension of the data. Motivated by the interpretability of the proposed graphical toolkit, we develop corresponding test statistics for goodness-of-fit and two-sample testing problems. We establish the consistency of the proposed tests under appropriate regularity conditions. Moreover, we investigate the asymptotic distributions of the test statistics under contiguous/local alternatives, enabling the evaluation of their asymptotic power. Simulation studies demonstrate that the proposed tests outperform several existing methods in certain distributional settings, while also highlighting differences in their performance across alternatives. We further investigate the robustness of the proposed methodology and illustrate the practical utility of the graphical toolkit and statistical tests through applications to two benchmark real-world datasets.
\end{abstract}


\section{Introduction}

In many scientific investigations, data are collected on multiple variables, motivating the development of statistical methods for visualizing and comparing multivariate distributions. In this context, goodness-of-fit testing is important for assessing whether an observed sample is consistent with a specified multivariate distribution, an assumption frequently encountered in statistical analysis. Similarly, two-sample testing is concerned with determining whether two independent samples arise from the same underlying distribution. Alongside formal hypothesis testing, graphical diagnostics can provide useful insights into the nature and magnitude of distributional differences. These problems arise in a wide range of applications. For instance, in studies of human physical activity patterns, a double Pareto distribution has been used to characterize the distributions of activity and rest periods, motivating the need for goodness-of-fit assessment \citep{paraschiv2013unraveling}. In psychology, comparisons of maternal and infant sleep patterns in relation to maternal depression provide examples of distributional comparison problems \citep{newland2016goodness}.

Let $\sX=\{\bX_1,\ldots,\bX_n\}$ denote a random sample of independent and identically distributed observations from an unknown distribution $F$ on $\bbR^d$, where $d\geq 1$. Given a specified distribution $F_0$, the multivariate goodness-of-fit problem is to test $H_0:F=F_0$ against $H_1:F\neq F_0$. The dimension $d$ is allowed to be arbitrary but finite, although the computational and theoretical properties of the proposed procedures may depend on its magnitude relative to the sample size. For the two-sample problem, let $\sX=\{\bX_1,\ldots,\bX_n\}$ and $\sY=\{\bY_1,\ldots,\bY_m\}$ be two independent random samples from unknown distributions $F$ and $G$, respectively, on $\bbR^d$. The objective is to test $H_0:F=G$ against $H_1:F\neq G$. For $d=1$, classical procedures for these problems include the Kolmogorov--Smirnov (KS) \citep{daniel1990kolmogorov}, Cram\'er--von Mises (CvM) \citep{anderson1962distribution}, and Anderson--Darling (AD) \citep{anderson1952asymptotic} tests. Graphical approaches, including quantile--quantile plots, have also been widely used to assess distributional agreement \citep{gnanadesikan2011methods,chambers2018graphical}. Related graphical tools, such as Lorenz curves, are useful for comparing particular distributional features \citep{lorenz1905methods}.

For $d>1$, several extensions and alternative testing procedures have been developed. These include multivariate versions of the AD and CvM tests \citep{paulson1987some,koziol1982class}, as well as the Doornik--Hansen (DH), Henze--Zirkler (HZ), and Royston tests for multivariate normality \citep{doornik2008omnibus,henze1990class,royston1992approximating}. Other approaches include $\chi^2$-type procedures, such as the Dzhaparidze--Nikulin test \citep{dzaparidze1975modification}. Graphical methods for comparing multivariate distributions have also been investigated; see, for example, \citet{dhar2014comparison}. These developments motivate further investigation of methods that combine interpretable graphical diagnostics with formal statistical tests.

In this article, we investigate multivariate goodness-of-fit and two-sample testing problems using statistical data depth, a notion of centrality that provides a center-outward ordering of multivariate observations \citep{tukey1975mathematics,liu1999multivariate}. Specifically, we introduce a data-depth discrepancy (DDD) function defined as the pointwise difference between two half-space depth functions. The discrepancy provides a graphical representation of differences in the centrality structure of two distributions and forms the basis for corresponding hypothesis tests. In particular, we consider KS-type and CvM-type statistics based on the supremum norm and integrated squared difference of the depth functions, respectively. Under conditions ensuring that half-space depth characterizes the distributions under consideration, a nonzero population depth discrepancy can distinguish the null hypothesis from the alternative. However, half-space depth does not characterize arbitrary multivariate distributions without additional assumptions \citep{nagy2021characterize}. We therefore distinguish the distributional characterization properties of exact half-space depth from the computational approximation obtained using finitely many random projection directions. The latter is used in our numerical implementation, and its approximation properties are relevant to the statistical validity of the proposed procedures.

\subsection{Contributions}\label{cont}

This article develops a framework for multivariate distributional comparison based on Tukey's half-space depth \citep{tukey1975mathematics}. Half-space depth provides a nonparametric description of the centrality structure of a distribution and, under suitable conditions, characterizes the underlying probability distribution. Its empirical counterpart can be computed or approximated using available statistical software, including implementations in R \citep{R}. Although exact computation becomes increasingly demanding as the dimension grows \citep{dyckerhoff2016exact}, random-projection approximations offer a computationally attractive alternative \citep{cuesta2008random,nagy2020uniform}. Motivated by these properties, we construct KS-type and CvM-type testing procedures based on differences between half-space depth functions for multivariate goodness-of-fit and two-sample problems. The main contributions are summarized as follows.

\begin{itemize}
    \item First, we introduce a data-depth discrepancy (DDD) function based on the pointwise difference between half-space depth functions. This discrepancy provides a measure of differences in the centrality structure of multivariate distributions and serves as the basis for graphical diagnostics and statistical testing.

    \item Second, we develop half-space depth-based KS-type and CvM-type test statistics for both multivariate goodness-of-fit and two-sample testing problems. These statistics quantify distributional discrepancies through the supremum norm and integrated squared difference of the corresponding depth functions, respectively.

    \item Third, we provide a unified framework for comparing multivariate distributions without restricting attention to a particular parametric family, subject to the conditions required for distributional characterization and statistical validity. For computational implementation, we employ random half-space depth, which approximates half-space depth using finitely many randomly selected projection directions.

    \item Fourth, we investigate the asymptotic properties of the proposed testing procedures, including their consistency under appropriate regularity and distributional separation conditions. We also study their behavior under contiguous alternatives and derive asymptotic local power expressions based on the corresponding limiting depth processes.

    \item Fifth, we propose a graphical diagnostic based on DDD that represents multivariate distributional discrepancies in a two-dimensional plot, irrespective of the dimension of the original observations. The graphical representation facilitates the examination of departures from the hypothesized distribution or differences between two sample distributions.

    \item Sixth, the proposed depth-based framework has potential applications in machine learning problems involving distributional comparison, including out-of-distribution detection. Half-space depth is closely related to robust multivariate location estimation; for example, the half-space median possesses established breakdown-point properties \citep{donoho1992breakdown}. Although robustness properties of a depth-based location estimator do not directly imply robustness of the proposed testing procedures, the depth-based construction motivates the investigation of their behavior under contamination and heavy-tailed distributions. We examine such settings in the numerical studies and illustrate the graphical approach using the \textit{gilgais} dataset in Section \ref{gilgais}.

    \item Finally, we investigate the use of random half-space depth for computational implementation in moderate- and higher-dimensional settings \citep{cuesta2008random}. The accuracy of this approximation depends on the number of projection directions and the underlying distributional structure, and uniform convergence results have been studied by \citet{nagy2020uniform}. We distinguish the statistical properties of exact-depth procedures from those of their random-projection approximations and examine the effect of the latter on the proposed testing procedures.
\end{itemize}

\subsection{Notation}
Throughout in this article, for a probability measure $Q$ and a measurable function $f:\bbR^d\to\bbR$, we define $\|f\|_{L^2(Q)}
=\left(\int_{\bbR^d}|f(\bx)|^2\,dQ(\bx)\right)^{1/2}$,
$\|f\|_{L^\infty(Q)}
=\operatorname*{ess\,sup}_{\bx\sim Q}|f(\bx)|.$ 
We also write $\|f\|_\infty=\sup_{\bx\in\bbR^d}|f(\bx)|.$ 
In addition, we define $H\ll F$ to denote that the probability measure $H$ is absolutely continuous with respect to $F$, i.e., $F(A)=0$ implies $H(A)=0$ for every measurable set $A$. We use $\Rightarrow$ and $\xrightarrow{P}$ to denote convergence in distribution and convergence in probability, respectively. When the underlying probability measure varies with the sample size, $Z_n\xRightarrow[\bbP_n]{}Z$ denotes convergence in distribution of $Z_n$ under $\bbP_n$ to the distribution of $Z$.

\subsection{Organization}

The remainder of the paper is organized as follows. Section \ref{sec:depth} reviews the fundamental concepts of statistical data depth, with particular emphasis on Tukey's half-space depth. Section \ref{sec:method} introduces the proposed DDD framework, its graphical representation, and the associated goodness-of-fit and two-sample testing procedures. Section \ref{sec:technical} investigates the theoretical properties of the proposed methods, including consistency and asymptotic behavior under contiguous alternatives. Section \ref{sec:simulation} evaluates the finite-sample performance of the proposed tests through simulation studies. Section \ref{sec:real-data} illustrates their practical applicability using benchmark real-world datasets. Finally, Section \ref{sec:conclusion} concludes the paper with a discussion of the findings and potential directions for future research. Technical details and mathematical proofs are provided in the appendix. The code used for the numerical studies is available upon request.

\section{Some preliminaries}
\label{sec:depth}

For a given multivariate dataset $\sX=\{\bX_1,\ldots,\bX_n\}$, statistical data depth provides a measure of the centrality of a point $\bx\in\bbR^d$ relative to the distribution of the observations. In particular, the depth function $D_{\sX}(\bx)$ quantifies the relative centrality of $\bx$ with respect to the observed data cloud. Mathematically, a statistical depth function is a nonnegative and bounded mapping $D:\bbR^d\times\sF\rightarrow\bbR$, where $\sF$ denotes the class of probability distributions on $\bbR^d$, satisfying additional properties associated with multivariate centrality. Among the various notions of statistical depth, Tukey's half-space depth is particularly useful because it does not require moment assumptions and characterizes certain classes of probability distributions under appropriate conditions.

Let $F$ be a probability distribution on $\bbR^d$, where $d\geq 1$, and let $\sH$ denote the collection of all closed half-spaces in $\bbR^d$. Tukey's half-space depth of a point $\bx\in\bbR^d$ with respect to $F$ is defined as
\begin{equation}
    D_F(\bx)=\inf\{F(H):H\in\sH,\ \bx\in H\}.
\end{equation}
Equivalently, let $\sS^{d-1}=\{\bu\in\bbR^d:\|\bu\|=1\}$ denote the unit sphere in $\bbR^d$. For $\bu\in\sS^{d-1}$ and $\bx\in\bbR^d$, consider the closed half-space $H[\bx,\bu]=\{\by\in\bbR^d:\bu^{\tp}\by\geq\bu^{\tp}\bx\}.$
Then the population half-space depth can be expressed as $D_F(\bx)=\inf_{\bu\in\sS^{d-1}}F(H[\bx,\bu]).$

For a random sample $\sX=\{\bX_1,\ldots,\bX_n\}$ from $F$, let $\widehat F_n$ denote the empirical distribution. The empirical half-space depth, denoted by $D_{\sX}(\bx)$, is obtained by replacing $F$ with $\widehat F_n$, giving $D_{\sX}(\bx)
=\inf_{\bu\in\sS^{d-1}}\frac{1}{n}
\sum_{i=1}^{n}
\mathbf{1}\{\bu^{\tp}\bX_i\geq\bu^{\tp}\bx\}.$
In the univariate case ($d=1$), the population half-space depth reduces to $D_F(x)=\min\{F(x),1-F(x^-)\},$
where $F(x^-)=\lim_{t\uparrow x}F(t)$. For continuous distributions, this simplifies to $D_F(x)=\min\{F(x),1-F(x)\}$. Similarly, the empirical half-space depth is $D_{\sX}(x)=
\min\{\widehat F_n(x),1-\widehat F_n(x^-)\}.$ Consequently, in the univariate setting, half-space depth attains its maximum at the median set and decreases as the evaluation point moves away from this set.

The exact computation of empirical half-space depth requires optimization over all directions in $\sS^{d-1}$, which can become computationally demanding as the dimension increases. To address this difficulty, we consider random half-space depth, which approximates half-space depth using a finite collection of randomly selected projection directions \citep{cuesta2008random}. Let $\mathcal U_k=\{\bu_1,\ldots,\bu_k\}$ consist of $k$ independently generated directions from the uniform distribution on $\sS^{d-1}$. The random half-space depth of $\bx$ with respect to $F$ is defined as
\begin{equation}
D_{F,k}(\bx)
=
\min_{1\leq j\leq k}
\min\left\{
F_{\bu_j}(\bu_j^{\tp}\bx),
1-F_{\bu_j}((\bu_j^{\tp}\bx)^-)
\right\},
\end{equation}
where $F_{\bu_j}$ denotes the cumulative distribution function of the univariate projection $\bu_j^{\tp}\bX$, with $\bX\sim F$. Its empirical counterpart is $D_{\sX,k}(\bx)
=
\min_{1\leq j\leq k}
\min\left\{
\widehat F_{n,\bu_j}(\bu_j^{\tp}\bx),
1-\widehat F_{n,\bu_j}((\bu_j^{\tp}\bx)^-)
\right\},$
where $\widehat F_{n,\bu_j}$ is the empirical distribution function of the projected observations $\bu_j^{\tp}\bX_1,\ldots,\bu_j^{\tp}\bX_n$. For a fixed collection of projection directions, the random depth provides a finite-direction approximation to the exact half-space depth. Its accuracy depends on the number and selection of projection directions, as well as the underlying distribution and dimension. The statistical implications of this approximation for the proposed testing procedures are discussed in subsequent sections.

\section{Data-depth discrepancy and associated statistical tests}
\label{sec:method}

\subsection{Data-depth discrepancy (DDD)}
\label{subsec:ddd}

Our goal is to develop statistical tests for the following multivariate distributional comparison problems.

\begin{problem}[One-sample/Multivariate goodness-of-fit problem]
\label{problem:one-sample}
Let $\bX=(X_1,\ldots,X_d)^{\tp}$ be a $d$-dimensional random vector with distribution function $F$ on $\bbR^d$, where $d\geq 1$. Suppose that $F_0$ is a pre-specified distribution function. Given independent and identically distributed (i.i.d.) observations $\sX=\{\bX_1,\ldots,\bX_n\}$ from $F$, we aim to test $H_0:F=F_0$ against $H_1:F\neq F_0$.
\end{problem}

\begin{problem}[Two-sample multivariate problem]
\label{problem:two-sample}
Let $\bX=(X_1,\ldots,X_d)^{\tp}$ and $\bY=(Y_1,\ldots,Y_d)^{\tp}$ be random vectors with distribution functions $F$ and $G$, respectively, on $\bbR^d$, where $d\geq 1$. Given two independent random samples $\sX=\{\bX_1,\ldots,\bX_n\}$ and $\sY=\{\bY_1,\ldots,\bY_m\}$ from $F$ and $G$, respectively, we aim to test $H_0:F=G$ against $H_1:F\neq G$.
\end{problem}

To address these problems, we introduce the data-depth discrepancy (DDD) between two distributions $F$ and $G$ at a point $\bx\in\bbR^d$, defined as
\begin{equation}
\label{eq:ddd}
\DDD(\bx;F,G)=D_F(\bx)-D_G(\bx).
\end{equation}
The corresponding empirical discrepancy is obtained by replacing the population depth functions with their empirical counterparts. In particular, for the goodness-of-fit problem, we define $\DDD(\bx;\sX,F_0)=D_{\sX}(\bx)-D_{F_0}(\bx),$
whereas for the two-sample problem, $\DDD(\bx;\sX,\sY)=D_{\sX}(\bx)-D_{\sY}(\bx).$
The ability of DDD to distinguish two distributions depends on the characterization properties of the underlying depth function. Specifically, if half-space depth uniquely characterizes distributions within a class $\sF_0$, then, for any $F,G\in\sF_0$, 
\[
D_F(\bx)=D_G(\bx)\quad\text{for all }\bx\in\bbR^d
\quad\Longleftrightarrow\quad F=G.
\]
For $d=1$, half-space depth uniquely determines the underlying distribution. However, for $d>1$, the characterization property does not hold for arbitrary probability distributions, as demonstrated by \citet{nagy2021characterize}. The following proposition summarizes important classes of distributions for which characterization results are available.

\begin{proposition}
\label{proposition}
\citep{struyf1999halfspace,MR3973130,laketa2021reconstruction}
Let $P$ be a probability measure on $\bbR^d$, where $d>1$, and let $D_P$ denote its half-space depth function. The distribution $P$ is uniquely determined by $D_P$ if either of the following conditions holds:
\begin{enumerate}[label=(\alph*),nosep]
    \item $P$ is a finitely atomic probability measure, i.e., its support consists of finitely many points;
    \item all Dupin's floating bodies of $P$ exist at every level $\delta\in(0,\alpha^*(P))$, where $\alpha^*(P)=\sup_{\bx\in\bbR^d}D_P(\bx).$
\end{enumerate}
Here, the depth region at level $\delta>0$ is defined as $D_\delta(P)=\{\bx\in\bbR^d:D_P(\bx)\geq\delta\}.$ A Dupin's floating body at level $\delta$ is a nonempty, full-dimensional depth region $D_\delta(P)$ such that every supporting hyperplane cuts off probability mass exactly $\delta$ from $P$.
\end{proposition}


Motivated by the characterization property, we propose a graphical diagnostic that plots the empirical DDD values against the indices of the evaluation points, with the horizontal line at zero serving as a reference. Under the null hypothesis, the population discrepancy is identically zero, whereas systematic deviations from this reference line may indicate differences between the underlying distributions. The resulting graphical representation is two-dimensional regardless of the dimension of the original observations. Although the graphical diagnostic can be constructed using any depth function, its ability to distinguish distributions depends on the corresponding characterization properties. In our numerical implementation, we use random half-space depth, which approximates exact half-space depth using finitely many random projection directions. The accuracy of this approximation may affect the resulting discrepancies and their interpretation. Accordingly, the graphical diagnostic provides a descriptive assessment of distributional differences, while formal conclusions require appropriately calibrated statistical tests.

In the illustrative examples presented in the following subsections, DDD is evaluated at the observed sample points. Specifically, for the goodness-of-fit problem, we evaluate $\DDD(\bX_i;\sX,F_0)$ for $i=1,\ldots,n$, whereas for the two-sample problem, we evaluate $\DDD(\bx;\sX,\sY)$ at the pooled observations $\bx\in\sX\cup\sY$. Each discrepancy is plotted against its corresponding observation index, allowing departures from zero to be visually examined. Using the observed sample points provides a natural and computationally convenient choice of evaluation points, particularly for assessing discrepancies in regions represented by the data. Although DDD can also be evaluated at other suitably selected points, the choice of evaluation points may influence the graphical representation and its sensitivity to distributional differences.

\subsubsection{Illustration of graphical toolkit: Goodness-of-fit testing problem}

For a given sample $\sX=\{\bX_1,\ldots,\bX_n\}$ from an unknown distribution $F$, we consider the empirical data-depth discrepancy $\DDD_k(\bx;\sX,F_0)=D_{\sX,k}(\bx)-D_{F_0,k}(\bx),$ evaluated at the observed sample points, where random half-space depth is computed using a common set of $k$ randomly selected projection directions. This approximation reduces the computational burden associated with exact half-space depth. Under $F=F_0$, the population random-depth discrepancy is identically zero when the same projection directions are used, and the empirical discrepancies are expected to approach zero as the sample size increases under appropriate consistency conditions.

To illustrate the graphical approach, we consider three simulated datasets, each consisting of $n=100$ i.i.d.\ bivariate observations generated from (1) a standard normal distribution, (2) a standard Cauchy distribution, and (3) a standard Laplace distribution. In each case, the specified null family is bivariate normal with unknown mean vector $\bmu$ and covariance matrix $\bSigma$. These parameters are estimated using the sample mean vector and sample covariance matrix, respectively, and the observations are standardized using the corresponding estimates. For the Cauchy sample, this standardization is a numerical transformation based on the observed sample, since the population mean and covariance do not exist.

\begin{figure}
\centering
\subfloat[$\bX\sim\text{standard bivariate normal}$]{%
\resizebox*{0.3\textwidth}{!}{\includegraphics[width=\textwidth]{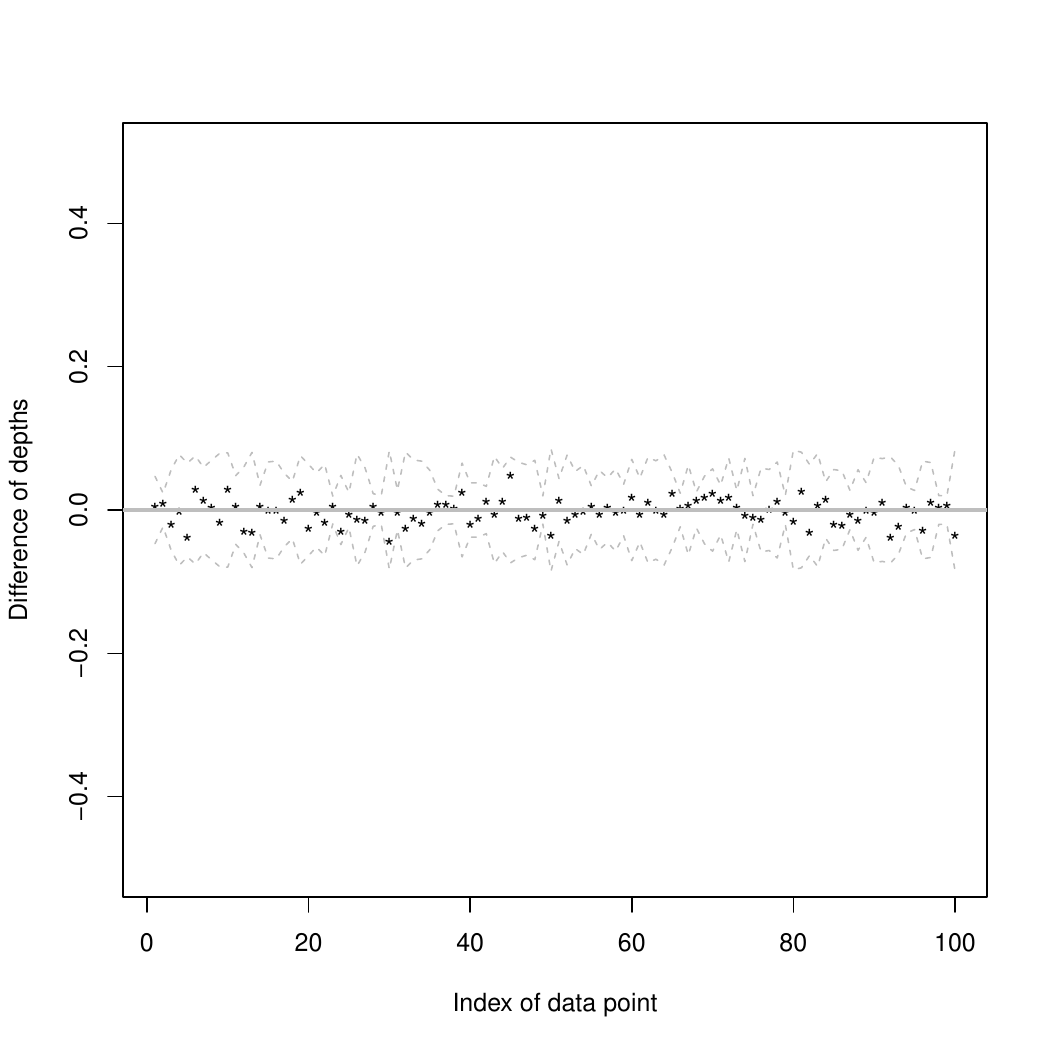}}
\label{fig:1normal}
}
\hfill
\subfloat[$\bX\sim\text{standard bivariate Cauchy}$]{%
\resizebox*{0.3\textwidth}{!}{\includegraphics[width=\textwidth]{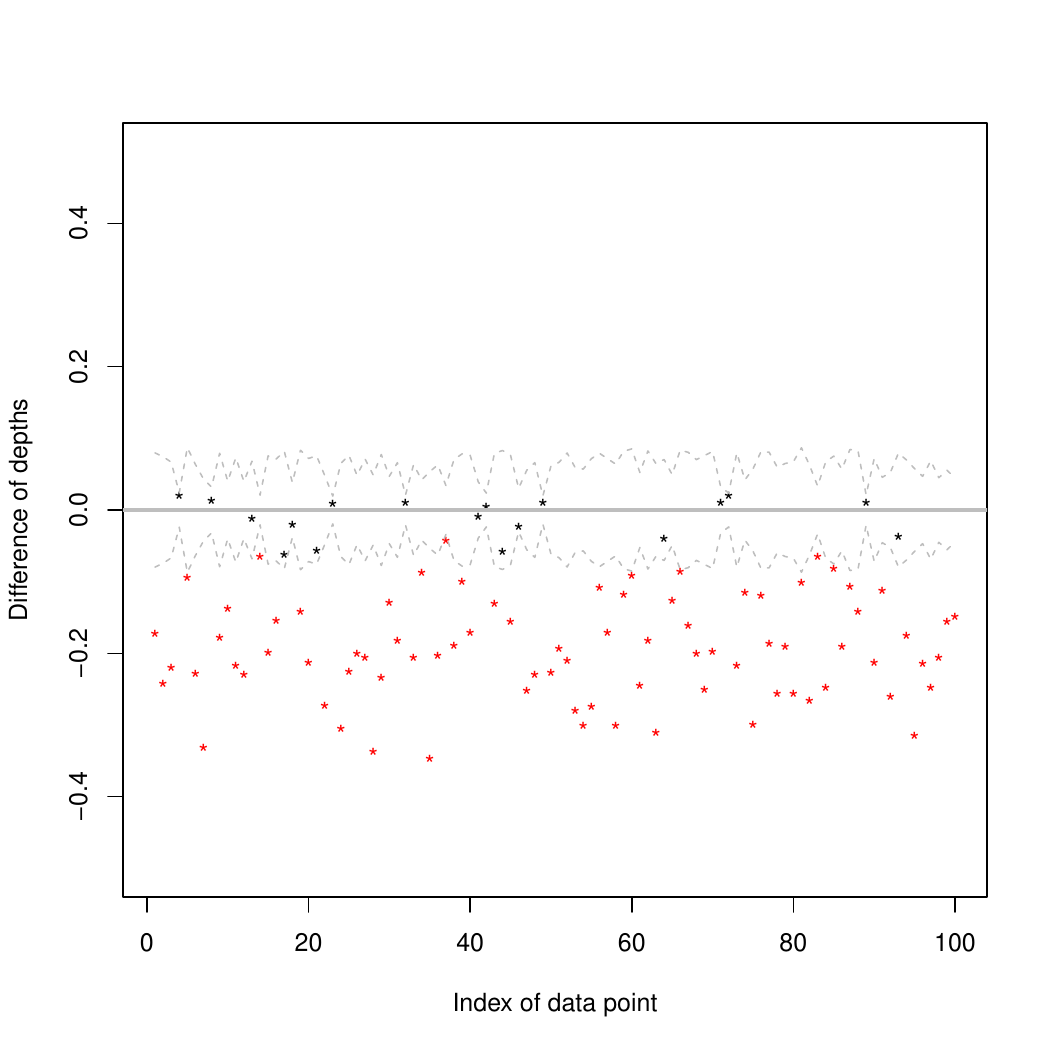}}
\label{fig:1cauchy}
}
\hfill
\subfloat[$\bX\sim\text{standard bivariate Laplace}$]{%
\resizebox*{0.3\textwidth}{!}{\includegraphics[width=\textwidth]{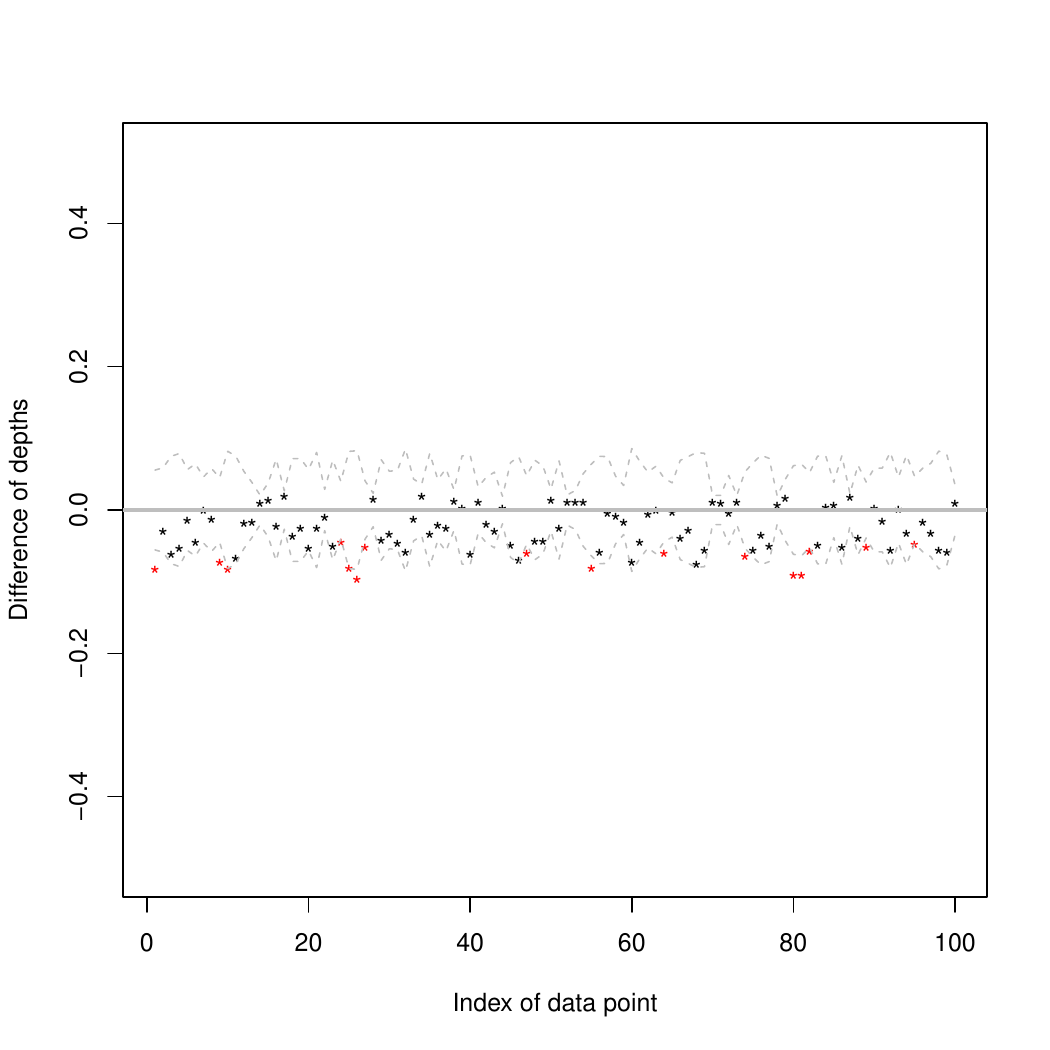}}
\label{fig:1laplace}
}
\caption{Data-depth discrepancy plots for the goodness-of-fit problem with a fitted bivariate normal distribution as the null model. The dotted gray curves represent descriptive two-standard-deviation reference bands, and points outside these bands are highlighted in red. The discrepancies are computed using random half-space depth.}
\label{fig:one-sample}
\end{figure}

The resulting DDD plots are presented in Figure \ref{fig:one-sample}. The dotted gray curves represent the two-standard-deviation reference bands used for graphical assessment, while points outside these bands are highlighted in red. These bands are intended as descriptive guides rather than formally calibrated confidence or rejection boundaries. In Figure \ref{fig:1normal}, the discrepancies are generally concentrated around zero, suggesting agreement with the specified normal model. In contrast, Figures \ref{fig:1cauchy} and \ref{fig:1laplace} exhibit more pronounced deviations from the horizontal reference line, indicating differences in depth structure relative to the fitted normal distribution. These examples illustrate the potential of the graphical diagnostic to reveal departures from the specified distribution, while formal assessment of goodness-of-fit requires the corresponding statistical test.

\subsubsection{Illustration of graphical toolkit: Two-sample testing problem}

For two independent samples $\sX=\{\bX_1,\ldots,\bX_n\}$ and $\sY=\{\bY_1,\ldots,\bY_m\}$ from distributions $F$ and $G$, respectively, we consider $\DDD_k(\bx;\sX,\sY)
=D_{\sX,k}(\bx)-D_{\sY,k}(\bx)$, $\bx\in\sX\cup\sY,$ where both empirical random half-space depth functions are evaluated using the same set of random projection directions. Under $F=G$, the corresponding population discrepancy is zero at every point, and the empirical discrepancies are expected to approach zero as both sample sizes increase under appropriate consistency conditions.

We consider two simulated examples, each involving independent samples of sizes $n=100$ and $m=50$. In the first example, the observations in $\sX$ are generated from a trivariate normal distribution $N_3(\mathbf{0},\bSigma)$, where $\bSigma=(\sigma_{ij})_{i,j=1}^3$ has unit diagonal entries and off-diagonal elements $\sigma_{12}=0.9$, $\sigma_{13}=0.2$, and $\sigma_{23}=0.5$. The observations in $\sY$ are generated from the standard trivariate normal distribution $N_3(\mathbf{0},\bI_3)$. Thus, the two distributions differ in their covariance structures while sharing the same mean vector.

In the second example, $\sX$ is generated from $N_3(\mathbf{0},\bI_3)$, whereas $\sY$ follows a trivariate skew-normal distribution \citep{azzalini1996multivariate} with density $f(\bx)=2\phi_3(\bx;\bOmega)
\Phi(\balpha^{\tp}\bx),$ where $\phi_3(\cdot;\bOmega)$ denotes the density of $N_3(\mathbf{0},\bOmega)$ and $\Phi$ denotes the standard univariate normal cumulative distribution function. The parameters are specified by $\balpha^{\tp}
=
\frac{\boldsymbol{\eta}^{\tp}\bPsi^{-1}\bDelta^{-1}}
{\sqrt{1+\boldsymbol{\eta}^{\tp}\bPsi^{-1}\boldsymbol{\eta}}}$, $
\bDelta=\operatorname{diag}
\left(\sqrt{1-\rho_1^2},\sqrt{1-\rho_2^2},
\sqrt{1-\rho_3^2}\right),$ $\boldsymbol{\eta}
=
\left(
\frac{\rho_1}{\sqrt{1-\rho_1^2}},
\frac{\rho_2}{\sqrt{1-\rho_2^2}},
\frac{\rho_3}{\sqrt{1-\rho_3^2}}
\right)^{\tp}$,
$\bOmega=\bDelta
(\bPsi+\boldsymbol{\eta}\boldsymbol{\eta}^{\tp})
\bDelta.
$
We set $\rho_1=\rho_2=\rho_3=0.9$ and $\bPsi=\bI_3$.

\begin{figure}
\centering
\subfloat[$\bX\sim N_3(\mathbf{0},\bSigma)$ and $\bY\sim N_3(\mathbf{0},\bI_3)$]{%
\resizebox*{0.40\textwidth}{!}{\includegraphics[width=\textwidth]{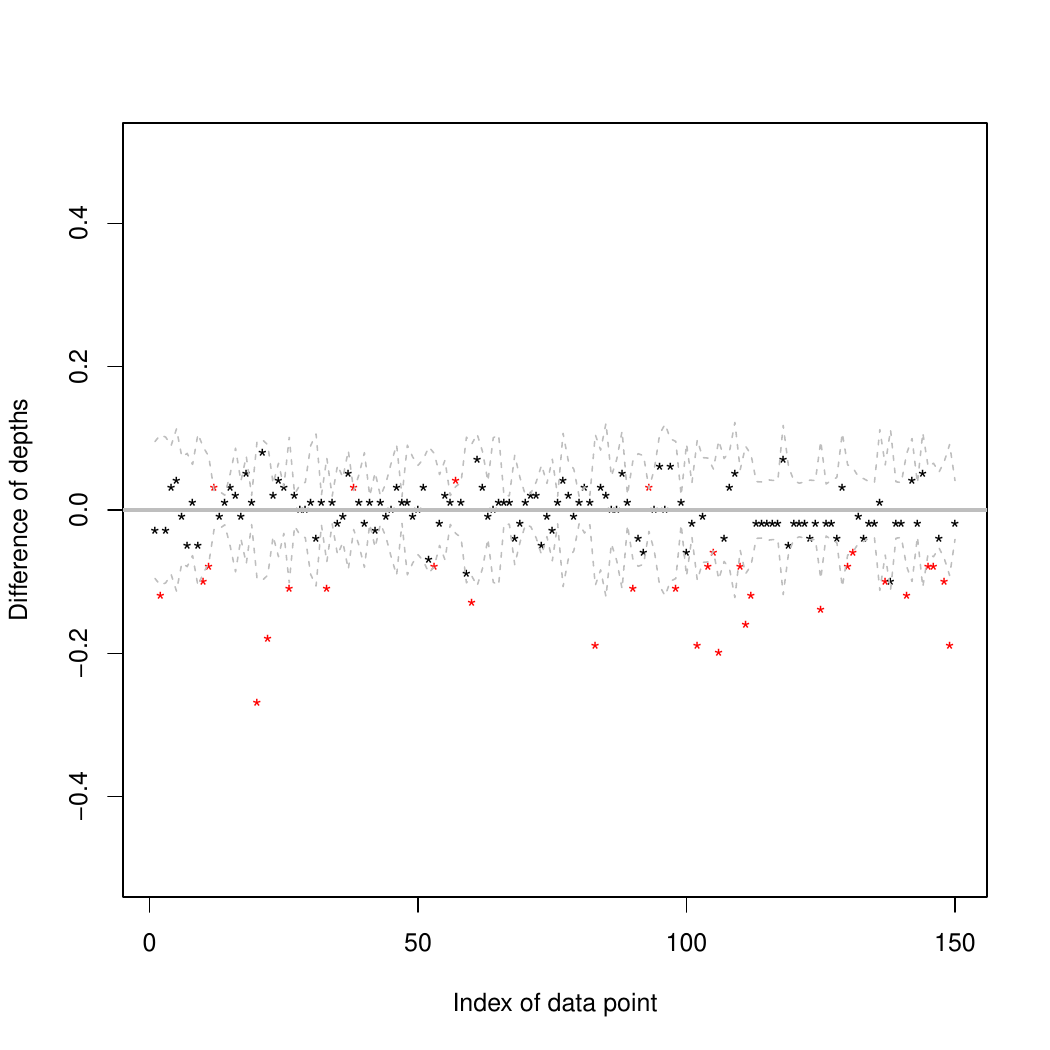}}}
\hfill
\subfloat[$\bX\sim N_3(\mathbf{0},\bI_3)$ and $\bY$ follows a trivariate skew-normal distribution]{%
\resizebox*{0.40\textwidth}{!}{\includegraphics[width=\textwidth]{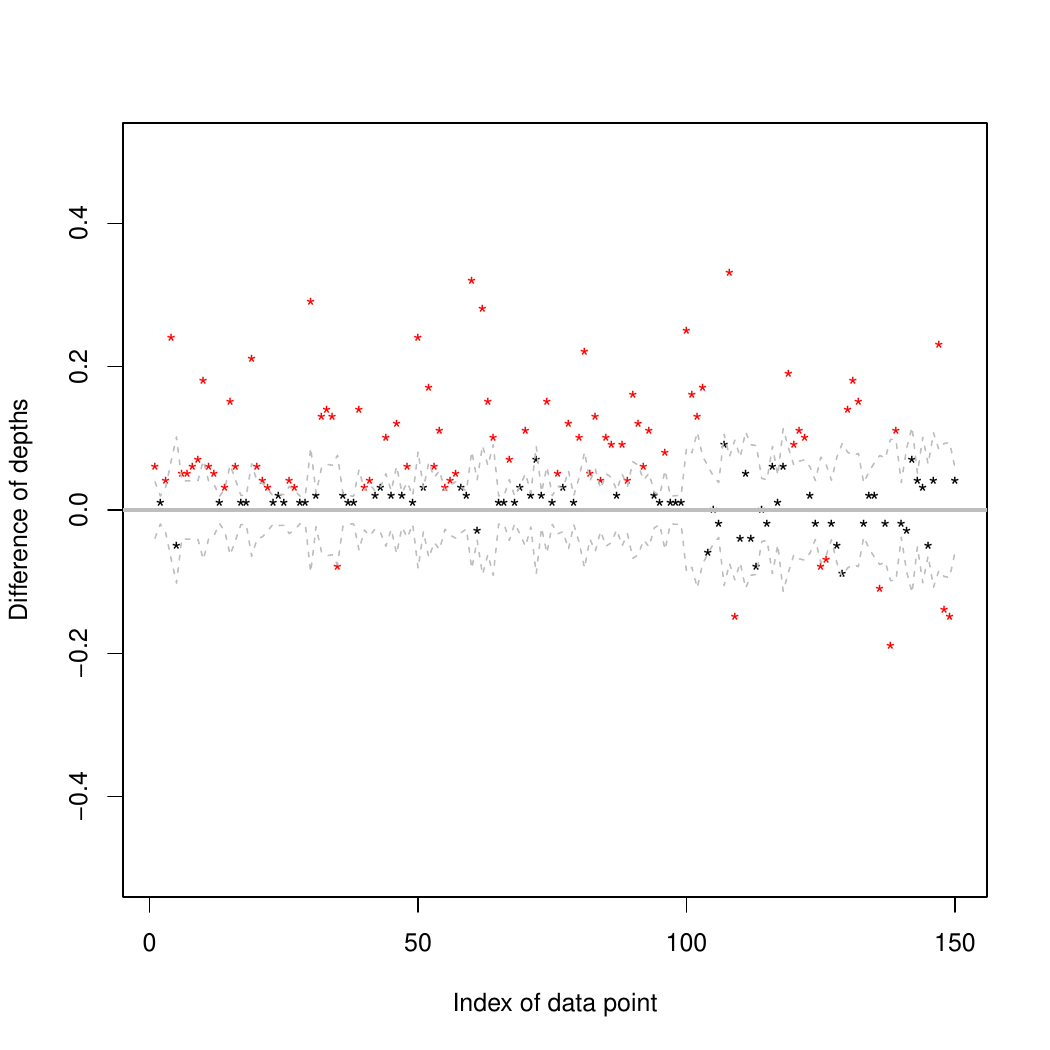}}}
\caption{Data-depth discrepancy plots for the two-sample examples involving differences in covariance structure and distributional skewness. The dotted gray curves represent descriptive two-standard-deviation reference bands, and points outside these bands are highlighted in red. The discrepancies are computed using random half-space depth.}
\label{fig:two-sample}
\end{figure}

Figure \ref{fig:two-sample} presents the resulting DDD plots. The dotted gray curves indicate the descriptive two-standard-deviation reference bands, with points outside these bands highlighted in red. Both examples exhibit departures from the horizontal reference line, illustrating the ability of the proposed graphical diagnostic to display differences in covariance structure and departures from multivariate normality. These graphical patterns provide descriptive evidence of distributional differences, while formal statistical conclusions require appropriately calibrated two-sample tests.

\subsection{Associated statistical tests}
\label{subsec:test}

We now develop statistical tests based on the data-depth discrepancy introduced in Section \ref{subsec:ddd}. For Problem \ref{problem:one-sample}, consider testing $H_0:F=F_0$ against $H_1:F\neq F_0$, where $F_0$ is a specified distribution on $\bbR^d$. Under the characterization conditions discussed in Proposition \ref{proposition}, equality of the corresponding population half-space depth functions is equivalent to equality of the underlying distributions within the admissible distributional class.

Motivated by the classical Kolmogorov--Smirnov (KS) and Cram\'er--von Mises (CvM) statistics, we define the following half-space depth-based test statistics.
\begin{enumerate}
    \item \textit{Depth-based KS test statistic:}
\begin{equation}
    T^{\KS}_{\sX,F_0}
=\sqrt{n}\sup_{\bx\in\bbR^d}
|\DDD(\bx;\sX,F_0)|
=\sqrt{n}\sup_{\bx\in\bbR^d}
|D_{\sX}(\bx)-D_{F_0}(\bx)|.
\end{equation}
    \item \textit{Depth-based CvM test statistic:}
\begin{equation}
    T^{\CvM}_{\sX,F_0}
=n\int\DDD^2(\bx;\sX,F_0)\,dF_0(\bx)
=n\int(D_{\sX}(\bx)-D_{F_0}(\bx))^2
\,dF_0(\bx).
\end{equation}
\end{enumerate}
The KS statistic measures the maximum absolute discrepancy between the empirical and hypothesized depth functions, whereas the CvM statistic measures their integrated squared difference. Large values of either statistic indicate departures from the null hypothesis, with rejection determined by an appropriately calibrated critical value.

For numerical implementation, we approximate half-space depth using random half-space depth, as introduced in Section \ref{sec:depth}. Let $\mathcal U_k=\{\bu_1,\ldots,\bu_k\}$ denote a collection of $k$ random projection directions, which is shared by the depth functions being compared. We approximate the supremum in the KS statistic using a finite set of evaluation points $\mathcal Q_M=\{\bq_1,\ldots,\bq_M\}$. The resulting computational statistics, denoted by $\widetilde T^{\KS}$ and $\widetilde T^{\CvM}$, are obtained by replacing the exact depth functions with their random half-space depth counterparts. For the one-sample problem with a fully specified null distribution, we generate $\bq_1,\ldots,\bq_M$ independently from $F_0$ and define
\begin{equation}
\label{eq:ks_random_one}
\widetilde T^{\KS}_{\sX,F_0}
=\sqrt n\max_{\bx\in\mathcal Q_M}
|D_{\sX,k}(\bx)-D_{F_0,k}(\bx)|
\end{equation}
and
\begin{equation}
\label{eq:cvm_random_one}
\widetilde T^{\CvM}_{\sX,F_0}
=\frac{n}{M}\sum_{j=1}^M
\left(D_{\sX,k}(\bq_j)
-D_{F_0,k}(\bq_j)\right)^2.
\end{equation}
Here, $D_{\sX,k}$ and $D_{F_0,k}$ denote random half-space depth computed using the same $k$ projection directions. The latter is evaluated from the corresponding projected null distributions. The computational statistics are finite-direction approximations to the exact-depth statistics, with an additional finite-evaluation-point approximation for the KS statistic and Monte Carlo integration for the CvM statistic.

\begin{remark}
\label{re:2}
The computation of the depth-based KS statistic involves a supremum over $\bbR^d$. The quasi-concavity and affine invariance of half-space depth do not, in general, justify restricting this supremum to the boundary of a Euclidean ball. We therefore use a finite collection of evaluation points $\mathcal Q_M$ to construct the computational KS statistic.

To clarify this approximation, let $\Delta(\bx)=|D_{\sX}(\bx)-D_{F_0}(\bx)|.$ If $\mathcal Q_M=\{\bq_1,\ldots,\bq_M\}$ consists of i.i.d.\ observations from $F_0$, then, conditional on $\sX$,
\[
\max_{1\leq j\leq M}\Delta(\bq_j)
\xrightarrow[M\to\infty]{a.s.}
\operatorname*{ess\,sup}_{\bx\sim F_0}\Delta(\bx)
\leq
\sup_{\bx\in\bbR^d}\Delta(\bx).
\]
Thus, the finite-evaluation-point statistic does not necessarily recover the unrestricted supremum, even as $M\to\infty$.

For the CvM statistic, independently generated evaluation points from $F_0$ provide a Monte Carlo approximation to the integral. Conditional on the observed sample and projection directions, the law of large numbers yields
\[
\frac{1}{M}\sum_{j=1}^{M}
\left(D_{\sX,k}(\bq_j)-D_{F_0,k}(\bq_j)\right)^2
\xrightarrow[M\to\infty]{a.s.}
\int
\left(D_{\sX,k}(\bx)-D_{F_0,k}(\bx)\right)^2
\,dF_0(\bx).
\]
\end{remark}

To determine the empirical $p$-value for the one-sample problem with a fully specified $F_0$, we use Monte Carlo calibration under the null distribution. The random projection directions and evaluation points are generated independently of the observed sample and held fixed across the null simulations. Algorithm \ref{algo:one sample} summarizes the procedure.

\begin{algorithm}[H]
\caption{Random half-space depth-based goodness-of-fit test}
\label{algo:one sample}
\begin{algorithmic}[1]
\State \textbf{Input:} Observed sample $\sX$, fully specified null distribution $F_0$, number of random projection directions $k$, number of evaluation points $M$, and number of Monte Carlo replications $B$
\State Generate $k$ random projection directions $\mathcal U_k$ uniformly from $\sS^{d-1}$
\State Generate $\mathcal Q_M=\{\bq_1,\ldots,\bq_M\}$ independently from $F_0$
\State Compute $D_{\sX,k}(\bx)$ and $D_{F_0,k}(\bx)$ at the points in $\mathcal Q_M$ using the common directions $\mathcal U_k$
\State Compute either $\widetilde T^{\KS}_{\sX,F_0}$ from \eqref{eq:ks_random_one} or $\widetilde T^{\CvM}_{\sX,F_0}$ from \eqref{eq:cvm_random_one}
\For{$b=1,\ldots,B$}
    \State Generate an independent sample $\sX^{*(b)}$ of size $n$ from $F_0$
    \State Compute $\widetilde T^{*(b)}$ using $\sX^{*(b)}$, keeping $\mathcal U_k$, $\mathcal Q_M$, and the reference depth function fixed
\EndFor
\State Compute the Monte Carlo $p$-value:
\[
\widehat p=
\frac{1+\sum_{b=1}^B
\mathbf1\{\widetilde T^{*(b)}
\geq\widetilde T_{\mathrm{obs}}\}}{B+1}.
\]
\State \textbf{Output:} Observed test statistic $\widetilde T_{\mathrm{obs}}$ and Monte Carlo $p$-value $\widehat p$
\end{algorithmic}
\end{algorithm}

Under a fully specified null distribution, the observed sample and the independently simulated null samples are exchangeable conditional on the projection directions and evaluation points. Consequently, the Monte Carlo calibration in Algorithm \ref{algo:one sample} controls the Type-I error probability at the nominal level for the implemented statistic. When $F_0$ belongs to a parametric family with unknown parameters estimated from the observed sample, the null distribution of the statistic must additionally account for parameter estimation. In such cases, a parametric bootstrap can be employed by generating samples from the fitted null model and re-estimating the parameters within each bootstrap replicate. The validity of this composite-null procedure requires additional regularity conditions.

Next, consider Problem \ref{problem:two-sample}, involving independent samples $\sX=\{\bX_1,\ldots,\bX_n\}$ and $\sY=\{\bY_1,\ldots,\bY_m\}$ from distributions $F$ and $G$, respectively. We test $H_0:F=G$ against $H_1:F\neq G$. As in the goodness-of-fit problem, equality of the exact population depth functions is equivalent to equality of the distributions under the characterization conditions discussed in Proposition \ref{proposition}.

We define the following two-sample statistics.

\noindent (1) \textit{Depth-based KS test statistic:}
\begin{equation}
    T^{\KS}_{\sX,\sY}
=\sqrt{n+m}\sup_{\bx\in\bbR^d}
|\DDD(\bx;\sX,\sY)|
=\sqrt{n+m}\sup_{\bx\in\bbR^d}
|D_{\sX}(\bx)-D_{\sY}(\bx)|.
\end{equation}

\noindent (2) \textit{Depth-based CvM test statistic:}
\begin{equation}
    T^{\CvM}_{\sX,\sY}
=(n+m)\int\DDD^2(\bx;\sX,\sY)
\,dH_{n,m}(\bx) =(n+m)\int
(D_{\sX}(\bx)-D_{\sY}(\bx))^2
\,dH_{n,m}(\bx),
\end{equation} where $H_{n,m}$ denotes the pooled empirical distribution based on the combined sample $\sX\cup\sY$.

For computational implementation, let $\mathcal Z=\{\bz_1,\ldots,\bz_{n+m}\}$ denote the pooled observations. Using a common collection of $k$ random projection directions, we consider
\begin{equation}
\label{eq:ks_random_two}
\widetilde T^{\KS}_{\sX,\sY}
=\sqrt{n+m}\max_{\bx\in\mathcal Z}
|D_{\sX,k}(\bx)-D_{\sY,k}(\bx)|
\end{equation}
and
\begin{equation}
\label{eq:cvm_random_two}
\widetilde T^{\CvM}_{\sX,\sY}
=\sum_{j=1}^{n+m}
\left(D_{\sX,k}(\bz_j)
-D_{\sY,k}(\bz_j)\right)^2.
\end{equation}
The KS statistic is evaluated at the pooled observations, whereas the CvM statistic follows from integration with respect to the pooled empirical distribution. Both computational statistics use random half-space depth.

\begin{remark}
\label{re:two}
The two-sample CvM statistic has a direct finite-sample representation because $H_{n,m}$ is the pooled empirical distribution. In contrast, evaluating the KS discrepancy at the pooled observations produces a finite-evaluation-point statistic rather than an exact evaluation of the supremum over $\bbR^d$. The statistical properties of this computational approximation depend on the underlying depth discrepancy and the chosen evaluation points.
\end{remark}

For the two-sample problem, we employ permutation calibration. Under $H_0:F=G$, the pooled observations are exchangeable with respect to their sample labels. This property allows the null distribution of the implemented test statistic to be approximated by randomly permuting the labels while preserving the original sample sizes.

\begin{algorithm}[H]
\caption{Random half-space depth-based two-sample permutation test}
\label{algo:two sample}
\begin{algorithmic}[1]
\State \textbf{Input:} Independent samples $\sX$ and $\sY$, number of random projection directions $k$, and number of permutations $B$
\State Form the pooled sample $\mathcal Z=\sX\cup\sY$
\State Generate a common set $\mathcal U_k$ of $k$ random projection directions
\State Compute the observed KS or CvM statistic using \eqref{eq:ks_random_two} or \eqref{eq:cvm_random_two}
\For{$b=1,\ldots,B$}
    \State Randomly permute the sample labels of the pooled observations while preserving group sizes $n$ and $m$
    \State Denote the resulting groups by $\sX^{*(b)}$ and $\sY^{*(b)}$
    \State Recompute the selected statistic using the same pooled observations and projection directions $\mathcal U_k$
\EndFor
\State Compute the permutation $p$-value:
\[
\widehat p=
\frac{1+\sum_{b=1}^B
\mathbf1\{\widetilde T^{*(b)}
\geq\widetilde T_{\mathrm{obs}}\}}{B+1}.
\]
\State \textbf{Output:} Observed test statistic $\widetilde T_{\mathrm{obs}}$ and permutation $p$-value $\widehat p$
\end{algorithmic}
\end{algorithm}

The validity of the permutation calibration follows from the exchangeability of the observations under the two-sample null hypothesis. We summarize this property in the following proposition.

\begin{proposition}[Finite-sample validity of permutation calibration]
\label{prop:permutation_validity}
Suppose that $\bX_1,\ldots,\bX_n$ and $\bY_1,\ldots,\bY_m$ are independent random samples from the same distribution $F$. Let the random projection directions be generated independently of the sample labels and held fixed across permutations. If the evaluation-point selection rule is invariant to permutations of the sample labels and the same statistic is recomputed for every permutation, then the permutation test based on either \eqref{eq:ks_random_two} or \eqref{eq:cvm_random_two} controls the Type-I error probability at any nominal level $\alpha\in(0,1)$.
\end{proposition}

Conditional on the pooled sample and the random projection directions, all assignments of $n$ observations to the first group and $m$ observations to the second group are equally likely. Therefore, the conditional permutation distribution provides a valid null reference distribution for either statistic. With the Monte Carlo $p$-value defined in Algorithm \ref{algo:two sample}, the test remains conservative in the presence of ties.

\section{Main results}
\label{sec:technical}

\subsection{Large-sample statistical properties}
\label{subsec:consistency}

We first examine the statistics defined using exact half-space depth.
The corresponding computational statistics based on finite random
projections and evaluation sets are distinguished in Section~\ref{subsec:test}.
Write $P_n$ for the empirical measure of an i.i.d. sample from $P$ and
let $\sH$ denote the class of closed half-spaces in $\bbR^d$. The
basic inequality
\begin{equation}\label{eq:depth_uniform_bound}
 \|D_{P_n}-D_P\|_\infty
 \leq \sup_{A\in\sH}|P_n(A)-P(A)|
\end{equation}
follows directly from the definition of half-space depth. Since $\sH$
is a VC class for fixed $d$, the right-hand side converges almost surely
to zero and is $O_P(n^{-1/2})$. 

\begin{theorem}[One-sample graphical consistency]\label{thm:graph1}
Let $\sX=\{\bX_1,\ldots,\bX_n\}$ be i.i.d. from $F$, and let $F_0$
be fixed. For $\epsilon>0$, define $\sC_\epsilon(F,F_0)=\{(\bx,y):\bx\in\bbR^d,
 |y-[D_F(\bx)-D_{F_0}(\bx)]|<\epsilon\}$
and $\widehat{\sC}(\sX,F_0)=\{(\bx,D_{\sX}(\bx)-D_{F_0}(\bx)):
 \bx\in\sX\}.$
Then $\bbP\{\widehat{\sC}(\sX,F_0)\subset
\sC_\epsilon(F,F_0)\}\to1$ for every $\epsilon>0$.
\end{theorem}

\begin{theorem}[Two-sample graphical consistency]\label{thm:graph2}
Let $\sX$ and $\sY$ be independent i.i.d. samples of sizes $n,m$ from
$F,G$, respectively. Define $\sC_\epsilon(F,G)$ analogously, and put $\widehat{\sC}(\sX,\sY)=\{(\bx,D_{\sX}(\bx)-D_{\sY}(\bx)):
 \bx\in\sX\cup\sY\}.$
If $\min(n,m)\to\infty$, then
$\bbP\{\widehat{\sC}(\sX,\sY)\subset\sC_\epsilon(F,G)\}\to1$.
\end{theorem}

Theorems \ref{thm:graph1} and \ref{thm:graph2} imply uniform proximity of plotted empirical discrepancies
to their population counterparts, including at data-dependent evaluation
points. Under the null, the population discrepancy vanishes. The
converse cannot be inferred solely from proximity of finitely many
plotted points to zero, nor does equality of half-space depths
characterize arbitrary distributions without suitable restrictions.

\begin{theorem}[Converse characterization for the one-sample graphical diagnostic]
\label{thm:graph1-converse}
Let the setting of Theorem \ref{thm:graph1} hold, and define $S_n^{(1)}
=
\max_{1\leq i\leq n}
\left|D_{\sX}(\bX_i)-D_{F_0}(\bX_i)\right|.$
Suppose that the population depth functions $D_F$ and
$D_{F_0}$ are continuous, $F$ has full support on
$\bbR^d$, and half-space depth characterizes the
distributions within the admissible class containing
$F$ and $F_0$.
If $S_n^{(1)}\xrightarrow{P}0,$ then $F=F_0$.
\end{theorem}

\begin{theorem}[Converse characterization for the two-sample graphical diagnostic]
\label{thm:graph2-converse}
Let the setting of Theorem \ref{thm:graph2} hold,
with $n,m\to\infty$, and define $S_{n,m}^{(2)}
=
\max_{\bz\in\sX\cup\sY}
|D_{\sX}(\bz)-D_{\sY}(\bz)|.$
Suppose that $D_F$ and $D_G$ are continuous,
the distribution $H=(F+G)/2$ has full support
on $\bbR^d$, and half-space depth characterizes
the distributions within the admissible class
containing $F$ and $G$.
If $S_{n,m}^{(2)}\xrightarrow{P}0,$
then $F=G$.
\end{theorem}

The preceding results complement Theorems \ref{thm:graph1} and \ref{thm:graph2} by establishing the converse implications under suitable separation conditions. These results together show that the maximum absolute graphical depth discrepancy converges to zero if and only if the corresponding null hypothesis holds within the admissible distributional class. Thus, the proposed graphical diagnostics provide an asymptotically justified means of distinguishing the null hypothesis from alternatives whose population depth discrepancies are detectable at the evaluation points.

\begin{theorem}[Pointwise consistency of the one-sample tests]
\label{thm:const1-KM}
Suppose that $\sX=\{\bX_1,\ldots,\bX_n\}$ consists of i.i.d.\ observations from $F$. Consider testing $H_0:F=F_0
$ against $H_1:F\neq F_0,$ where $F_0$ is fully specified. Let the corresponding critical values $c_{n,\alpha}^{\star}$ (where $\star\in\{\KS,\CvM\}$) be bounded in probability under the fixed alternative $F$.

\begin{enumerate}[label=(\roman*)]
    \item KS test: For every fixed alternative $F$ satisfying $\|D_F-D_{F_0}\|_\infty>0,$ the depth-based KS test is pointwise consistent, i.e., $\lim_{n\to\infty} \mathbb P_F
\left\{
T_{\sX,F_0}^{\KS}
>c_{n,\alpha}^{\KS}
\right\}
=1.
$
    \item CvM test:  For every fixed alternative $F$ satisfying $\|D_F-D_{F_0}\|_{L^2(F_0)}>0,$ the depth-based CvM test is pointwise consistent, i.e., $\lim_{n\to\infty}
\mathbb P_F
\left\{
T_{\sX,F_0}^{\CvM}
>c_{n,\alpha}^{\CvM}
\right\}
=1.$
\end{enumerate}
\end{theorem}

Theorem \ref{thm:const1-KM} indicates that the power of the proposed test for the goodness-of-fit problem will converge to the highest possible value, i.e., one, when the sample size is sufficiently large.

\begin{theorem}[Uniform asymptotic power of the one-sample tests]
\label{thm:unif-const1-KM}
Consider the one-sample testing problem in Theorem \ref{thm:const1-KM}. Let $\Delta_n$ be a positive sequence satisfying $\Delta_n\to\infty$. We consider classes of
alternatives whose population depth discrepancies
are separated from the null distribution at a rate
of at least $\Delta_n/\sqrt n$. For the KS statistic, define $\sA_n^{\KS}
=
\left\{
F:
\sqrt n\|D_F-D_{F_0}\|_\infty
\geq\Delta_n
\right\}.
$
For the CvM statistic, define $\sA_n^{\CvM}
=
\left\{
F:
\sqrt n\|D_F-D_{F_0}\|_{L^2(F_0)}
\geq\Delta_n
\right\}.
$
Assume that the corresponding critical values are bounded in probability uniformly over the respective classes of alternatives. Then $\lim_{n\to\infty}
\inf_{F\in\sA_n^{\KS}}
\mathbb P_F
\left\{
T_{\sX,F_0}^{\KS}
>c_{n,\alpha}^{\KS}
\right\}
=1$ and $\lim_{n\to\infty}
\inf_{F\in\sA_n^{\CvM}}
\mathbb P_F
\left\{
T_{\sX,F_0}^{\CvM}
>c_{n,\alpha}^{\CvM}
\right\}
=1.$
\end{theorem}

Theorem \ref{thm:unif-const1-KM} establishes uniform asymptotic power against alternatives whose population depth discrepancies dominate the corresponding $n^{-1/2}$ stochastic estimation scale.

We now consider the two-sample problem. Let $\sX$ and $\sY$ be independent samples of sizes $n$ and $m$ from $F$ and $G$, respectively. Write $N=n+m$, and suppose that $\frac{n}{N}\longrightarrow\lambda\in(0,1).$ For fixed $F$ and $G$, define the limiting mixture distribution $H_\lambda=\lambda F+(1-\lambda)G.$
For varying alternatives, we use the sample-size-dependent population mixture $H_{n,m}^{F,G}
=\frac{n}{N}F+\frac{m}{N}G.
$

\begin{theorem}[Pointwise consistency and uniform asymptotic power of the two-sample tests]
\label{thm:two-sample}
Consider testing $H_0:F=G$ against $H_1:F\neq G.$
Let $c_{n,m,\alpha}^{\KS}$ and
$c_{n,m,\alpha}^{\CvM}$ denote the corresponding critical values.
\begin{enumerate}[label=(\roman*)]
    \item Pointwise consistency: Suppose that the critical values are bounded in probability under the fixed pair $(F,G)$. 
If $\|D_F-D_G\|_\infty>0,$ then $\lim_{\min(n,m)\to\infty}
\mathbb P_{F,G}
\left\{
T_{\sX,\sY}^{\KS}
>c_{n,m,\alpha}^{\KS}
\right\}
=1.
$
If $\|D_F-D_G\|_{L^2(H_\lambda)}>0,$ then $\lim_{\min(n,m)\to\infty}
\mathbb P_{F,G}
\left\{
T_{\sX,\sY}^{\CvM}
>c_{n,m,\alpha}^{\CvM}
\right\}
=1.
$
    \item Uniform asymptotic power: Suppose that, for some fixed $\eta\in(0,1/2)$, $\eta\leq\frac{n}{N}\leq1-\eta.$ Let $\Delta_N\to\infty$, and define $\sA_{n,m}^{\KS}
=
\left\{
(F,G):
\sqrt N\|D_F-D_G\|_\infty
\geq\Delta_N
\right\}$
and $\sA_{n,m}^{\CvM}
=
\left\{
(F,G):
\sqrt N
\|D_F-D_G\|_{L^2(H_{n,m}^{F,G})}
\geq\Delta_N
\right\}.
$ Assume that the critical values are bounded in probability uniformly over the respective alternative classes. Then $\lim_{\min(n,m)\to\infty}
\inf_{(F,G)\in\sA_{n,m}^{\KS}}
\mathbb P_{F,G}
\left\{
T_{\sX,\sY}^{\KS}
>c_{n,m,\alpha}^{\KS}
\right\}
=1$ and $\lim_{\min(n,m)\to\infty}
\inf_{(F,G)\in\sA_{n,m}^{\CvM}}
\mathbb P_{F,G}
\left\{
T_{\sX,\sY}^{\CvM}
>c_{n,m,\alpha}^{\CvM}
\right\}
=1.
$
\end{enumerate}
\end{theorem}

\subsection{Asymptotic local power study}\label{subsec:local}

In Section \ref{subsec:consistency}, we established the asymptotic consistency of the proposed depth-based KS and CvM tests under suitable separation conditions. A natural question is how these tests behave under local or contiguous alternatives approaching the null distribution (see \citet{sidak1999theory, 8766871}).

Let $\bbP_n$ and $\bbQ_n$ be sequences of probability measures defined on measurable spaces $(\Omega_n,\sA_n)$. The sequence $\bbQ_n$ is said to be contiguous with respect to $\bbP_n$ if, for every sequence of measurable sets $A_n\in\sA_n$, $\bbP_n(A_n)\to0$ implies $\bbQ_n(A_n)\to0.$ It is important to note that the sequence of set $A_{n}$ changes with $n$ along with the $\sigma-$field $\sA_{n}$, and hence, it does not directly follow from the definition of contiguity that any distribution function $\bbQ_{n}$ is contiguous with respect to $\bbP_{n}$.
To investigate contiguity and the asymptotic behavior of test statistics under local alternatives, we use Le Cam's first and third lemmas.
A consequence of Le Cam's first lemma is that if, under $\bbP_n$, $L_n \rightarrow N(-\sigma^2/2,\sigma^2)$ in distribution, then $\bbQ_n$ is contiguous with respect to $\bbP_n$. Furthermore, suppose that, under $\bbP_n$, $\left(\bX_n,L_n\right)
\rightarrow
N\left(
\begin{pmatrix}
\bmu\\-\sigma^2/2
\end{pmatrix},
\begin{pmatrix}
\bSigma&\btau\\
\btau^\top&\sigma^2
\end{pmatrix}
\right)$ in distribution. Then, by Le Cam's third lemma, $\bX_n
\xRightarrow[\bbQ_n]{}
N(\bmu+\btau,\bSigma).
$ in distribution under the probability measure \(\mathbb Q_n\). These results provide a framework for studying the asymptotic local power of the proposed depth-based tests under the regularity conditions specified below.

Half-space depth is generally nonlinear in the underlying probability measure. In particular, for two probability measures $P$ and $H$ and $t\in[0,1]$, $D_{(1-t)P+tH}(\bx)
\neq
(1-t)D_P(\bx)+tD_H(\bx)$ in general. We therefore study local perturbations through directional differentiation of the depth functional, following the general framework of \citet{fang2019inference}.

Let $\sH$ denote the class of closed half-spaces in $\bbR^d$, and write $\mathcal H_{\bx}=\{A\in\sH:\bx\in A\}$. For a bounded function $\phi:\sH\to\bbR$, define the depth map
\[
\mathcal D(\phi)(\bx)
=
\inf_{A\in\mathcal H_{\bx}}\phi(A).
\]
For a probability measure $P$, let $\phi_P(A)=P(A)$, so that
$\mathcal D(\phi_P)(\bx)=D_P(\bx)$.

The collection of minimizing half-spaces at $\bx$ is
\[
\mathcal M_P(\bx)
=
\{A\in\mathcal H_{\bx}:P(A)=D_P(\bx)\}.
\]
When the corresponding directional derivative exists, it is denoted by
$\dot{\mathcal D}_P(g)$. Under suitable attainment and regularity conditions, an infimum-functional differentiation argument gives
\begin{equation}
\label{eq:depth_directional_derivative}
\dot{\mathcal D}_P(g)(\bx)
=
\inf_{A\in\mathcal M_P(\bx)}g(A).
\end{equation}
If the minimizing half-space is unique, the derivative reduces to evaluation at that half-space. Otherwise, the derivative may be nonlinear in $g$, and the limiting depth process need not be Gaussian.

The following condition specifies the functional regularity required for our local asymptotic analysis.

\medskip
\noindent\textbf{Condition (L).}
Let $P$ be the baseline distribution in the local experiment, and let $\phi_P(A)=P(A)$ for $A\in\sH$.

\begin{enumerate}[label=(L\arabic*)]
\item\label{cond:L1}
The depth map
\[
\mathcal D:\ell^\infty(\sH)
\longrightarrow\ell^\infty(\bbR^d)
\]
is Hadamard directionally differentiable at $\phi_P$, tangentially to a set $\mathbb T_P\subseteq\ell^\infty(\sH)$. The tangent set contains the sample paths of the associated $P$-Brownian bridge almost surely and the signed perturbation
\[
g_H(A)=H(A)-P(A),\qquad A\in\sH.
\]
The directional derivative is continuous on $\mathbb T_P$ and satisfies \eqref{eq:depth_directional_derivative} for every $g\in\mathbb T_P$ and $\bx\in\bbR^d$.

\item\label{cond:L2}
For the two-sample local CvM result, with $N=n+m$ and
\[
V_N(\bx)
=
\sqrt N\{D_{\sX}(\bx)-D_{\sY}(\bx)\},
\]
the replacement of the pooled empirical integrating measure $H_{n,m}$ by $P$ satisfies
\[
\int V_N(\bx)^2\,dH_{n,m}(\bx)
-
\int V_N(\bx)^2\,dP(\bx)
=o_p(1)
\]
under the null experiment.
\end{enumerate}

Condition \ref{cond:L1} provides the functional regularity needed to apply the directional delta method to the empirical half-space depth process. Condition \ref{cond:L2} is required only for the two-sample local CvM statistic. In contrast, weak convergence of the empirical half-space process follows from the Donsker property of the class of half-spaces in fixed dimension. The local-power results below are stated under Condition (L) and the corresponding assumptions on the local alternatives.

Consider the one-sample local mixture alternatives
\begin{equation}\label{eq:alternate}
 F_n=\left(1-\frac{\gamma}{\sqrt n}\right)F_0
 +\frac{\gamma}{\sqrt n}H,
 \qquad \gamma\geq0\ \text{fixed}.
\end{equation}
Let $g_H(A)=H(A)-F_0(A)$ for $A\in\sH$. Assume
$H\ll F_0$ and
$\int(dH/dF_0-1)^2\,dF_0<\infty$, a sufficient condition for
contiguity of the mixture experiment. Let $\mathbb B_{F_0}$ denote the
$F_0$-Brownian bridge indexed by $\sH$.

\begin{theorem}[One-sample local asymptotic power]
\label{thm:contiguous-one}
Under Condition (L) for $P=F_0$ and the preceding local alternatives \eqref{eq:alternate},
\[
 \sqrt n(D_{\sX}-D_{F_0})\ \Rightarrow\
 \mathbb V_{1,\gamma}
 :=\dot{\mathcal D}_{F_0}(\mathbb B_{F_0}+\gamma g_H)
 \quad\text{in }\ell^\infty(\bbR^d).
\]
If the null limiting KS and CvM distributions have continuity at the
chosen critical values $c^{\KS}_{1-\alpha}$ and
$c^{\CvM}_{1-\alpha}$, the limiting powers of the exact-depth tests
are, respectively, $\bbP\{\|\mathbb V_{1,\gamma}\|_\infty
 >c^{\KS}_{1-\alpha}\}$,
 $\bbP\{\|\mathbb V_{1,\gamma}\|_{L^2(F_0)}^2
 >c^{\CvM}_{1-\alpha}\}.$
In the special case of a unique minimizing half-space $A_x$ at every
relevant $x$ (and under the stated functional differentiability), $ \mathbb V_{1,\gamma}(x)
 =\mathbb B_{F_0}(A_x)+\gamma\{H(A_x)-F_0(A_x)\}.$

\end{theorem}

For the two-sample problem, let $N=n+m$, $n/N\to\lambda\in(0,1)$,
and consider
\begin{equation}\label{eq:alternate-two}
 G_N=\left(1-\frac{\gamma}{\sqrt N}\right)F
 +\frac{\gamma}{\sqrt N}H.
\end{equation}
Assume $H\ll F$ with
$\int(dH/dF-1)^2\,dF<\infty$, and let
$\mathbb B_F^{(1)},\mathbb B_F^{(2)}$ be independent $F$-Brownian
bridges indexed by $\sH$. Here $g_H(A)=H(A)-F(A)$.

\begin{theorem}[Two-sample local asymptotic power]
\label{thm:contiguous-two}
Under Condition (L) for $P=F$ and the preceding local alternatives \eqref{eq:alternate-two},
\[
 \sqrt N(D_{\sX}-D_{\sY})\ \Rightarrow\
 \mathbb V_{2,\gamma}
 =\dot{\mathcal D}_F(\lambda^{-1/2}\mathbb B_F^{(1)})
 -\dot{\mathcal D}_F((1-\lambda)^{-1/2}\mathbb B_F^{(2)}+\gamma g_H)
\]
in $\ell^\infty(\bbR^d)$. Under continuity of the null limiting
critical values, the exact-depth KS and CvM limiting powers are
\[
 \bbP\{\|\mathbb V_{2,\gamma}\|_\infty
 >c^{\KS}_{2,1-\alpha}\},\qquad
 \bbP\{\|\mathbb V_{2,\gamma}\|_{L^2(F)}^2
 >c^{\CvM}_{2,1-\alpha}\}.
\]
If the minimizing half-spaces are unique, write $A_x$ for the minimizer.
Then
\[
 \mathbb V_{2,\gamma}(x)=
 \lambda^{-1/2}\mathbb B_F^{(1)}(A_x)
 -(1-\lambda)^{-1/2}\mathbb B_F^{(2)}(A_x)
 -\gamma\{H(A_x)-F(A_x)\},
\]
and its covariance kernel equals $\frac{F(A_x\cap A_y)-F(A_x)F(A_y)}{\lambda(1-\lambda)}.$
\end{theorem}

\subsection{Extension of the asymptotic results to random half-space depth}
\label{subsec:random-depth}

The preceding asymptotic results concern exact half-space depth, whereas the numerical implementation employs random half-space depth based on finitely many projection directions. The approximation properties of random half-space depth are well established; see \citet{cuesta2008random} and \citet{nagy2020uniform}. We discuss the conditions under which the consistency and local asymptotic results in Sections \ref{subsec:consistency} and \ref{subsec:local} extend to the corresponding random-depth statistics. Throughout, $d$ is fixed.

Let $U_1,U_2,\ldots$ be independent directions uniformly distributed on $\mathbb S^{d-1}$, independently of the observations. For a probability measure $P$, let $D_{P,k}$ denote random half-space depth based on the first $k$ directions, with common directions used for the depth functions being compared. Under the regularity conditions for random-depth approximation, for every fixed $\bx$,
\[
D_{P,k}(\bx)\longrightarrow D_P(\bx)
\qquad\text{almost surely as }k\to\infty.
\]
Since both depth functions are bounded, the dominated convergence theorem yields, for fixed probability measures $P$ and $Q$,
\begin{equation}
\label{eq:random-depth-integrated-approx}
\int\{D_{P,k}(\bx)-D_P(\bx)\}^2\,dQ(\bx)
\longrightarrow0
\qquad\text{almost surely}.
\end{equation}
Furthermore, for the empirical measure $\widehat P_n$, the inequality $\left|\inf_A a(A)-\inf_A b(A)\right|
\leq\sup_A|a(A)-b(A)|$
implies
\begin{equation}
\label{eq:random-depth-empirical-error}
\|D_{\widehat P_n,k}-D_{P,k}\|_\infty
\leq
\sup_{A\in\sH}|\widehat P_n(A)-P(A)|
=O_P(n^{-1/2}),
\end{equation}
uniformly in $k$, by the VC property of half-spaces.

These properties allow the pointwise consistency arguments of Theorems \ref{thm:const1-KM} and \ref{thm:two-sample} to be extended to random-depth statistics when $k_n\to\infty$. For example, in the one-sample problem, \eqref{eq:random-depth-empirical-error} gives
\[
\|D_{\sX,k_n}-D_{F,k_n}\|_\infty
=O_P(n^{-1/2}).
\]
Combining this bound with \eqref{eq:random-depth-integrated-approx} yields
\[
\int
\{D_{\sX,k_n}(\bx)-D_{F_0,k_n}(\bx)\}^2
\,dF_0(\bx)
\xrightarrow{p}
\|D_F-D_{F_0}\|_{L^2(F_0)}^2.
\]
Thus, when the population $L^2(F_0)$ discrepancy is positive, the random-depth CvM statistic diverges at rate $n$. Similarly, if
\[
|D_F(\bx_0)-D_{F_0}(\bx_0)|>0
\]
for some fixed $\bx_0$, pointwise random-depth convergence and the empirical bound imply that the random-depth KS statistic diverges at rate $\sqrt n$. The corresponding two-sample arguments follow by applying \eqref{eq:random-depth-empirical-error} to both samples and using convergence of the pooled empirical measure. Consequently, the pointwise consistency conclusions of Theorems \ref{thm:const1-KM} and \ref{thm:two-sample} extend to the theoretical random-depth statistics under their respective population separation conditions, provided the associated critical values remain bounded in probability.

For the uniform asymptotic power results in Theorems \ref{thm:unif-const1-KM} and \ref{thm:two-sample}, pointwise approximation alone is insufficient because the alternatives may vary with the sample sizes. The approximation error must instead be controlled uniformly over the relevant alternative classes. In particular, when the population depth discrepancies are separated from the null by at least $\Delta_n/\sqrt n$, an approximation error of order $o_P(\Delta_n/\sqrt n)$, uniformly over the alternative class, is sufficient to preserve the separation underlying the one-sample consistency argument. An analogous condition applies in the two-sample setting with $N=n+m$. Together with the uniform stochastic bounds and critical-value conditions in Section \ref{subsec:consistency}, these requirements extend the corresponding uniform asymptotic power conclusions.

For the local asymptotic results, stronger approximation control is required. Let $T_n$ and $\widetilde T_{n,k_n}$ denote corresponding exact-depth and random-depth statistics defined using the same evaluation domain and integrating measure. Write
\[
\Delta_n=D_{\sX}-D_{F_0},\qquad
\varepsilon_{n,k_n}
=
\|D_{\sX,k_n}-D_{\sX}\|_\infty
+
\|D_{F_0,k_n}-D_{F_0}\|_\infty.
\]
The reverse triangle inequality yields 
\begin{equation}
\label{eq:Tks_approx}
|\widetilde T_{n,k_n}^{\KS}-T_n^{\KS}|
\leq\sqrt n\,\varepsilon_{n,k_n}.
\end{equation}
Similarly, the difference-of-squares identity gives
\begin{equation}
\label{eq:Tcvm_approx}
|\widetilde T_{n,k_n}^{\CvM}-T_n^{\CvM}|
\leq n\varepsilon_{n,k_n}
\left(2\|\Delta_n\|_\infty+\varepsilon_{n,k_n}\right).
\end{equation}
Under the null and the specified local alternatives, suppose that
$\|\Delta_n\|_\infty=O_P(n^{-1/2})$.
Then the sufficient approximation condition $\sqrt n\,\varepsilon_{n,k_n}=o_P(1)$
implies
\[
\widetilde T_{n,k_n}^{\KS}-T_n^{\KS}=o_P(1),
\qquad
\widetilde T_{n,k_n}^{\CvM}-T_n^{\CvM}=o_P(1).
\]
Consequently, whenever the exact-depth weak limits in Theorem \ref{thm:contiguous-one} are valid, Slutsky's theorem implies the same limits for the corresponding random-depth statistics (see \citet{vanderVaart1998}).

For the two-sample problem, the same argument applies with $n$ replaced by $N=n+m$ and $\varepsilon_{n,k_n}$ replaced by
\[
\varepsilon_{N,k_N}
=
\|D_{\sX,k_N}-D_{\sX}\|_\infty
+
\|D_{\sY,k_N}-D_{\sY}\|_\infty.
\]
Under the corresponding root-$N$ approximation condition, the weak limits in Theorem \ref{thm:contiguous-two}, when valid, also extend to the random-depth statistics. The associated local asymptotic power expressions carry over when the critical values converge to the corresponding null limiting quantiles and the alternative limiting distributions have no atoms at those quantiles.

\section{Finite sample level and power studies}
\label{sec:simulation}

In this section, we investigate the finite-sample performance of the proposed tests in terms of empirical size and power and compare their performance with several existing procedures. We use the R packages \texttt{mvtnorm} and \texttt{LaplacesDemon} to generate observations from multivariate normal, $t$, and Laplace distributions. Random half-space depth is computed using the \texttt{ddalpha} package, while the competing goodness-of-fit tests are implemented using \texttt{mvnTest} and other relevant R packages. The simulation results are based on 500 Monte Carlo replications, with critical values estimated using 500 bootstrap replications for each simulated sample. We consider dimensions $d\in\{2,6,10\}$. Throughout, $\bmu\in\bbR^d$ denotes a location vector, and $\bSigma$ denotes a $d\times d$ positive definite scale matrix.

\subsection{Goodness-of-fit problem}
For the goodness-of-fit problem (Problem \ref{problem:one-sample}), we consider the standard $d$-variate normal distribution $F_0=N_d(\zero_d,\bI_d)$ as the null distribution. The following models are considered to evaluate the empirical size and power of the proposed tests.

\begin{enumerate}[label=Model A.\arabic*., align=left]
\item Standard $d$-variate normal distribution $N_d(\zero_d,\bI_d)$, where $\zero_d=(0,\ldots,0)^\tp$ and $\bI_d$ is the $d\times d$ identity matrix.

\item A mixture of two $d$-variate normal distributions,
$0.8N_d(\zero_d,\bI_d)
+0.2N_d(2\mathbf{1}_d,\bI_d),$
where $\mathbf{1}_d$ denotes the $d$-dimensional vector of ones.

\item A mixture of two $d$-variate normal distributions, $0.8N_d(\zero_d,\bI_d)
+0.2N_d(\zero_d,\bSigma),$
where $\bSigma$ is a compound symmetric matrix with diagonal entries equal to $1$ and off-diagonal entries equal to $0.5$.

\item A $d$-variate $t$-distribution with location vector $\zero_d$, scale matrix $\bI_d$, and $3$ degrees of freedom, $t(\zero_{d}, \bI_{d}, 3)$.

\item Standard $d$-variate Cauchy distribution $C(\zero_{d}, \bI_{d})$ or $t(\zero_{d}, \bI_{d}, 1)$ with p.d.f. $f(\bx) = [\Gamma((d+1)/2)/(\sqrt{\pi}\Gamma(d/2))]\times (1+\|\bx\|^{2})^{-(d+1)/2}$, where ${\bf x}\in\mathbb{R}^{d}$.

\item A spherically symmetric $d$-variate Laplace distribution $L(\zero_{d}, \bI_{d})$ with density $f(\bx)=
\frac{\Gamma(d/2)}
{2\Gamma(d)\pi^{d/2}}
\exp(-\|\bx\|),
$ where $\bx\in\bbR^d$.
\end{enumerate}

Model A.1 represents the null distribution, whereas Models A.2--A.6 represent alternatives involving location contamination, covariance contamination, and departures from Gaussian tail behavior. We consider sample sizes $n\in\{25, 50, 100, 300, 500\}$ and a nominal significance level of $\alpha=0.05$. The proposed tests, denoted by KS.depth and CvM.depth, are compared with the Anderson--Darling (AD), Cram\'er--von Mises (CvM), Doornik--Hansen (DH), Henze--Zirkler (HZ), and Royston (R) tests, together with the $\chi^2$-type tests of McCulloch (M), Nikulin--Rao--Robson (NRR), and Dzhaparidze--Nikulin (DN).

Tables \ref{tab:one-sample2}, \ref{tab:one-sample6}, and \ref{tab:one-sample10} summarize the Monte Carlo results for the goodness-of-fit tests in dimensions $d=2,6$, and $10$, respectively. The reported values represent the proportion of empirical rejection of the null hypothesis. For Model A.1, these frequencies correspond to the empirical size of the tests, whereas for Models A.2--A.6, they represent the empirical power under different alternatives. We examine how the performance of the proposed tests varies with sample size, dimension, and the underlying distribution, with particular attention to their ability to detect departures from the null under the mixture alternatives in Models A.2 and A.3. The comparison with existing procedures also allows us to assess whether the proposed depth-based KS and CvM tests offer advantages under particular alternatives while maintaining satisfactory control of the nominal significance level.

\begin{table}
\footnotesize
\centering
\caption{Goodness-of-fit test: Observed relative frequency for rejecting the null, $d=2$.}
\label{tab:one-sample2}
\begin{tabular}{rrrrrrrrrrr}
\toprule
$n$ & KS.depth & CvM.depth & AD & CvM & DH & HZ & R & M & NRR & DN\\
\midrule
\multicolumn{11}{l}{Model A.1. $H_{0}: \bX \sim N_{2}(\zero_{2}, \bI_{2})$ against $H_{1}: \bX \sim N_{2}(\zero_{2}, \bI_{2})$}\\
\midrule
  25 & 0.036 & 0.056 & 0.040 & 0.024 & 0.054 & 0.042 & 0.056 & 0.036 & 0.036 & 0.038 \\ 
  50 & 0.050 & 0.064 & 0.052 & 0.048 & 0.054 & 0.060 & 0.050 & 0.030 & 0.056 & 0.058 \\ 
  100 & 0.056 & 0.064 & 0.048 & 0.052 & 0.060 & 0.052 & 0.062 & 0.054 & 0.050 & 0.042 \\ 
  300 & 0.062 & 0.066 & 0.050 & 0.042 & 0.072 & 0.044 & 0.052 & 0.030 & 0.046 & 0.052 \\ 
  500 & 0.074 & 0.056 & 0.036 & 0.036 & 0.062 & 0.042 & 0.056 & 0.052 & 0.044 & 0.060 \\ 
\midrule
\multicolumn{11}{l}{Model A.2. $H_{0}: \bX \sim N_{2}(\zero_{2}, \bI_{2})$ against $H_{1}: \bX \sim 0.8N_{2}(\zero_{2}, \bI_{2}) + 0.2N_{2}(5\textbf{1}_{2}, \bI_{2})$}\\
\midrule
  25 & 0.712 & 0.938 & 0.202 & 0.180 & 0.140 & 0.970 & 0.996 & 0.118 & 0.134 & 0.090 \\ 
  50 & 0.918 & 0.994 & 0.252 & 0.250 & 0.204 & 1.000 & 1.000 & 0.100 & 0.154 & 0.124 \\ 
  100 & 0.986 & 1.000 & 0.288 & 0.326 & 0.488 & 1.000 & 1.000 & 0.138 & 0.260 & 0.236 \\ 
  300 & 1.000 & 1.000 & 0.632 & 0.636 & 0.986 & 1.000 & 1.000 & 0.148 & 0.658 & 0.626 \\ 
  500 & 1.000 & 1.000 & 0.808 & 0.810 & 1.000 & 1.000 & 1.000 & 0.160 & 0.834 & 0.824 \\ 
\midrule
\multicolumn{11}{l}{Model A.3. $H_{0}: \bX \sim N_{2}(\zero_{2}, \bI_{2})$ against $H_{1}: \bX \sim 0.8N_{2}(\zero_{2}, \bI_{2}) + 0.2N_{2}(\zero_{2}, \bSigma)$}\\
\midrule
  25 & 0.470 & 0.670 & 0.062 & 0.054 & 0.052 & 0.038 & 0.060 & 0.032 & 0.044 & 0.056 \\ 
  50 & 0.564 & 0.792 & 0.072 & 0.072 & 0.054 & 0.050 & 0.058 & 0.052 & 0.058 & 0.052 \\ 
  100 & 0.550 & 0.786 & 0.048 & 0.042 & 0.054 & 0.036 & 0.036 & 0.054 & 0.042 & 0.036 \\ 
  300 & 0.610 & 0.852 & 0.068 & 0.042 & 0.032 & 0.058 & 0.028 & 0.050 & 0.034 & 0.048 \\ 
  500 & 0.612 & 0.874 & 0.074 & 0.064 & 0.050 & 0.056 & 0.048 & 0.068 & 0.056 & 0.056 \\  
\midrule
\multicolumn{11}{l}{Model A.4. $H_{0}: \bX \sim N_{2}(\zero_{2}, \bI_{2})$ against $H_{1}: \bX \sim t(\zero_{2}, \bI_{2}, 3)$}\\
\midrule
  25 & 0.514 & 0.698 & 0.530 & 0.488 & 0.620 & 0.588 & 0.542 & 0.472 & 0.396 & 0.202 \\ 
  50 & 0.770 & 0.924 & 0.866 & 0.852 & 0.874 & 0.832 & 0.806 & 0.812 & 0.774 & 0.446 \\ 
  100 & 0.940 & 0.994 & 0.986 & 0.986 & 0.984 & 0.964 & 0.954 & 0.970 & 0.968 & 0.772 \\ 
  300 & 1.000 & 1.000 & 1.000 & 1.000 & 1.000 & 1.000 & 1.000 & 1.000 & 1.000 & 1.000 \\ 
  500 & 1.000 & 1.000 & 1.000 & 1.000 & 1.000 & 1.000 & 1.000 & 1.000 & 1.000 & 1.000 \\ 
\midrule
\multicolumn{11}{l}{Model A.5. $H_{0}: \bX \sim N_{2}(\zero_{2}, \bI_{2})$ against $H_{1}: \bX \sim C(\zero_{2}, \bI_{2})$}\\
\midrule
  25 & 0.970 & 0.996 & 0.988 & 0.988 & 0.972 & 0.990 & 0.968 & 0.944 & 0.964 & 0.888 \\ 
  50 & 1.000 & 1.000 & 1.000 & 1.000 & 1.000 & 1.000 & 1.000 & 1.000 & 1.000 & 0.998 \\ 
  100 & 1.000 & 1.000 & 1.000 & 1.000 & 1.000 & 1.000 & 1.000 & 1.000 & 1.000 & 1.000 \\ 
  300 & 1.000 & 1.000 & 1.000 & 1.000 & 1.000 & 1.000 & 1.000 & 1.000 & 1.000 & 1.000 \\ 
  500 & 1.000 & 1.000 & 1.000 & 1.000 & 1.000 & 1.000 & 1.000 & 1.000 & 1.000 & 1.000 \\
\midrule
\multicolumn{11}{l}{Model A.6. $H_{0}: \bX \sim N_{2}(\zero_{2}, \bI_{2})$ against $H_{1}: \bX \sim L(\zero_{2}, \bI_{2})$}\\
\midrule
  25 & 0.404 & 0.652 & 0.562 & 0.492 & 0.484 & 0.530 & 0.402 & 0.254 & 0.324 & 0.224 \\ 
  50 & 0.708 & 0.914 & 0.884 & 0.852 & 0.740 & 0.818 & 0.702 & 0.610 & 0.722 & 0.536 \\ 
  100 & 0.954 & 0.994 & 0.994 & 0.990 & 0.942 & 0.980 & 0.936 & 0.896 & 0.972 & 0.876 \\ 
  300 & 1.000 & 1.000 & 1.000 & 1.000 & 1.000 & 1.000 & 1.000 & 1.000 & 1.000 & 1.000 \\ 
  500 & 1.000 & 1.000 & 1.000 & 1.000 & 1.000 & 1.000 & 1.000 & 1.000 & 1.000 & 1.000 \\ 
\bottomrule
\end{tabular}
\end{table}

\begin{table}
\footnotesize
\centering
\caption{Goodness-of-fit test: Observed relative frequency for rejecting the null, $d=6$.}
\label{tab:one-sample6}
\begin{tabular}{rrrrrrrrrrr}
\toprule
$n$ & KS.depth & CvM.depth & AD & CvM & DH & HZ & R & M & NRR & DN \\ 
\midrule
\multicolumn{11}{l}{Model A.1. $H_{0}: \bX \sim N_{6}(\zero_{6}, \bI_{6})$ against $H_{1}: \bX \sim N_{6}(\zero_{6}, \bI_{6})$}\\
\midrule
  25 & 0.064 & 0.032 & 0.048 & 0.048 & 0.060 & 0.040 & 0.050 & 0.044 & 0.052 & 0.070 \\ 
  50 & 0.044 & 0.054 & 0.054 & 0.050 & 0.044 & 0.064 & 0.048 & 0.048 & 0.070 & 0.074 \\ 
  100 & 0.034 & 0.022 & 0.052 & 0.054 & 0.040 & 0.036 & 0.020 & 0.058 & 0.060 & 0.062 \\ 
  300 & 0.030 & 0.010 & 0.050 & 0.048 & 0.048 & 0.050 & 0.036 & 0.046 & 0.058 & 0.062 \\ 
  500 & 0.044 & 0.040 & 0.036 & 0.034 & 0.042 & 0.048 & 0.054 & 0.036 & 0.040 & 0.046 \\
\midrule
\multicolumn{11}{l}{Model A.2. $H_{0}: \bX \sim N_{6}(\zero_{6}, \bI_{6})$ against $H_{1}: \bX \sim 0.8N_{6}(\zero_{6}, \bI_{6}) + 0.2N_{6}(5\textbf{1}_{6}, \bI_{6})$}\\
\midrule
  25 & 0.968 & 0.980 & 0.039 & 0.039 & 0.039 & 0.324 & 1.000 & 0.039 & 0.073 & 0.078 \\ 
  50 & 0.994 & 1.000 & 0.090 & 0.080 & 0.068 & 0.932 & 1.000 & 0.046 & 0.066 & 0.070 \\ 
  100 & 0.998 & 1.000 & 0.084 & 0.072 & 0.066 & 1.000 & 1.000 & 0.064 & 0.058 & 0.066 \\ 
  300 & 1.000 & 1.000 & 0.146 & 0.138 & 0.108 & 1.000 & 1.000 & 0.056 & 0.112 & 0.104 \\ 
  500 & 1.000 & 1.000 & 0.186 & 0.176 & 0.172 & 1.000 & 1.000 & 0.096 & 0.168 & 0.160 \\ 
\midrule
\multicolumn{11}{l}{Model A.3. $H_{0}: \bX \sim N_{6}(\zero_{6}, \bI_{6})$ against $H_{1}: \bX \sim 0.8N_{6}(\zero_{6}, \bI_{6}) + 0.2N_{6}(\zero_{6}, \bSigma)$}\\
\midrule
  25 & 0.954 & 0.956 & 0.022 & 0.022 & 0.046 & 0.049 & 0.037 & 0.046 & 0.051 & 0.066 \\ 
  50 & 0.954 & 0.984 & 0.032 & 0.024 & 0.040 & 0.060 & 0.046 & 0.044 & 0.044 & 0.056 \\ 
  100 & 0.960 & 0.996 & 0.058 & 0.038 & 0.050 & 0.050 & 0.026 & 0.056 & 0.048 & 0.048 \\ 
  300 & 0.968 & 0.998 & 0.172 & 0.162 & 0.052 & 0.112 & 0.026 & 0.104 & 0.116 & 0.098 \\ 
  500 & 0.970 & 1.000 & 0.270 & 0.240 & 0.050 & 0.136 & 0.042 & 0.126 & 0.168 & 0.122 \\ 
\midrule
\multicolumn{11}{l}{Model A.4. $H_{0}: \bX \sim N_{6}(\zero_{6}, \bI_{6})$ against $H_{1}: \bX \sim t(\zero_{6}, \bI_{6}, 3)$}\\
\midrule  
  25 & 0.730 & 0.790 & 0.668 & 0.544 & 0.586 & 0.766 & 0.480 & 0.270 & 0.408 & 0.292 \\ 
  50 & 0.956 & 0.982 & 0.994 & 0.988 & 0.956 & 0.976 & 0.902 & 0.918 & 0.976 & 0.872 \\ 
  100 & 0.998 & 0.998 & 1.000 & 1.000 & 1.000 & 1.000 & 0.998 & 0.996 & 1.000 & 1.000 \\ 
  300 & 1.000 & 1.000 & 1.000 & 1.000 & 1.000 & 1.000 & 1.000 & 1.000 & 1.000 & 1.000 \\ 
  500 & 1.000 & 1.000 & 1.000 & 1.000 & 1.000 & 1.000 & 1.000 & 1.000 & 1.000 & 1.000 \\
\midrule
\multicolumn{11}{l}{Model A.5. $H_{0}: \bX \sim N_{6}(\zero_{6}, \bI_{6})$ against $H_{1}: \bX \sim C(\zero_{6}, \bI_{6})$}\\
\midrule
  25 & 0.994 & 0.998 & 0.998 & 0.988 & 0.984 & 0.998 & 0.968 & 0.876 & 0.974 & 0.944 \\ 
  50 & 1.000 & 1.000 & 1.000 & 1.000 & 1.000 & 1.000 & 1.000 & 1.000 & 1.000 & 1.000 \\ 
  100 & 1.000 & 1.000 & 1.000 & 1.000 & 1.000 & 1.000 & 1.000 & 1.000 & 1.000 & 1.000 \\ 
  300 & 1.000 & 1.000 & 1.000 & 1.000 & 1.000 & 1.000 & 1.000 & 1.000 & 1.000 & 1.000 \\ 
  500 & 1.000 & 1.000 & 1.000 & 1.000 & 1.000 & 1.000 & 1.000 & 1.000 & 1.000 & 1.000 \\  
\midrule
\multicolumn{11}{l}{Model A.6. $H_{0}: \bX \sim N_{6}(\zero_{6}, \bI_{6})$ against $H_{1}: \bX \sim L(\zero_{6}, \bI_{6})$}\\
\midrule
  25 & 0.656 & 0.912 & 0.828 & 0.590 & 0.568 & 0.896 & 0.438 & 0.080 & 0.400 & 0.418 \\ 
  50 & 0.910 & 0.996 & 1.000 & 0.990 & 0.942 & 1.000 & 0.854 & 0.682 & 0.966 & 0.930 \\ 
  100 & 1.000 & 1.000 & 1.000 & 1.000 & 1.000 & 1.000 & 1.000 & 0.982 & 1.000 & 1.000 \\ 
  300 & 1.000 & 1.000 & 1.000 & 1.000 & 1.000 & 1.000 & 1.000 & 1.000 & 1.000 & 1.000 \\ 
  500 & 1.000 & 1.000 & 1.000 & 1.000 & 1.000 & 1.000 & 1.000 & 1.000 & 1.000 & 1.000 \\
\bottomrule
\end{tabular}
\end{table}

\begin{table}
\footnotesize
\centering
\caption{Goodness-of-fit test: Observed relative frequency for rejecting the null, $d=10$.}
\label{tab:one-sample10}
\begin{tabular}{rrrrrrrrrrr}
 \toprule
$n$ & KS.depth & CvM.depth & AD & CvM & DH & HZ & R & M & NRR & DN \\ 
\midrule
\multicolumn{11}{l}{Model A.1. $H_{0}: \bX \sim N_{10}(\zero_{10}, \bI_{10})$ against $H_{1}: \bX \sim N_{10}(\zero_{10}, \bI_{10})$}\\
\midrule
  25 & 0.040 & 0.040 & 0.056 & 0.062 & 0.052 & 0.042 & 0.072 & 0.048 & 0.152 & 0.190 \\ 
  50 & 0.040 & 0.018 & 0.050 & 0.048 & 0.048 & 0.054 & 0.056 & 0.052 & 0.076 & 0.100 \\ 
  100 & 0.024 & 0.004 & 0.044 & 0.034 & 0.040 & 0.040 & 0.042 & 0.046 & 0.058 & 0.056 \\ 
  300 & 0.026 & 0.016 & 0.052 & 0.048 & 0.068 & 0.050 & 0.066 & 0.068 & 0.052 & 0.036 \\ 
  500 & 0.022 & 0.014 & 0.058 & 0.070 & 0.042 & 0.064 & 0.044 & 0.050 & 0.056 & 0.066 \\ 
\midrule
\multicolumn{11}{l}{Model A.2. $H_{0}: \bX \sim N_{10}(\zero_{10}, \bI_{10})$ against $H_{1}: \bX \sim 0.8N_{10}(\zero_{10}, \bI_{10}) + 0.2N_{10}(5\textbf{1}_{10}, \bI_{10})$}\\
\midrule
 25 & 1.000 & 0.954 & 0.031 & 0.023 & 0.046 & 0.084 & 1.000 & 0.046 & 0.160 & 0.168 \\ 
  50 & 0.992 & 1.000 & 0.044 & 0.044 & 0.044 & 0.330 & 1.000 & 0.064 & 0.076 & 0.074 \\ 
  100 & 1.000 & 1.000 & 0.040 & 0.048 & 0.050 & 0.800 & 1.000 & 0.064 & 0.052 & 0.058 \\ 
  300 & 1.000 & 1.000 & 0.060 & 0.058 & 0.070 & 1.000 & 1.000 & 0.070 & 0.072 & 0.074 \\ 
  500 & 1.000 & 1.000 & 0.076 & 0.068 & 0.090 & 1.000 & 1.000 & 0.078 & 0.054 & 0.052 \\ 
\midrule
\multicolumn{11}{l}{Model A.3. $H_{0}: \bX \sim N_{10}(\zero_{10}, \bI_{10})$ against $H_{1}: \bX \sim 0.8N_{10}(\zero_{10}, \bI_{10}) + 0.2N_{10}(\zero_{10}, \bSigma)$}\\
\midrule
  25 & 1.000 & 0.992 & 0.023 & 0.023 & 0.031 & 0.053 & 0.069 & 0.069 & 0.076 & 0.107 \\ 
  50 & 0.982 & 0.980 & 0.012 & 0.014 & 0.050 & 0.074 & 0.054 & 0.042 & 0.046 & 0.046 \\ 
  100 & 0.974 & 0.956 & 0.040 & 0.024 & 0.052 & 0.078 & 0.044 & 0.040 & 0.042 & 0.038 \\ 
  300 & 0.870 & 0.678 & 0.312 & 0.224 & 0.092 & 0.182 & 0.076 & 0.090 & 0.160 & 0.142 \\ 
  500 & 0.698 & 0.392 & 0.578 & 0.446 & 0.082 & 0.308 & 0.070 & 0.114 & 0.274 & 0.250 \\ 
\midrule
\multicolumn{11}{l}{Model A.4. $H_{0}: \bX \sim N_{10}(\zero_{10}, \bI_{10})$ against $H_{1}: \bX \sim t(\zero_{10}, \bI_{10}, 3)$}\\
\midrule
   25 & 0.406 & 0.152 & 0.292 & 0.102 & 0.378 & 0.684 & 0.282 & 0.032 & 0.180 & 0.210 \\ 
  50 & 0.930 & 0.442 & 1.000 & 0.990 & 0.964 & 1.000 & 0.912 & 0.894 & 0.972 & 0.934 \\ 
  100 & 0.992 & 0.734 & 1.000 & 1.000 & 1.000 & 1.000 & 1.000 & 0.998 & 1.000 & 1.000 \\ 
  300 & 1.000 & 1.000 & 1.000 & 1.000 & 1.000 & 1.000 & 1.000 & 1.000 & 1.000 & 1.000 \\ 
  500 & 1.000 & 1.000 & 1.000 & 1.000 & 1.000 & 1.000 & 1.000 & 1.000 & 1.000 & 1.000 \\ 
\midrule
\multicolumn{11}{l}{Model A.5. $H_{0}: \bX \sim N_{10}(\zero_{10}, \bI_{10})$ against $H_{1}: \bX \sim C(\zero_{10}, \bI_{10})$}\\
\midrule
  25 & 0.946 & 0.390 & 0.988 & 0.920 & 0.934 & 1.000 & 0.864 & 0.102 & 0.850 & 0.862 \\ 
  50 & 1.000 & 0.962 & 1.000 & 1.000 & 1.000 & 1.000 & 1.000 & 1.000 & 1.000 & 1.000 \\ 
  100 & 1.000 & 1.000 & 1.000 & 1.000 & 1.000 & 1.000 & 1.000 & 1.000 & 1.000 & 1.000 \\ 
  300 & 1.000 & 1.000 & 1.000 & 1.000 & 1.000 & 1.000 & 1.000 & 1.000 & 1.000 & 1.000 \\ 
  500 & 1.000 & 1.000 & 1.000 & 1.000 & 1.000 & 1.000 & 1.000 & 1.000 & 1.000 & 1.000 \\ 
 \midrule
\multicolumn{11}{l}{Model A.6. $H_{0}: \bX \sim N_{10}(\zero_{10}, \bI_{10})$ against $H_{1}: \bX \sim L(\zero_{10}, \bI_{10})$}\\
\midrule
 25 & 0.442 & 0.084 & 0.738 & 0.284 & 0.456 & 0.936 & 0.358 & 0.224 & 0.418 & 0.362 \\ 
  50 & 0.878 & 0.114 & 1.000 & 1.000 & 0.958 & 1.000 & 0.926 & 0.410 & 0.972 & 0.972 \\ 
  100 & 0.996 & 0.186 & 1.000 & 1.000 & 1.000 & 1.000 & 1.000 & 0.956 & 1.000 & 1.000 \\ 
  300 & 1.000 & 0.994 & 1.000 & 1.000 & 1.000 & 1.000 & 1.000 & 1.000 & 1.000 & 1.000 \\ 
  500 & 1.000 & 1.000 & 1.000 & 1.000 & 1.000 & 1.000 & 1.000 & 1.000 & 1.000 & 1.000 \\ 
\bottomrule
\end{tabular}
\end{table}

\subsection{Two-sample testing problem}

In the two-sample setting (Problem~\ref{problem:two-sample}), we assess the empirical size and power of the proposed tests under differences in location. We consider independent samples of sizes $n$ and $m$, where $n \in \{50,100,300\}$ and the sample-size proportion $\lambda=n/(n+m)$ takes values in $\{0.3,0.5,0.8\}$. For each combination, $m$ is chosen as the nearest integer satisfying the specified proportion. 

Specifically, we consider the following simulation model.
\begin{enumerate}[align=left]
    \item[Model B.] The two independent samples are generated from
    \[
    F=N_d(\zero_d,\bI_d),
    \qquad
    G=N_d(\mu\mathbf{1}_d,\bI_d),
    \]
    where $\mathbf{1}_d$ denotes the $d$-dimensional vector of ones and $\mu\in\{0,0.5,1\}$ controls the magnitude of the location shift.
\end{enumerate}

When $\mu=0$, the two distributions coincide, allowing us to evaluate the empirical Type I error rate. For $\mu\in\{0.5,1\}$, the distributions differ in location, and the corresponding rejection frequencies estimate the empirical power. We compare the proposed depth-based Kolmogorov--Smirnov (KS.depth) and Cram\'er--von Mises (CvM.depth) tests.

Table~\ref{tab:two} summarizes the proportion of rejection for all competing procedures across the considered sample sizes, dimensions, sample-size proportions, and location shifts.

\begin{table}
\footnotesize
\centering
\caption{Two-sample test: Observed relative frequency for rejecting the null based on Model B.}
\label{tab:two}
\begin{tabular}{rrrrrrrrr}
\toprule
&&& \multicolumn{2}{c}{$\mu = 0$} & \multicolumn{2}{c}{$\mu = 0.5$} & \multicolumn{2}{c}{$\mu = 1$}\\
\cmidrule(lr){4-5}\cmidrule(lr){6-7}\cmidrule(lr){8-9}
 & n & m & KS.depth & CvM.depth & KS.depth & CvM.depth & KS.depth & CvM.depth \\ 
\midrule
\multicolumn{9}{l}{$d = 2$}\\
\midrule
\multirow{3}{*}{$\lambda = 0.3$}& 
  50 & 117 & 0.056 & 0.056 & 0.914 & 0.970 & 1.000 & 1.000 \\ 
  &100 & 234 & 0.038 & 0.048 & 1.000 & 1.000 & 1.000 & 1.000 \\ 
  &300 & 700 & 0.034 & 0.044 & 1.000 & 1.000 & 1.000 & 1.000 \\ 
\hdashline
\multirow{3}{*}{$\lambda = 0.5$}& 
  50 & 50 & 0.086 & 0.052 & 0.802 & 0.844 & 1.000 & 1.000 \\ 
  &100 & 100 & 0.044 & 0.046 & 0.988 & 0.996 & 1.000 & 1.000 \\ 
  &300 & 300 & 0.040 & 0.052 & 1.000 & 1.000 & 1.000 & 1.000 \\ 
\hdashline
\multirow{3}{*}{$\lambda = 0.8$}& 
  50 & 13 & 0.086 & 0.036 & 0.392 & 0.344 & 0.888 & 0.920 \\ 
  &100 & 25 & 0.076 & 0.056 & 0.676 & 0.758 & 0.996 & 0.998 \\ 
  &300 & 75 & 0.072 & 0.056 & 0.996 & 0.998 & 1.000 & 1.000 \\ 
\midrule
\multicolumn{9}{l}{$d = 6$}\\
\midrule
\multirow{3}{*}{$\lambda = 0.3$}& 
   50 & 117 & 0.056 & 0.014 & 0.976 & 0.958 & 1.000 & 1.000 \\ 
  &100 & 234 & 0.062 & 0.028 & 1.000 & 1.000 & 1.000 & 1.000 \\ 
  &300 & 700 & 0.060 & 0.052 & 1.000 & 1.000 & 1.000 & 1.000 \\ 
\hdashline
\multirow{3}{*}{$\lambda = 0.5$}& 
  50 & 50 & 0.120 & 0.000 & 0.990 & 0.384 & 1.000 & 0.854 \\ 
  &100 & 100 & 0.068 & 0.010 & 1.000 & 1.000 & 1.000 & 1.000 \\ 
  &300 & 300 & 0.056 & 0.042 & 1.000 & 1.000 & 1.000 & 1.000 \\ 
\hdashline
\multirow{3}{*}{$\lambda = 0.8$}& 
  50 & 13 & 0.328 & 0.000 & 0.826 & 0.000 & 0.900 & 0.000 \\ 
  &100 & 25 & 0.130 & 0.004 & 0.954 & 0.238 & 1.000 & 0.650 \\ 
  &300 & 75 & 0.072 & 0.042 & 1.000 & 1.000 & 1.000 & 1.000 \\ 
 \midrule
\multicolumn{9}{l}{$d = 10$}\\
\midrule
\multirow{3}{*}{$\lambda = 0.3$}& 
  50 & 117 & 0.102 & 0.000 & 0.998 & 0.038 & 1.000 & 0.152 \\ 
  &100 & 234 & 0.054 & 0.002 & 1.000 & 0.998 & 1.000 & 1.000 \\ 
  &300 & 700 & 0.044 & 0.010 & 1.000 & 1.000 & 1.000 & 1.000 \\ 
\hdashline
\multirow{3}{*}{$\lambda = 0.5$}& 
  50 & 50 & 0.128 & 0.000 & 1.000 & 0.000 & 1.000 & 0.000 \\ 
  &100 & 100 & 0.070 & 0.000 & 1.000 & 0.498 & 1.000 & 0.878 \\ 
  &300 & 300 & 0.042 & 0.004 & 1.000 & 1.000 & 1.000 & 1.000 \\ 
\hdashline
\multirow{3}{*}{$\lambda = 0.8$}& 
  50 & 13 & 0.546 & 0.000 & 0.898 & 0.000 & 0.896 & 0.000 \\ 
  &100 & 25 & 0.134 & 0.000 & 0.994 & 0.000 & 1.000 & 0.000 \\ 
  &300 & 75 & 0.068 & 0.004 & 1.000 & 0.986 & 1.000 & 1.000 \\ 
\bottomrule
\end{tabular}
\end{table}

\section{Real data analysis}
\label{sec:real-data}

To illustrate the practical applicability of the proposed tests, we analyze two well-known datasets.

\subsection{\textit{Fisher's Iris data}}

The Iris dataset, available in base R \citep{R}, consists of three multivariate samples corresponding to three species: \textit{Iris setosa}, \textit{Iris virginica}, and \textit{Iris versicolor}, with 50 observations per species. For each species, sepal length and sepal width are measured in centimeters.

We investigate whether the joint distribution of sepal length and sepal width for each species is consistent with a bivariate normal distribution. This is formulated as a goodness-of-fit testing problem, where $F_0$ denotes a bivariate normal distribution with unknown mean vector $\bmu$ and covariance matrix $\bSigma$. For each species, these parameters are estimated using the corresponding sample mean vector and covariance matrix.

\begin{figure}
\centering
\subfloat[\textit{Iris setosa}]{%
\resizebox*{0.33\textwidth}{!}{\includegraphics[width=\textwidth]{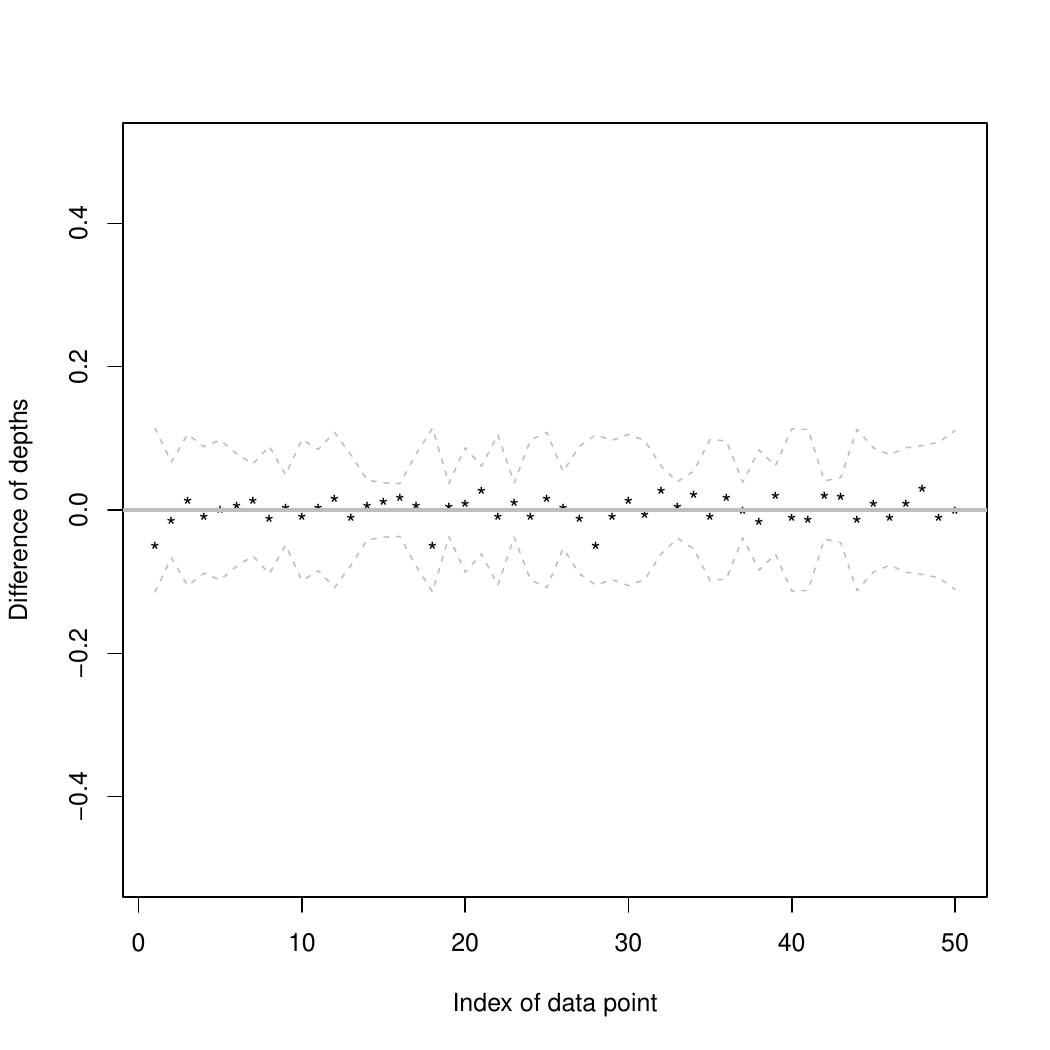}}}
\hfill
\subfloat[\textit{Iris virginica}]{%
\resizebox*{0.33\textwidth}{!}{\includegraphics[width=\textwidth]{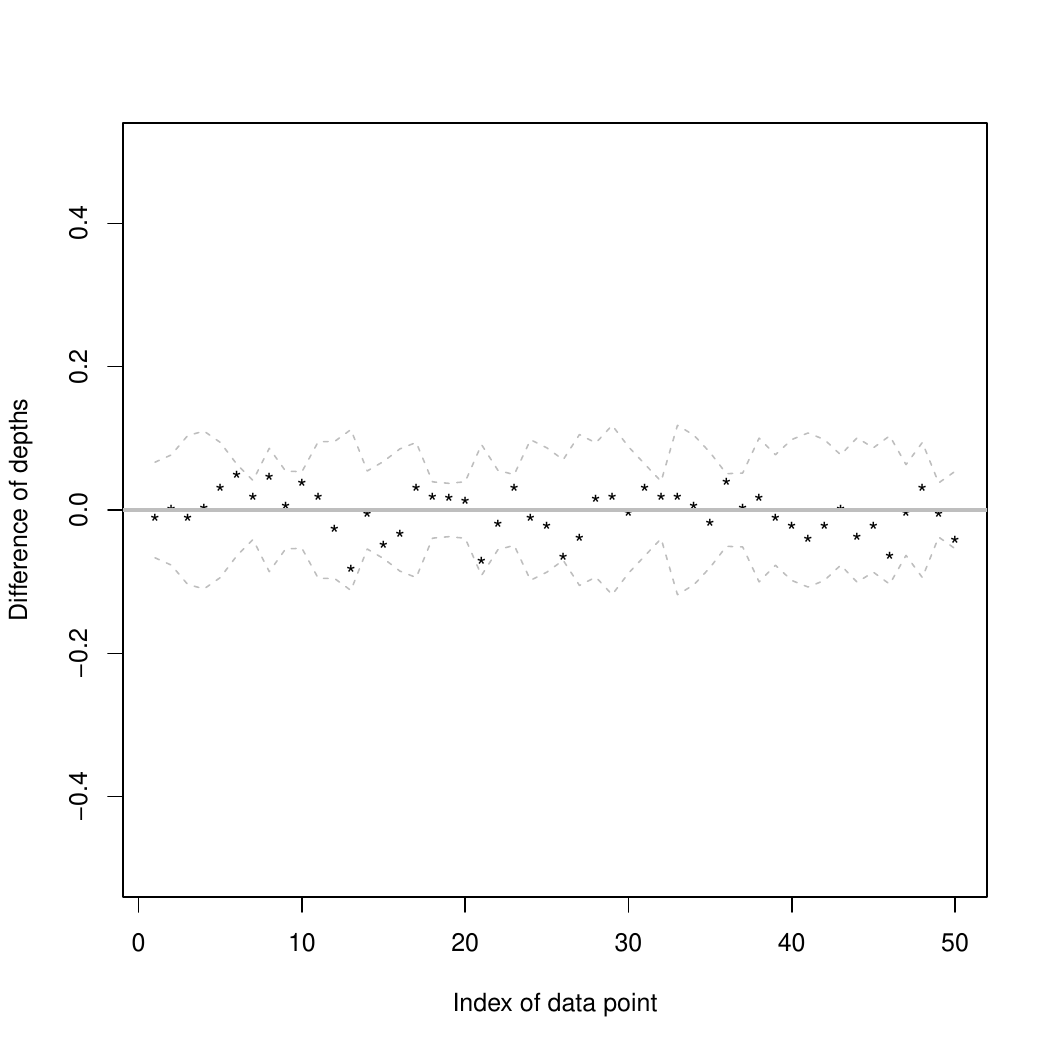}}}
\hfill
\subfloat[\textit{Iris versicolor}]{%
\resizebox*{0.33\textwidth}{!}{\includegraphics[width=\textwidth]{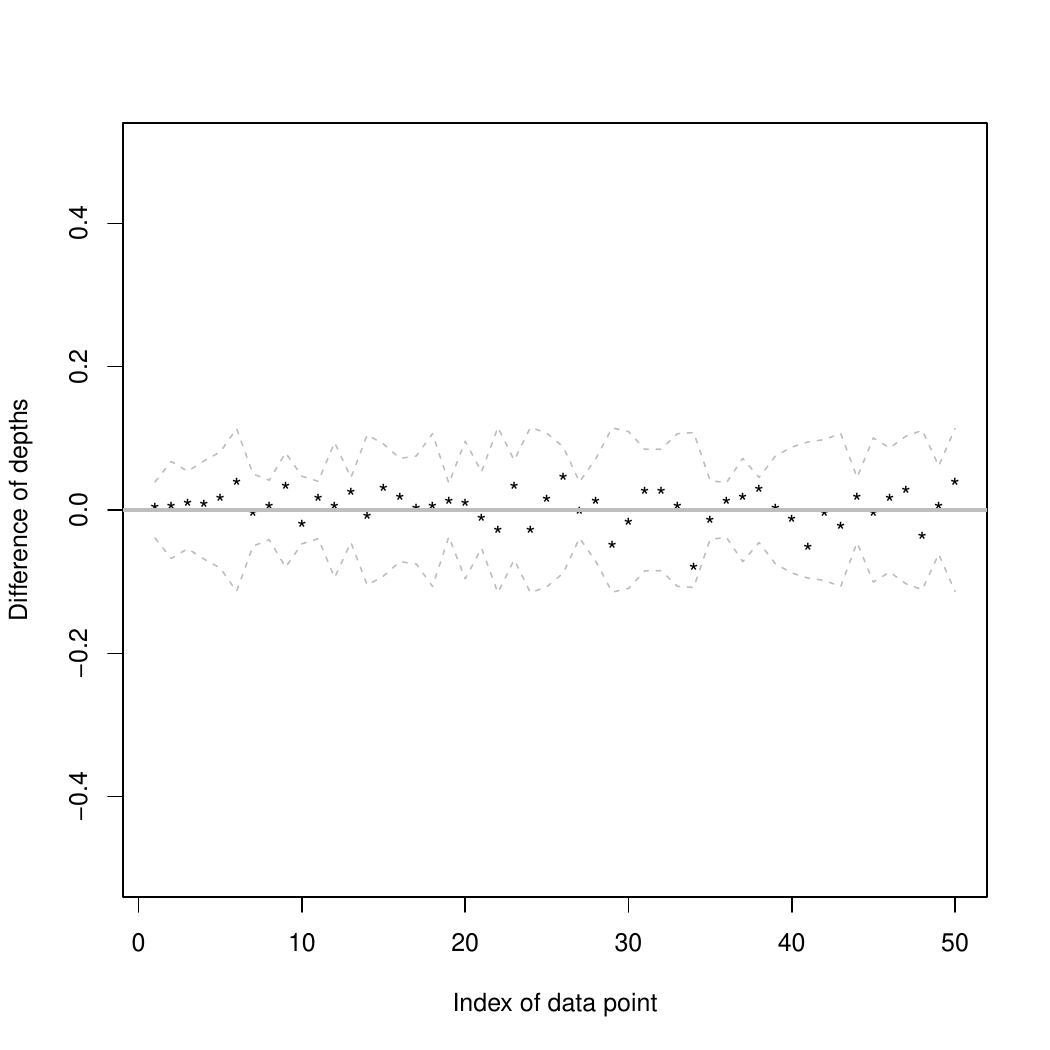}}}
\caption{Goodness-of-fit analysis of the Iris data. Data-depth discrepancy plots for \textit{Iris setosa}, \textit{Iris virginica}, and \textit{Iris versicolor} are presented for assessing bivariate normality. The dotted gray curves indicate the two-standard-deviation reference bands for the depth discrepancies.}
\label{fig:one-sample-iris}
\end{figure}

The DDD plots for the three species are presented in Figure \ref{fig:one-sample-iris}. Most of the plotted discrepancies are concentrated around the horizontal reference line, suggesting agreement between the standardized observations and the standard bivariate normal distribution.

The proposed goodness-of-fit tests for $H_0:F=F_0$ against $H_1:F\neq F_0$ yield relatively high empirical $p$-values for all three species: $0.220$ (KS) and $0.338$ (CvM) for \textit{Iris setosa}; $0.350$ (KS) and $0.358$ (CvM) for \textit{Iris virginica}; and $0.192$ (KS) and $0.118$ (CvM) for \textit{Iris versicolor}. Thus, the null hypothesis is not rejected for any of the three species, suggesting that the bivariate normal model provides a reasonable fit to the sepal measurements. Related findings concerning multivariate normality of the Iris data have also been reported in Section 4.2 of \citet{dhar2014comparison}.

\subsection{\textit{gilgais} data}
\label{gilgais}

The \textit{gilgais} dataset, available in the \texttt{MASS} package in R, was collected through a line-transect survey in the Gilgai region of New South Wales, Australia \citep{webster1977spectral}. The dataset contains measurements from 365 sampling locations spaced four meters apart. Electrical conductivity (mS/cm), pH, and chloride concentration (ppm) were measured at three depths below the surface: 0--10 cm, 30--40 cm, and 80--90 cm.

We first investigate whether the joint distribution of these three variables at each depth follows a trivariate normal distribution. As in the previous example, this is formulated as a goodness-of-fit testing problem, where $F_0$ denotes a trivariate normal distribution with unknown mean vector $\bmu$ and covariance matrix $\bSigma$. These parameters are estimated separately for each depth using the corresponding maximum likelihood estimates. The observations are then standardized using the estimated mean vectors and covariance matrices.

\begin{figure}
\centering
\subfloat[Depth 0--10 cm]{%
\resizebox*{0.3\textwidth}{!}{\includegraphics[width=\textwidth]{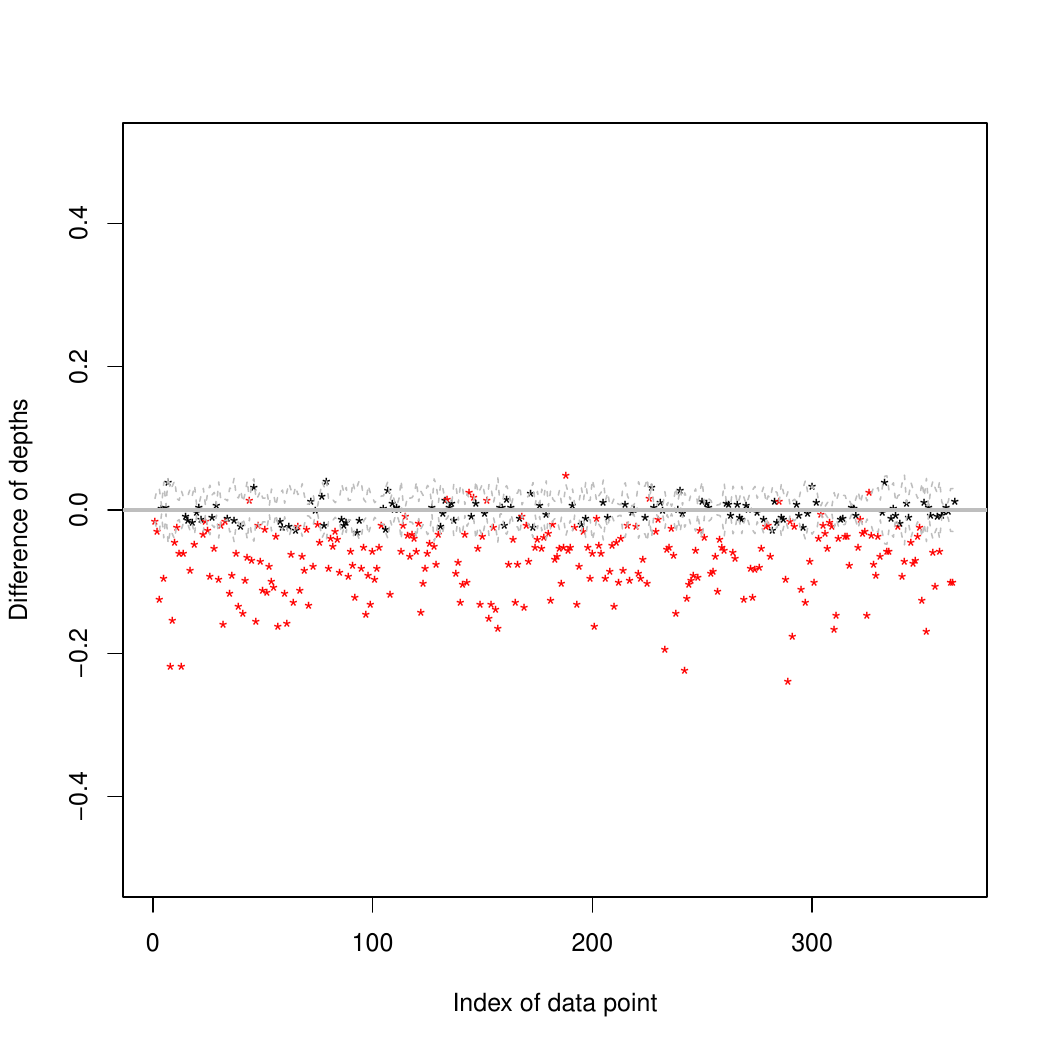}}}
\hfill
\subfloat[Depth 30--40 cm]{%
\resizebox*{0.3\textwidth}{!}{\includegraphics[width=\textwidth]{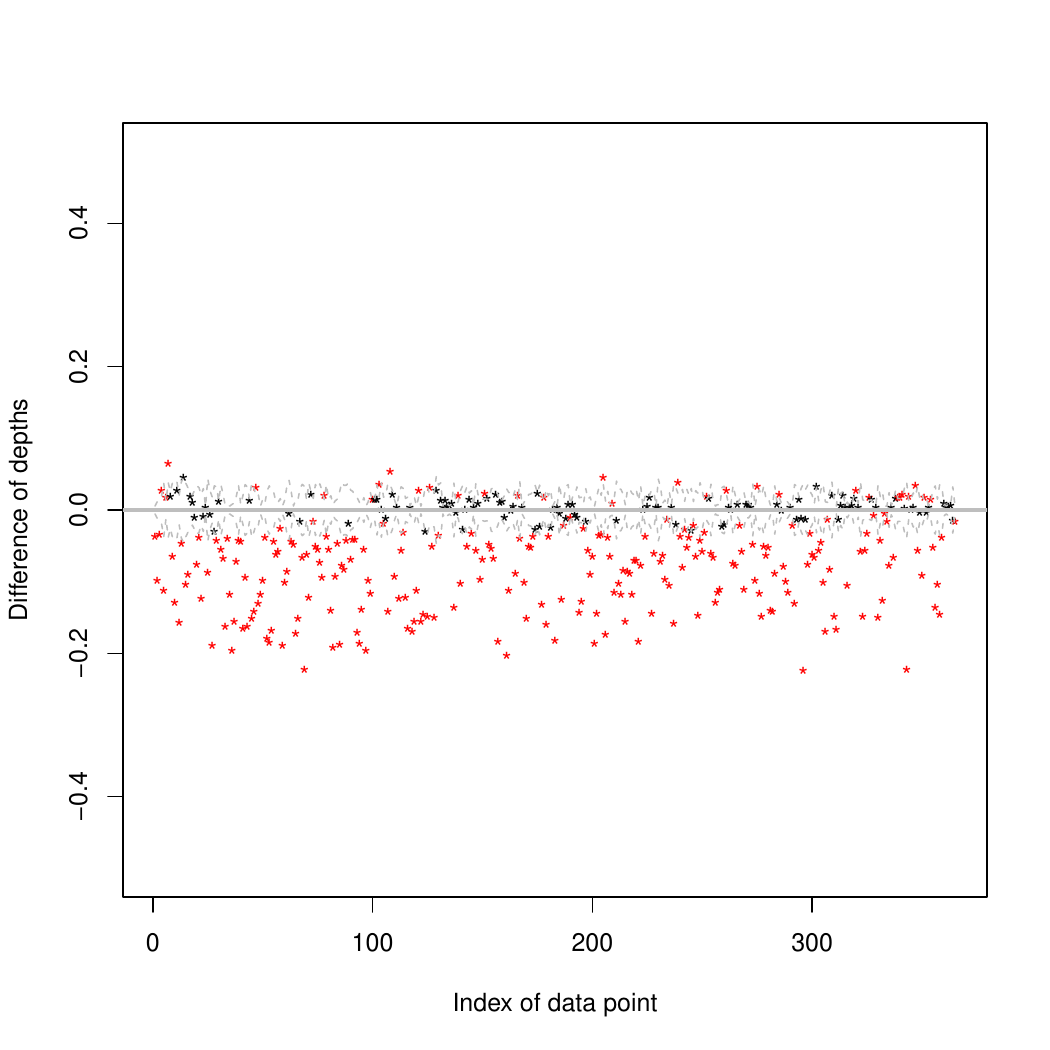}}}
\hfill
\subfloat[Depth 80--90 cm]{%
\resizebox*{0.3\textwidth}{!}{\includegraphics[width=\textwidth]{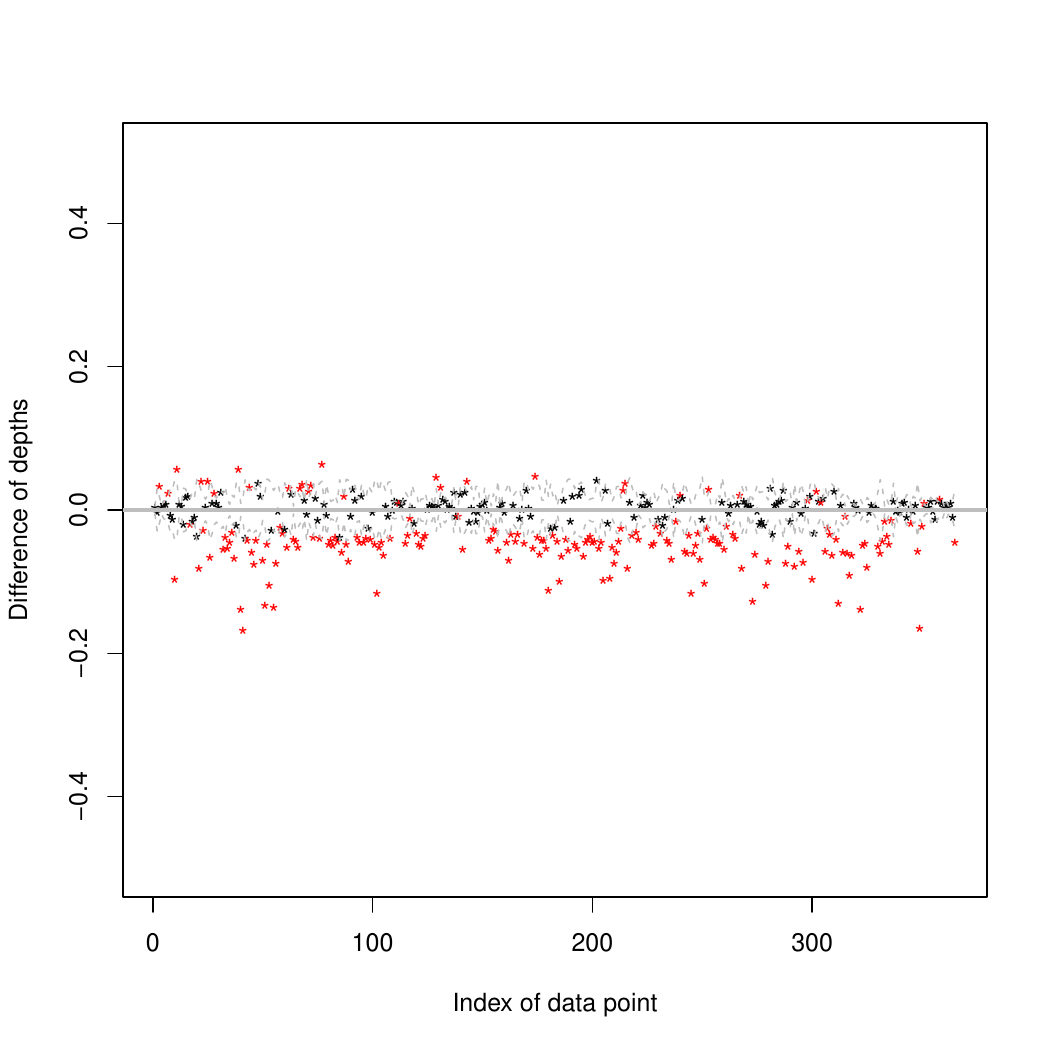}}}
\caption{Goodness-of-fit analysis of the \textit{gilgais} data. Data-depth discrepancy plots for measurements at depths of 0--10 cm, 30--40 cm, and 80--90 cm below the surface are presented for assessing trivariate normality. The dotted gray curves indicate the two-standard-deviation reference bands for the depth discrepancies.}
\label{Fig:gilgais-nromality}
\end{figure}

The resulting DDD plots are presented in Figure \ref{Fig:gilgais-nromality}. A substantial proportion of the plotted discrepancies lie away from the horizontal reference line, suggesting departures from trivariate normality. Similar findings have been reported by \citet{venables.ripley:modern}. Moreover, the proposed goodness-of-fit tests for $H_0:F=F_0$ against $H_1:F\neq F_0$ yield empirical $p$-values reported as zero for all three depth intervals, further supporting the graphical findings.

\begin{figure}
\centering
\subfloat[0--10 cm versus 30--40 cm]{%
\resizebox*{0.5\textwidth}{!}{\includegraphics[width=\textwidth]{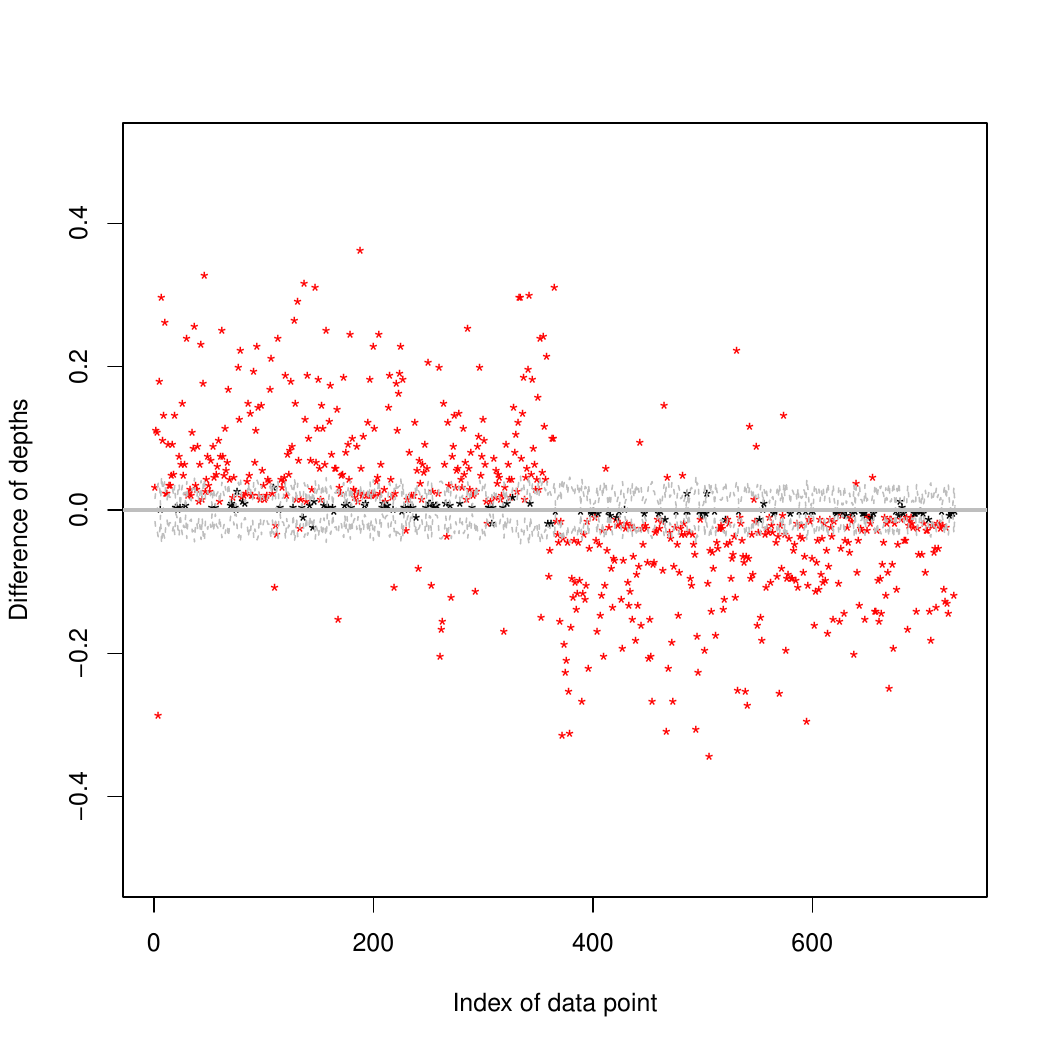}}}
\hfill
\subfloat[0--10 cm versus 80--90 cm]{%
\resizebox*{0.5\textwidth}{!}{\includegraphics[width=\textwidth]{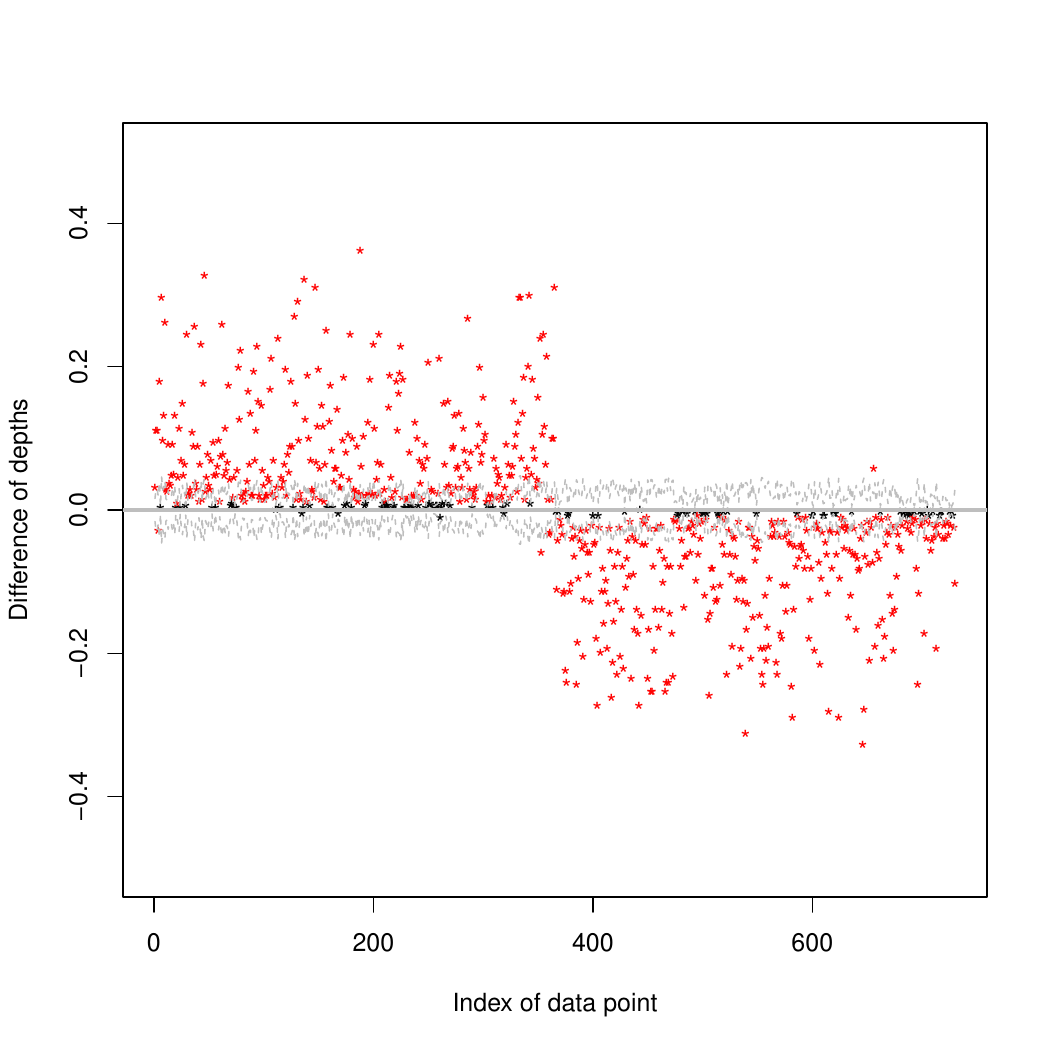}}}
\caption{Two-sample analysis of the \textit{gilgais} data. Data-depth discrepancy plots comparing measurements at depths of 0--10 cm versus 30--40 cm (left) and 0--10 cm versus 80--90 cm (right). The dotted gray curves indicate the two-standard-deviation reference bands for the depth discrepancies.}
\label{Fig:gilgais-nromality-two}
\end{figure}

\begin{figure}
\centering
\subfloat[Depth 0--10 cm]{%
\resizebox*{0.33\textwidth}{!}{\includegraphics[width=\textwidth]{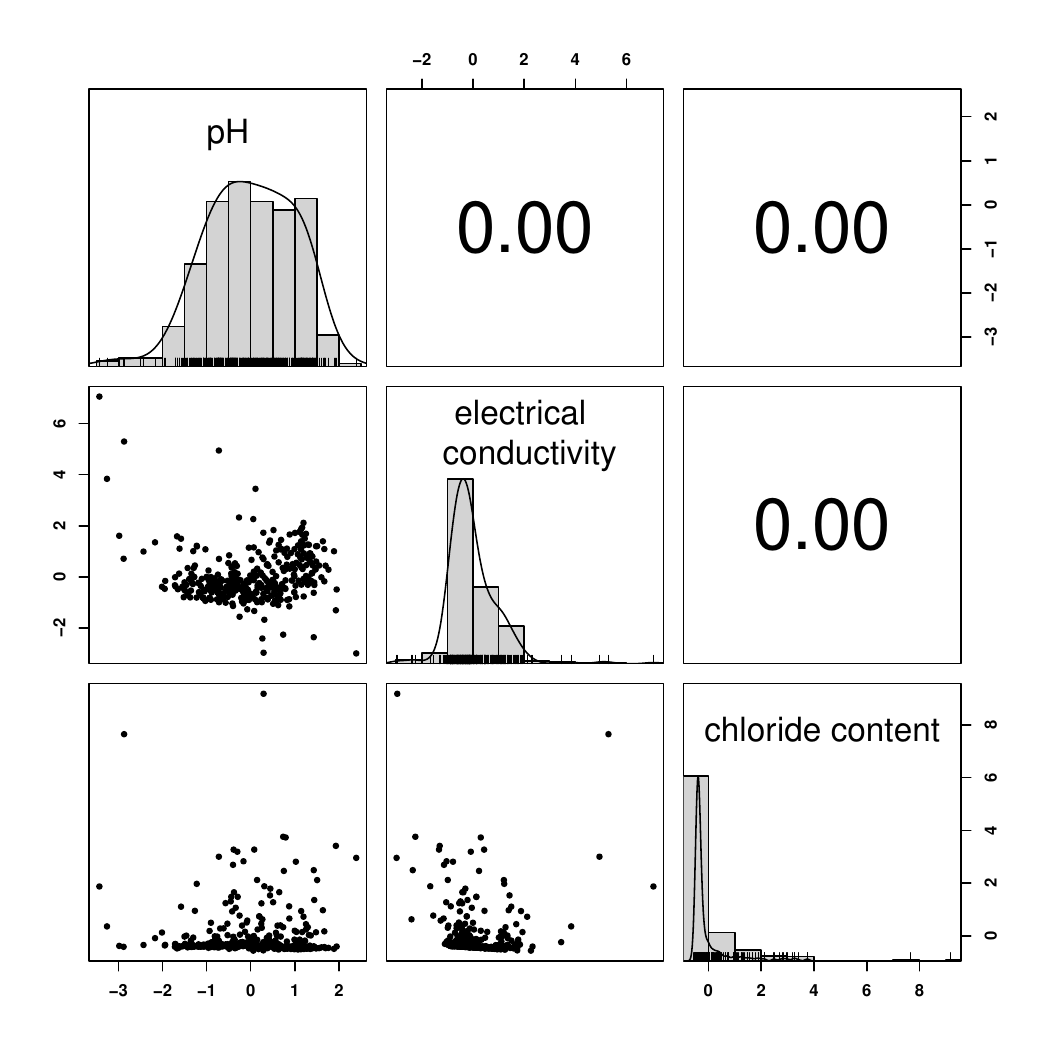}}}
\hfill
\subfloat[Depth 30--40 cm]{%
\resizebox*{0.33\textwidth}{!}{\includegraphics[width=\textwidth]{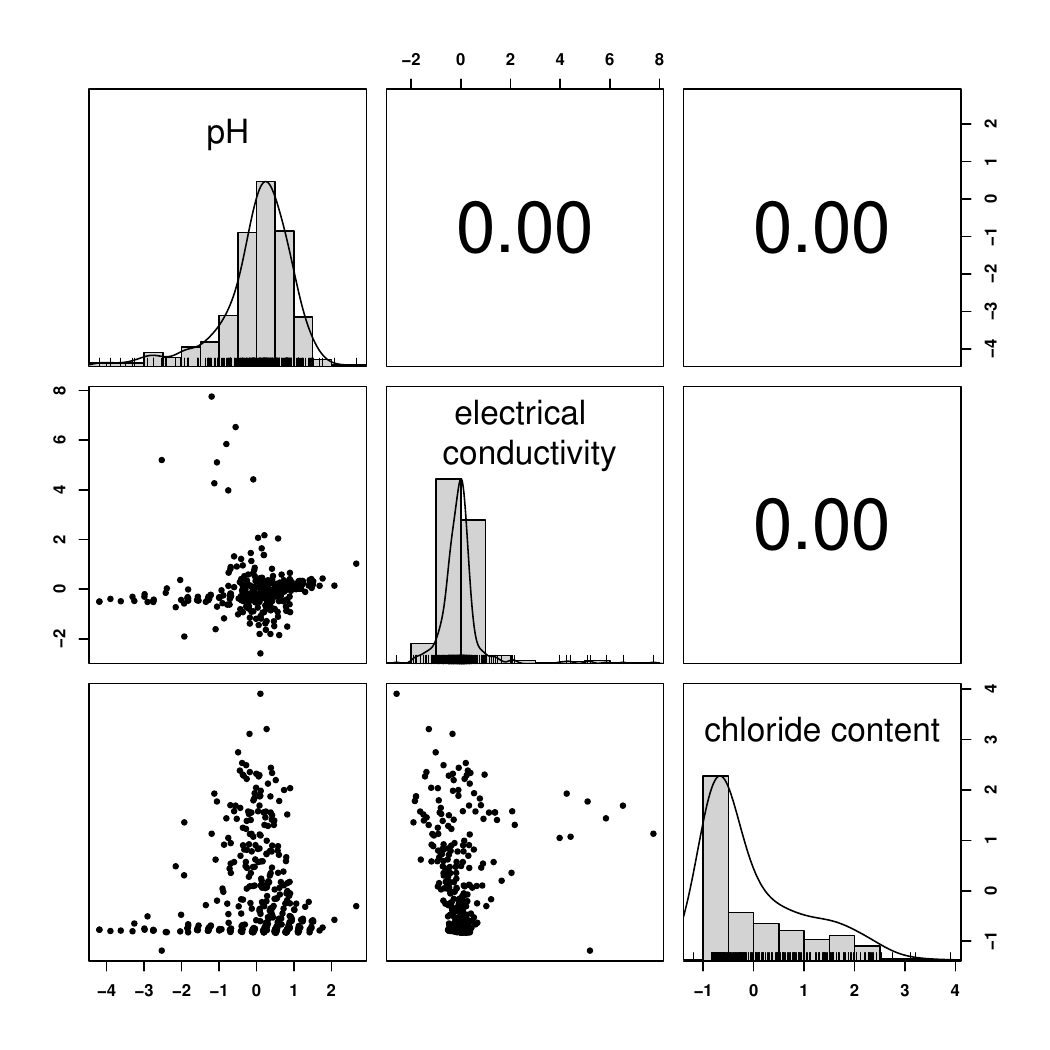}}}
\hfill
\subfloat[Depth 80--90 cm]{%
\resizebox*{0.33\textwidth}{!}{\includegraphics[width=\textwidth]{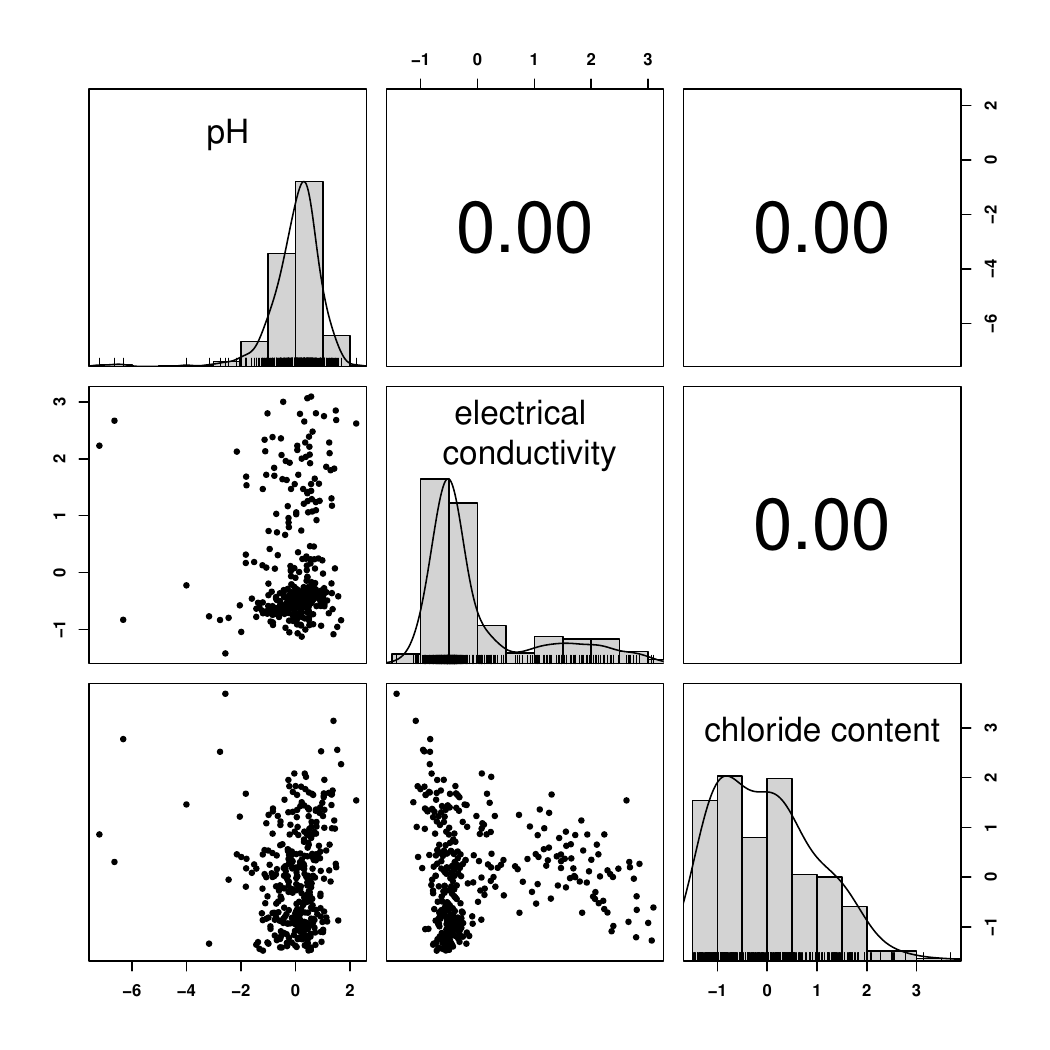}}}
\caption{Scatterplots for the \textit{gilgais} data. Pairwise scatterplots (lower triangle), marginal histograms (diagonal), and Pearson correlation coefficients (upper triangle) are shown for standardized measurements at depths of 0--10 cm, 30--40 cm, and 80--90 cm.}
\label{Fig:gilgais-scatter}
\end{figure}

We next investigate whether the joint distribution of the chemical measurements differs across soil depths. Specifically, we compare the distribution at 0--10 cm with those at 30--40 cm and 80--90 cm using the proposed two-sample tests. Figure \ref{Fig:gilgais-nromality-two} presents the corresponding DDD plots, which exhibit substantial departures from the horizontal reference line, suggesting differences between the distributions. The empirical $p$-values obtained from the proposed tests are close to zero for both comparisons, indicating statistically significant differences. The pairwise scatterplots in Figure \ref{Fig:gilgais-scatter} further illustrate differences in the distributions and dependence structures of the chemical measurements across the three depth intervals.

\section{Conclusion}
\label{sec:conclusion}

In this paper, we have proposed a data-depth discrepancy (DDD) and an associated graphical toolkit based on Tukey's half-space depth. The proposed graphical approach allows us to examine discrepancies between multivariate distributions through a two-dimensional representation, irrespective of the dimension of the underlying data. Motivated by this graphical device, we have developed Kolmogorov--Smirnov (KS) and Cram\'er--von Mises (CvM) type test statistics for multivariate goodness-of-fit and two-sample testing problems. We have investigated the large-sample properties of the proposed tests and established their pointwise consistency and uniform asymptotic power under suitable regularity and separation conditions. Moreover, we have studied their asymptotic behavior under local alternatives, providing a basis for investigating the asymptotic power of the proposed tests. The applicability of the proposed approach is illustrated through simulation studies and real-data examples.

A major advantage of the proposed graphical toolkit is that its representation does not depend on the dimension of the underlying observations. However, the computational efficiency of the proposed tests depends on the evaluation of half-space depth, which becomes increasingly challenging as the dimension increases. Although several algorithms for computing half-space depth are available in the literature \citep{rousseeuw1996algorithm,ruts1996computing,rousseeuw1998computing, dyckerhoff2016exact, zuo2019new, dyckerhoff2021approximate}, their computational demands can limit their applicability in higher-dimensional settings. To address this issue, we have employed random half-space depth in our numerical investigations, replacing the optimization over all projection directions with a finite collection of randomly selected directions. While this provides a computationally feasible approximation, its accuracy depends on the number of projection directions and the underlying distribution. Furthermore, the theoretical properties established using exact half-space depth extend to random-depth statistics only under appropriate approximation conditions. Developing more efficient computational strategies and investigating their statistical properties, particularly when the dimension increases with the sample size, remain important directions for future research.



\appendix

\section{Appendix}
\subsection{Preliminary details}
\subsubsection{Notation and preliminary results}\label{sec:prelim}
For probability measure $P$ on $\bbR^d$, let $\sH$ be the class of all closed half-spaces and $\sH_{\bx}=\{A\in\sH:\bx\in A\}$. Let $P_n$ be the empirical measure of $n$ i.i.d. observations from $P$, and write
\[
D_P(\bx)=\inf_{A\in\sH_{\bx}}P(A),\qquad
E_n(P)=\sup_{A\in\sH}\abs{P_n(A)-P(A)}.
\]
The Brownian bridge indexed by $\sH$ is the centered tight Gaussian process $\bbB_P$ with covariance
\[
\E\{\bbB_P(A)\bbB_P(C)\}=P(A\cap C)-P(A)P(C),\qquad A,C\in\sH.
\]
An outer-probability or suitably measurable separable version of the empirical process may be used throughout; in particular, the class of half-spaces is a VC class and is separable under customary parameterizations. References to weak convergence in $\ell^\infty(\sH)$ are understood in the empirical-process sense.

\subsubsection{Lipschitz property of the depth operator}
For any real families $(a_i)_{i\in I}$, $(b_i)_{i\in I}$ with finite infima,
\[
\inf_i a_i\ge \inf_i b_i-\sup_i\abs{a_i-b_i},\qquad
\inf_i b_i\ge \inf_i a_i-\sup_i\abs{a_i-b_i}.
\]
The two inequalities together imply
\[
\abs{\inf_i a_i-\inf_i b_i}\le\sup_i\abs{a_i-b_i}.
\]
Apply this with $a_A=P(A)$, $b_A=R(A)$, indexed by $A\in\sH_{\bx}$. The resulting bound holds for each $\bx$, and taking a supremum over $\bx$ gives
\begin{equation}\label{eq:lip}
\norm{D_P-D_R}_\infty\le\sup_{A\in\sH}\abs{P(A)-R(A)}.
\end{equation}
Note that no assumption on the existence or uniqueness of a minimizing half-space is needed for \eqref{eq:lip}.

\subsubsection{VC empirical-process bounds}\label{sec:VC}
The half-space class has finite VC dimension (at most $d+1$ for the usual nondegenerate Euclidean setting). Standard VC maximal inequalities yield a finite constant $C_d$ such that, for every $n\ge1$,
\begin{equation}\label{eq:vc-expectation}
\sup_P\E_P\big[\sqrt n E_n(P)\big]\le C_d.
\end{equation}
Consequently, by Markov's inequality,
\begin{equation}\label{eq:vc-tight}
\sup_P\cP_P\{\sqrt n E_n(P)>K\}\le C_d/K,
\qquad K>0.
\end{equation}
The VC Glivenko--Cantelli theorem additionally gives $E_n(P)\to0$ almost surely for each fixed $P$. By \eqref{eq:lip},
\begin{equation}\label{eq:empdepth}
\norm{D_{P_n}-D_P}_\infty\le E_n(P),\qquad
\sqrt n\norm{D_{P_n}-D_P}_\infty=\Op(1).
\end{equation}
Note that the probability bound \eqref{eq:vc-tight} is  {distribution-free}; the almost-sure limit concerns each fixed sampling distribution. The same bound holds for triangular arrays when each row consists of i.i.d. observations from a possibly changing $P_n^{\rm true}$.

\subsubsection{Two elementary inequalities}
For a probability measure $Q$ and bounded measurable functions $f,g$,
\begin{align}
\norm{f+g}_{L^2(Q)}&\ge\norm f_{L^2(Q)}-\norm g_{L^2(Q)},\label{eq:l2-reverse}\\
\abs{f(\bx)^2-g(\bx)^2}&\le\abs{f(\bx)-g(\bx)}\big(\abs{f(\bx)}+\abs{g(\bx)}\big).\label{eq:squares}
\end{align}
When $f$ and $g$ are differences of probability depths, both are bounded in absolute value by one, and therefore \eqref{eq:squares} is at most $2\norm{f-g}_\infty$. For any $M\ge1$ and real numbers $a_1,\ldots,a_M$,
\begin{equation}\label{eq:maxaverage}
\max_{1\le j\le M}\abs{a_j}^2\ge M^{-1}\sum_{j=1}^M a_j^2.
\end{equation}

\subsubsection{The derivative and its required domain}
Represent a probability $P$ by its half-space probability coordinates $\phi_P\in\ell^\infty(\sH)$, where $\phi_P(A)=P(A)$. Define the everywhere-defined infimum operator
\[
\Dmap(\phi)(\bx)=\inf_{A\in\sH_{\bx}}\phi(A),\quad
\phi\in\ell^\infty(\sH).
\]
It maps $\ell^\infty(\sH)$ to $\ell^\infty(\bbR^d)$ and is 1-Lipschitz in the supremum norm, by the argument in Section~\ref{sec:prelim}. This Lipschitz property {does not} by itself imply Hadamard directional differentiability. For a perturbation $g$ the pointwise derivative, if it exists, is
\[
\dot\Dmap_P(g)(\bx)=\lim_{t\downarrow0}
\frac{\Dmap(\phi_P+tg)(\bx)-\Dmap(\phi_P)(\bx)}t.
\]
The formula $\dot\Dmap_P(g)(\bx)=\inf_{A\in\mathcal M_P(\bx)}g(A)$ is {assumed} as part of Condition \ref{cond:L1}; interchange of infimum and limit is not automatic for a general half-space class. For the functional delta method, the requisite derivative convergence is in the target supremum norm and must hold for every admissible sequence $t_j\downarrow0$, $g_j\to g$ in the tangent set:
\begin{equation}\label{eq:hadamard}
\norm{\frac{\Dmap(\phi_P+t_jg_j)-\Dmap(\phi_P)}{t_j}
-\dot\Dmap_P(g)}_\infty\longrightarrow0.
\end{equation}
A legitimate tangent {space} $\Tspace_P$ must include the relevant almost-sure Brownian-bridge paths and deterministic signed perturbation $g_H$ {together with all linear combinations appearing in the local experiments}. This strengthening is needed in the manuscript's Condition \ref{cond:L1}. Continuity of $\dot\Dmap_P$ at the required paths is also assumed. If the derivative is nonlinear, $\dot\Dmap_P(Z+g_H)$ cannot generally be replaced by $\dot\Dmap_P(Z)+\dot\Dmap_P(g_H)$.

\subsubsection{Contiguity for the local mixture experiments}\label{sec:contig}
Let $P$ be a baseline probability, let $H\ll P$, and write
\[
r=\frac{dH}{dP}-1,\quad\E_Pr=0,\quad\E_Pr^2<\infty.
\]
For $t\in[0,1]$ the mixture $P_t=(1-t)P+tH$ has density $dP_t/dP=1+tr$. Under $P^{\otimes q}$, the likelihood ratio of $P_t^{\otimes q}$ is
\[
\Lambda_{q,t}=\prod_{i=1}^q[1+t\,r(X_i)].
\]
By independence and $\E_Pr=0$,
\begin{align}
\E_{P^{\otimes q}}\Lambda_{q,t}^2
&=\left[\E_P(1+tr)^2\right]^q
=\left[1+t^2\E_Pr^2\right]^q
\le\exp\{qt^2\E_Pr^2\}.\label{eq:L2-contig}
\end{align}
For $t_n=\gamma/\sqrt n$ and $q=n$, the right side is bounded by $\exp\{\gamma^2\E_Pr^2\}$; for $t_N=\gamma/\sqrt N$ and $q=m\le N$, it is bounded by the same constant. For any event $A_n$ in the corresponding product experiment, Cauchy--Schwarz gives
\[
\mathbb Q_n(A_n)=\E_{\mathbb P_n}[\Lambda_n\ind_{A_n}]
\le\big(\E_{\mathbb P_n}\Lambda_n^2\big)^{1/2}
\mathbb P_n(A_n)^{1/2}.
\]
The uniform $L^2$ bound implies $\mathbb P_n(A_n)\to0\Rightarrow\mathbb Q_n(A_n)\to0$, proving $\mathbb Q_n\triangleleft\mathbb P_n$. This direct argument is sufficient; a separate normal log-likelihood-ratio expansion is not necessary for the proof of either theorem. The first-sample factor in the two-sample experiment is identical under null and alternative, so the same calculation applies to the full joint experiment.

\subsubsection{Triangular-array half-space empirical-process limit}\label{sec:triangular}
Under the hypotheses of Theorem~\ref{thm:contiguous-one}, the triangular array consists of i.i.d. observations within row $n$, with row distribution $P_{t_n}$ and $t_n=\gamma/\sqrt n$. For every half-space $A$,
\[
\abs{P_{t_n}(A)-P(A)}=t_n\abs{H(A)-P(A)}\le t_n\longrightarrow0.
\]
For half-spaces $A,C$ the centered indicator covariance under the row law satisfies
\begin{align*}
&\operatorname{Cov}_{P_{t_n}}(\ind_A,\ind_C)
=P_{t_n}(A\cap C)-P_{t_n}(A)P_{t_n}(C)\\
&\qquad\longrightarrow P(A\cap C)-P(A)P(C),
\end{align*}
indeed uniformly over $A,C$ because $A\cap C$ is measurable and the mixture differs from $P$ by at most $t_n$ on every measurable set. The bounded VC entropy bound controls asymptotic equicontinuity for the triangular arrays. The finite-dimensional Lindeberg condition follows from bounded indicators. Therefore the triangular-array VC empirical-process CLT yields
\begin{equation}\label{eq:triangular}
\sqrt n\{\phi_{\widehat P_n}-\phi_{P_{t_n}}\}
\Rightarrow\bbB_P\quad\text{in }\ell^\infty(\sH),
\end{equation}
where $\widehat P_n$ denotes the empirical measure of the row observations. The same proof applies to the second sample in Theorem~\ref{thm:contiguous-two} and, by independence, yields joint convergence of the two centered empirical processes. This is a standard fixed-$d$ VC-Donsker argument; it is distinct from the much stronger directional differentiability premise \eqref{eq:hadamard}.

\subsection{Technical details of all propositions and theorems}

\begin{proof}[Proof of Proposition \ref{prop:permutation_validity}]
Set $N=n+m$ and denote the pooled observations by $Z_1,\ldots,Z_N$. Under the two-sample null $F=G=P$, the pooled labeled observations are i.i.d. from $P$. Conditional on their unordered pooled values, each of the $\binom Nn$ assignments of exactly $n$ labels to the first group and $m$ to the second is equally likely. An equivalent rigorous construction is to generate the pooled i.i.d. sample in an arbitrary order and then independently choose a uniformly random subset $I_0\subset\{1,\ldots,N\}$ of size $n$ as the original first group; exchangeability guarantees that the resulting joint law agrees with the usual two-sample null law.

Let $\mathcal U$ denote the random projection directions and any other auxiliary variables used to select evaluation points. By assumption, $\mathcal U$ is generated independently of the group labels, and the evaluation points are invariant to permutations of labels. Condition on $(Z_1,\ldots,Z_N,\mathcal U)$. For any assignment $I$ let $T(I)$ be the chosen KS or CvM statistic, recomputed using the same directions and evaluation points. Conditional on the information being held fixed, $T(I)$ is a deterministic function of $I$. The actual assignment $I_0$ is uniform over the assignment space; hence its exact randomization rank is super-uniform, with ties conservatively handled by the ``$\ge$'' convention.

For Monte Carlo permutation calibration, draw $I_1,\ldots,I_B$ independently and uniformly from the assignment space, independently of $I_0$, conditional on the pooled information. Then
\[
T(I_0),T(I_1),\ldots,T(I_B)
\]
are conditionally exchangeable random variables. If their values are all distinct, the rank of $T(I_0)$ among these $B+1$ statistics is uniform on $\{1,\ldots,B+1\}$. Consequently
\[
\widehat p=\frac{1+\sum_{b=1}^B\ind\{T(I_b)\ge T(I_0)\}}{B+1}
\]
satisfies $\cP\{\widehat p\le\alpha\mid Z_1,\ldots,Z_N,\mathcal U\}\le\alpha$. When ties occur, introduce an auxiliary independent continuous random variable to order tied values at random. The randomized rank is uniform, while the use of $\ge$ in $\widehat p$ assigns the observed statistic the least favorable rank among its ties; thus the actual $\widehat p$ is at least the randomized-rank $p$-value and remains super-uniform. Integrating the conditional inequality proves
\[
\cP_{F=G}\{\widehat p\le\alpha\}\le\alpha.
\]
\end{proof}

\begin{proof}[Proof of Theorem \ref{thm:graph1}]
For every sample point $\bX_i$, write
\begin{align*}
&\big[D_{P_n}(\bX_i)-D_{F_0}(\bX_i)\big]-
\big[D_F(\bX_i)-D_{F_0}(\bX_i)\big]\\
&\hspace{3em}=D_{P_n}(\bX_i)-D_F(\bX_i).
\end{align*}
Hence the absolute error of every plotted ordinate is bounded, simultaneously over all $1\le i\le n$, by
\[
\max_{i\le n}\abs{D_{P_n}(\bX_i)-D_F(\bX_i)}
\le\norm{D_{P_n}-D_F}_\infty\le E_n(F).
\]
In particular the fact that the evaluation points $\bX_i$ are selected from the same sample used to construct $P_n$ causes no difficulty: the right-hand bound already holds for all $\bx\in\bbR^d$. Using the manuscript's open $\epsilon$-tube around the population discrepancy graph,
\[
\big\{E_n(F)<\epsilon\big\}\subseteq
\big\{\widehat{\mathcal C}(\sX,F_0)\subset\mathcal C_\epsilon(F,F_0)\big\}.
\]
Therefore
\[
\cP_F\big\{\widehat{\mathcal C}(\sX,F_0)\subset\mathcal C_\epsilon(F,F_0)\big\}
\ge1-\cP_F\big\{E_n(F)\ge\epsilon\big\}\longrightarrow1,
\]
by the VC Glivenko--Cantelli theorem. This proves the asserted graphical consistency.
\end{proof}

\begin{proof}[Proof of Theorem \ref{thm:graph2}]
Let $P_n$ and $R_m$ be the empirical measures of independent samples from $F$ and $G$. Add and subtract $D_F(\bx)$ and $D_G(\bx)$ to obtain, for every $\bx$,
\begin{align*}
&\abs{[D_{P_n}(\bx)-D_{R_m}(\bx)]-[D_F(\bx)-D_G(\bx)]}\\
&\quad\le\abs{D_{P_n}(\bx)-D_F(\bx)}+\abs{D_{R_m}(\bx)-D_G(\bx)}\\
&\quad\le E_n(F)+E_m(G).
\end{align*}
The inequality is simultaneous over the full space, so it also holds on the random pooled evaluation set $\sX\cup\sY$. Hence
\[
\cP_{F,G}\big\{\widehat{\mathcal C}(\sX,\sY)\not\subset\mathcal C_\epsilon(F,G)\big\}
\le\cP_{F,G}\big\{E_n(F)+E_m(G)\ge\epsilon\big\}.
\]
Since $n,m\to\infty$, both empirical errors tend to zero in probability, proving the claim. 
\end{proof}

\begin{proof}[Proof of Theorem \ref{thm:graph1-converse}]
The assertion is an implication, and we prove it by contraposition. Suppose $F\ne F_0$. By the stipulated depth characterization within the admissible class, the two depth functions cannot agree everywhere. Choose $\bx_0\in\bbR^d$ for which
\[
a=\abs{D_F(\bx_0)-D_{F_0}(\bx_0)}>0.
\]
Continuity of both depth functions at $\bx_0$ implies continuity of $\delta(\bx)=\abs{D_F(\bx)-D_{F_0}(\bx)}$. Therefore there is $r>0$ such that
\[
\delta(\bx)>a/2\qquad\text{for }\bx\in U=B(\bx_0,r).
\]
Because $F$ has full topological support, $p=F(U)>0$. The probability that the sample contains no observation in $U$ is
\[
\cP_F\{\bX_i\notin U,\ 1\le i\le n\}=(1-p)^n\longrightarrow0.
\]
Let $\mathcal E_n$ denote the complementary event, and let $S_n^{(1)}$ be the maximum absolute empirical graphical discrepancy as defined in the theorem. On $\mathcal E_n$ there exists $i$ with $\bX_i\in U$, and hence, by the reverse triangle inequality and \eqref{eq:empdepth},
\[
S_n^{(1)}\ge\delta(\bX_i)-\norm{D_{P_n}-D_F}_\infty
>a/2-E_n(F).
\]
Thus
\[
\cP_F\{S_n^{(1)}>a/4\}\ge1-(1-p)^n-\cP_F\{E_n(F)\ge a/4\}\longrightarrow1.
\]
In particular, $S_n^{(1)}$ cannot converge in probability to zero when $F\ne F_0$. The contraposition establishes the theorem. Under $F=F_0$, the forward convergence $S_n^{(1)}\to0$ follows directly from \eqref{eq:empdepth}.
\end{proof}

\begin{proof}[Proof of Theorem \ref{thm:graph2-converse}]
Assume $F\ne G$. Depth characterization provides a point $\bx_0$ such that $a=\abs{D_F(\bx_0)-D_G(\bx_0)}>0$. Continuity yields an open ball $U$ on which $\abs{D_F-D_G}>a/2$. The mixture $H=(F+G)/2$ has full support, so $H(U)>0$; equivalently, at least one of $F(U),G(U)$ is positive. For independent samples,
\[
\cP_{F,G}\{(\sX\cup\sY)\cap U=\varnothing\}
=(1-F(U))^n(1-G(U))^m\longrightarrow0,
\]
provided both $n,m\to\infty$. Let $S_{n,m}^{(2)}$ denote the pooled-point maximum in the theorem. Whenever the pooled sample intersects $U$,
\[
S_{n,m}^{(2)}>a/2-E_n(F)-E_m(G).
\]
Consequently,
\begin{align*}
\cP_{F,G}\{S_{n,m}^{(2)}>a/4\}
&\ge1-(1-F(U))^n(1-G(U))^m\\
&\qquad-\cP_{F,G}\{E_n(F)+E_m(G)\ge a/4\}\longrightarrow1.
\end{align*}
This excludes convergence to zero when $F\ne G$. Conversely, if $F=G$, \eqref{eq:empdepth} bounds $S_{n,m}^{(2)}$ by $E_n(F)+E_m(F)=o_p(1)$. The equivalence therefore holds under the hypotheses.     
\end{proof}

\begin{proof}[Proof of Theorem \ref{thm:const1-KM}]
Let $\delta=D_F-D_{F_0}$ and $e_n=D_{P_n}-D_F$. The empirical difference has the exact decomposition $D_{P_n}-D_{F_0}=\delta+e_n$. By \eqref{eq:empdepth}, $\sqrt n\norm{e_n}_\infty\le\sqrt n E_n(F)=\Op(1)$.

\noindent {KS statistic.} Using the reverse triangle inequality in $\ell^\infty(\bbR^d)$,
\[
T^{\KS}_{\sX,F_0}=\sqrt n\norm{\delta+e_n}_\infty
\ge\sqrt n\norm\delta_\infty-\sqrt n E_n(F).
\]
If $a=\norm\delta_\infty>0$, then $\sqrt n a\to\infty$ while the error is tight. To make divergence precise, fix $K<\infty$ and $\varepsilon>0$. Choose $C$ so that $\cP_F\{\sqrt n E_n(F)>C\}<\varepsilon$ for all $n$; then for all sufficiently large $n$, $\sqrt n a-C>K$, and
\[
\cP_F\{T^{\KS}_{\sX,F_0}\le K\}\le\varepsilon.
\]
Therefore $T^{\KS}_{\sX,F_0}\xrightarrow{p}+\infty$.

\noindent {CvM statistic.} Apply \eqref{eq:l2-reverse} with the fixed probability measure $F_0$:
\[
\sqrt{T^{\CvM}_{\sX,F_0}}
=\sqrt n\norm{\delta+e_n}_{L^2(F_0)}
\ge\sqrt n\norm\delta_{L^2(F_0)}-\sqrt n E_n(F).
\]
The same argument proves divergence of the square root, hence of the CvM statistic, whenever $\norm\delta_{L^2(F_0)}>0$.

Finally, let $c_{n,\alpha}$ denote the relevant possibly random critical value and suppose it is bounded in probability under the fixed alternative. For any $K>0$,
\[
\cP_F\{T_n\le c_{n,\alpha}\}
\le\cP_F\{T_n\le K\}+\cP_F\{c_{n,\alpha}>K\}.
\]
First choose $K$ to control the second term, then let $n\to\infty$ to eliminate the first. The probability of rejection converges to one. 
\end{proof}

\begin{proof}[Proof of Theorem \ref{thm:unif-const1-KM}]
    Write $R_n(F)=\sqrt n E_n(F)$. By the distribution-free VC inequality \eqref{eq:vc-tight}, for every $\varepsilon>0$ there is $K_1$ independent of $n$ and $F$ for which
\[
\sup_F\cP_F\{R_n(F)>K_1\}<\varepsilon.
\]
The hypothesis that critical values are uniformly bounded in probability over the relevant alternative class means that for some $K_2$ and all sufficiently large $n$,
\[
\sup_{F\in\mathcal A_n^\star}\cP_F\{c_{n,\alpha}^\star>K_2\}<\varepsilon,
\qquad \star\in\{\KS,\CvM\}.
\]
Let $K=\max(K_1,K_2)$. For $F\in\mathcal A_n^{\KS}$, the definition of the alternative class and the KS reverse triangle inequality give
\[
T_{\sX,F_0}^{\KS}\ge\sqrt n\norm{D_F-D_{F_0}}_\infty-R_n(F)
\ge\Delta_n-R_n(F).
\]
On the event $\{R_n(F)\le K,\ c_{n,\alpha}^{\KS}\le K\}$, this implies $T_n^{\KS}\ge\Delta_n-K>K\ge c_{n,\alpha}^{\KS}$ for all sufficiently large $n$. A union bound yields
\[
\inf_{F\in\mathcal A_n^{\KS}}\cP_F\{T_n^{\KS}>c_{n,\alpha}^{\KS}\}
\ge1-2\varepsilon.
\]
For $F\in\mathcal A_n^{\CvM}$, the $L^2(F_0)$ reverse triangle inequality gives
\[
\sqrt{T_{\sX,F_0}^{\CvM}}\ge\Delta_n-R_n(F).
\]
On the analogous good event, $\sqrt{T_n^{\CvM}}\ge\Delta_n-K$; for large $n$, $(\Delta_n-K)^2>K$, and therefore $T_n^{\CvM}>c_{n,\alpha}^{\CvM}$. The same union bound applies. Let $\varepsilon\downarrow0$ to obtain both uniform-power limits. 
\end{proof}

\begin{proof}[Proof of Theorem \ref{thm:two-sample}]
    Let $N=n+m$, $\lambda_N=n/N$, and assume $\lambda_N\to\lambda\in(0,1)$ for the pointwise statement. Let $P_n$ and $R_m$ be the empirical measures from $F,G$, and define
\[
\delta=D_F-D_G,\qquad e_N=(D_{P_n}-D_F)-(D_{R_m}-D_G),
\qquad R_N=\sqrt N\norm{e_N}_\infty.
\]
By \eqref{eq:lip},
\begin{equation}\label{eq:two-error}
R_N\le\sqrt N\{E_n(F)+E_m(G)\}
=\lambda_N^{-1/2}\sqrt n E_n(F)
+(1-\lambda_N)^{-1/2}\sqrt m E_m(G).
\end{equation}
If $\eta\le\lambda_N\le1-\eta$ for some $\eta>0$, this is uniformly tight in $F,G$, by \eqref{eq:vc-tight}. The same holds for a fixed pair under $\lambda_N\to\lambda\in(0,1)$.

\noindent {KS, fixed and varying alternatives.} Since $D_{P_n}-D_{R_m}=\delta+e_N$,
\begin{equation}\label{eq:two-KS}
T_{\sX,\sY}^{\KS}
\ge\sqrt N\norm\delta_\infty-R_N.
\end{equation}
For a fixed pair with $\norm\delta_\infty>0$, the first term diverges and $R_N=\Op(1)$. For varying alternatives in $\mathcal A_{n,m}^{\KS}$, the first term is at least $\Delta_N\to\infty$ uniformly. The critical-value assumption and the same union-bound argument as in Theorem~\ref{thm:unif-const1-KM} finish both KS conclusions.

\noindent {CvM: random integration needs a separate argument.} Define the deterministic population mixture $H_N=\lambda_NF+(1-\lambda_N)G$ and pooled empirical measure $\widehat H_N=\lambda_NP_n+(1-\lambda_N)R_m$. For fixed $F,G$ let
\[
a_N^2=\int\delta^2\,dH_N,
\qquad b_N^2=\int\delta^2\,d\widehat H_N.
\]
Note $\abs\delta\le1$. Writing $f=\delta^2\in[0,1]$, the pooled empirical integral is
\[
b_N^2=\frac1N\left(\sum_{i=1}^n f(\bX_i)+\sum_{j=1}^m f(\bY_j)\right),
\qquad \E_{F,G}b_N^2=a_N^2.
\]
Since $0\le f\le1$, $f^2\le f$, and therefore
\begin{align*}
\Var_{F,G}(b_N^2)
&=\frac1{N^2}\left[n\Var_F(f(\bX_1))+m\Var_G(f(\bY_1))\right]\\
&\le\frac1{N^2}\left[n\E_Ff+m\E_Gf\right]
=\frac{a_N^2}{N}.
\end{align*}
Chebyshev's inequality gives the  {relative} estimate, valid whenever $a_N>0$,
\begin{equation}\label{eq:relvar}
\cP_{F,G}\{\abs{b_N^2-a_N^2}>\varepsilon a_N^2\}
\le\frac{1}{\varepsilon^2Na_N^2}.
\end{equation}
This relative bound is needed because the separation $a_N$ can decrease with $N$. An absolute $\Op(N^{-1/2})$ bound on the empirical integral error does not, by itself, establish the claimed uniform power rate.

The depth discrepancy decomposes as $\delta+e_N$. By \eqref{eq:l2-reverse} and $\norm{e_N}_{L^2(\widehat H_N)}\le\norm{e_N}_\infty$,
\begin{equation}\label{eq:two-CvM}
\sqrt{T_{\sX,\sY}^{\CvM}}
=\sqrt N\norm{\delta+e_N}_{L^2(\widehat H_N)}
\ge\sqrt N b_N-R_N.
\end{equation}
For a fixed pair $F,G$, the measure $H_N$ converges to $H_\lambda=\lambda F+(1-\lambda)G$ in total variation because only its scalar mixing coefficient changes. Hence
\[
a_N^2\longrightarrow a^2:=\int\delta^2\,dH_\lambda>0.
\]
Equation \eqref{eq:relvar} now implies $b_N^2-a_N^2\xrightarrow{p}0$, and thus $b_N\xrightarrow{p}a>0$. Since $R_N=\Op(1)$, \eqref{eq:two-CvM} diverges in probability. The bounded-in-probability critical value yields pointwise consistency.

For varying alternatives in $\mathcal A_{n,m}^{\CvM}$, $\sqrt N a_N\ge\Delta_N$. Setting $\varepsilon=1/2$ in \eqref{eq:relvar},
\begin{equation}\label{eq:relative-good}
\sup_{(F,G)\in\mathcal A_{n,m}^{\CvM}}
\cP_{F,G}\{b_N<a_N/\sqrt2\}
\le\frac4{\Delta_N^2}\longrightarrow0.
\end{equation}
On the complement, \eqref{eq:two-CvM} yields
\[
\sqrt{T_{\sX,\sY}^{\CvM}}
\ge\Delta_N/\sqrt2-R_N.
\]
Uniform tightness of $R_N$ and of the critical values now establishes the uniform CvM power statement. Specifically, choose $K$ controlling the exceedance probabilities of both quantities; on the corresponding good event the CvM statistic exceeds $(\Delta_N/\sqrt2-K)^2>K$ for all large $N$. Taking the infimum over alternatives and letting the exceedance tolerance tend to zero finishes the proof. $\square$
\end{proof}

\begin{proof}[Proof of Theorem \ref{thm:contiguous-one}]
    Set $P=F_0$, $t_n=\gamma/\sqrt n$, $P_{t_n}=(1-t_n)P+t_nH$, and $g_H=\phi_H-\phi_P$. All mixtures are well-defined for sufficiently large $n$. By the exact mixture identity in the  {half-space probability coordinates},
\[
\phi_{P_{t_n}}-\phi_P=t_n g_H.
\]
Add and subtract $\phi_{P_{t_n}}$ to write the exact decomposition
\begin{equation}\label{eq:local-one-decomp}
\sqrt n(\phi_{\widehat P_n}-\phi_P)
=\sqrt n(\phi_{\widehat P_n}-\phi_{P_{t_n}})+\gamma g_H.
\end{equation}
The first term converges to $\bbB_P$ by \eqref{eq:triangular}. The second is deterministic, so the continuous mapping theorem for addition implies
\begin{equation}\label{eq:local-one-coords}
\sqrt n(\phi_{\widehat P_n}-\phi_P)
\Rightarrow\bbB_P+\gamma g_H
\quad\text{in }\ell^\infty(\sH).
\end{equation}
By Condition \ref{cond:L1}, with $\Tspace_P$ containing $\bbB_P+\gamma g_H$ almost surely, the generalized directional delta method applies to \eqref{eq:local-one-coords}; it gives
\begin{equation}\label{eq:one-depth-process}
\sqrt n\{D_{\widehat P_n}-D_P\}
\Rightarrow \dot\Dmap_P(\bbB_P+\gamma g_H)
=:\mathbb V_{1,\gamma}
\quad\text{in }\ell^\infty(\bbR^d).
\end{equation}
Crucially, this step uses the  {directional} delta method, not the ordinary linear delta method. In general,
\[
\dot\Dmap_P(\bbB_P+\gamma g_H)
\ne\dot\Dmap_P(\bbB_P)+\gamma\dot\Dmap_P(g_H).
\]
Since the norm is continuous in the supremum topology,
\[
\sqrt n\norm{D_{\widehat P_n}-D_P}_\infty
\Rightarrow\norm{\mathbb V_{1,\gamma}}_\infty.
\]
For CvM, for bounded $v,w$, the inequality
\[
\abs{\int v^2\,dP-\int w^2\,dP}
\le\norm{v-w}_\infty(\norm v_\infty+\norm w_\infty)
\]
shows that the functional $v\mapsto\int v^2\,dP$ is continuous on $\ell^\infty(\bbR^d)$, provided the indexed sample paths admit the requisite measurability. Applying the continuous mapping theorem to \eqref{eq:one-depth-process} therefore yields
\[
T_{\sX,F_0}^{\CvM}=\int\big[\sqrt n(D_{\widehat P_n}-D_P)\big]^2\,dP
\Rightarrow\int\mathbb V_{1,\gamma}^2\,dP.
\]

To pass from weak convergence to an actual asymptotic rejection probability, let $c_{n,\alpha}^\star$ be the (possibly random) critical value for either idealized exact-depth statistic $T_n^\star$, and suppose $c_{n,\alpha}^\star\xrightarrow{p}c_\alpha^\star$ under the  {local alternative}. It is sufficient that the convergence hold under the null and that local alternatives be contiguous: the event $\abs{c_{n,\alpha}^\star-c_\alpha^\star}>\varepsilon$ then has vanishing probability under the alternative by Section~\ref{sec:contig}. If the alternative weak limit $T_\gamma^\star$ has no atom at $c_\alpha^\star$, then the indicator map $(t,c)\mapsto\ind\{t>c\}$ is almost surely continuous at the limit. By Slutsky's lemma and the extended continuous mapping theorem,
\[
\cP_{P_{t_n}}\{T_n^\star>c_{n,\alpha}^\star\}
\longrightarrow\cP\{T_\gamma^\star>c_\alpha^\star\}.
\]
Choosing $c_\alpha^\star$ as the appropriate $(1-\alpha)$ null quantile yields the formulas in the amended statement of Theorem~\ref{thm:contiguous-one}. Continuity of the  {null} limit at the quantile only controls quantile estimation; to identify rejection probabilities under the alternative, the no-atom condition at the same threshold must also be imposed on the  {alternative} limit.

Finally, if the minimizing half-space $A_{\bx}$ is unique for every index point under consideration and the representation in Condition \ref{cond:L1} applies, then
\[
\mathbb V_{1,\gamma}(\bx)
=\bbB_P(A_{\bx})+\gamma\{H(A_{\bx})-P(A_{\bx})\}.
\]
Under appropriate joint measurability, this is a Gaussian process with mean $\gamma\{H(A_{\bx})-P(A_{\bx})\}$, generally depending on $\bx$, and covariance $P(A_{\bx}\cap A_{\by})-P(A_{\bx})P(A_{\by})$. 
\end{proof}

\begin{proof}[Proof of Theorem \ref{thm:contiguous-two}]
    Let $P=F$, $N=n+m$, $\lambda_N=n/N\to\lambda\in(0,1)$, and let the second-sample row distribution be $G_N=P_{t_N}$ with $t_N=\gamma/\sqrt N$. Let $\widehat P_n,\widehat G_m$ be the empirical measures of the two independent samples. For the first sample,
\begin{align}
\sqrt N(\phi_{\widehat P_n}-\phi_P)
&=\sqrt{N/n}\sqrt n(\phi_{\widehat P_n}-\phi_P)
\Rightarrow\lambda^{-1/2}\bbB_P^{(1)}.
\label{eq:two-first-coords}
\end{align}
For the second sample,
\begin{align}
\sqrt N(\phi_{\widehat G_m}-\phi_P)
&=\sqrt{N/m}\sqrt m(\phi_{\widehat G_m}-\phi_{G_N})
+\sqrt N(\phi_{G_N}-\phi_P)\\
&= (1-\lambda_N)^{-1/2}\sqrt m(\phi_{\widehat G_m}-\phi_{G_N})
+\gamma g_H\\
&\Rightarrow (1-\lambda)^{-1/2}\bbB_P^{(2)}+\gamma g_H.
\label{eq:two-second-coords}
\end{align}
The triangular-array result in Section~\ref{sec:triangular} and independence of the two observed samples yield  {joint} weak convergence of the two random elements in the product space $\ell^\infty(\sH)^2$, with independent bridges $\bbB_P^{(1)},\bbB_P^{(2)}$.

Consider the product functional
\[
\Psi(\phi_1,\phi_2)=\Dmap(\phi_1)-\Dmap(\phi_2).
\]
If Condition \ref{cond:L1} holds for each argument, the product map is Hadamard directionally differentiable at $(\phi_P,\phi_P)$, tangentially to $\Tspace_P\times\Tspace_P$, with derivative
\[
\dot\Psi_{(\phi_P,\phi_P)}(g_1,g_2)
=\dot\Dmap_P(g_1)-\dot\Dmap_P(g_2).
\]
This identity follows directly by subtracting the two difference quotients with the same perturbation scale;  {it does not require linearity of $\dot\Dmap_P$}. The joint directional delta method applied to \eqref{eq:two-first-coords}--\eqref{eq:two-second-coords} gives
\begin{equation}\label{eq:two-depth-process}
\sqrt N(D_{\widehat P_n}-D_{\widehat G_m})
\Rightarrow \mathbb V_{2,\gamma}
=\dot\Dmap_P(\lambda^{-1/2}\bbB_P^{(1)})
-\dot\Dmap_P((1-\lambda)^{-1/2}\bbB_P^{(2)}+\gamma g_H)
\end{equation}
in $\ell^\infty(\bbR^d)$. Continuity of the supremum norm immediately yields the asserted KS limit.

For CvM, write
\[
V_N(\bx)=\sqrt N\{D_{\widehat P_n}(\bx)-D_{\widehat G_m}(\bx)\},\quad
\widehat H_N=\frac nN\widehat P_n+\frac mN\widehat G_m.
\]
The statistic is $T_N^{\CvM}=\int V_N^2\,d\widehat H_N$. Condition \ref{cond:L2} states that under the null experiment,
\begin{equation}\label{eq:replacement}
R_N:=\int V_N^2\,d\widehat H_N-\int V_N^2\,dP=o_p(1).
\end{equation}
The integral $R_N$ is a measurable statistic of the two samples. Its convergence under the local alternative follows by contiguity: for every $\varepsilon>0$, $\mathbb P_N(\abs{R_N}>\varepsilon)\to0$ under the null, and Section~\ref{sec:contig} shows $\mathbb Q_N\triangleleft\mathbb P_N$, so $\mathbb Q_N(\abs{R_N}>\varepsilon)\to0$. The unchanging first sample does not alter the likelihood ratio argument. Thus \eqref{eq:replacement} also holds under the local alternative.

By \eqref{eq:two-depth-process} and continuity of $v\mapsto\int v^2\,dP$,
\[
\int V_N^2\,dP\Rightarrow\int\mathbb V_{2,\gamma}^2\,dP.
\]
Combining this with the $o_p(1)$ replacement error by Slutsky's lemma gives
\[
T_N^{\CvM}\Rightarrow\norm{\mathbb V_{2,\gamma}}_{L^2(P)}^2.
\]
As in Theorem~\ref{thm:contiguous-one}, the limiting rejection probabilities equal the probabilities that these alternative weak limits exceed the corresponding deterministic null limiting quantiles,  {only if} the relevant exact-depth critical values converge to those quantiles and the alternative limit has no atom at the relevant threshold. If convergence of critical values is known under the null, contiguity transfers it to the local experiment.

Under uniqueness of the minimizing half-space $A_{\bx}$ and the differentiability premise, evaluation at the sole minimizer yields
\[
\mathbb V_{2,\gamma}(\bx)=
\lambda^{-1/2}\bbB_P^{(1)}(A_{\bx})
-(1-\lambda)^{-1/2}\bbB_P^{(2)}(A_{\bx})
-\gamma\{H(A_{\bx})-P(A_{\bx})\}.
\]
It follows by independence of the bridges that the covariance between $\bx$ and $\by$ equals
\begin{align*}
&\left\{\lambda^{-1}+(1-\lambda)^{-1}\right\}
\{P(A_{\bx}\cap A_{\by})-P(A_{\bx})P(A_{\by})\}\\
&\quad=\frac{P(A_{\bx}\cap A_{\by})-P(A_{\bx})P(A_{\by})}{\lambda(1-\lambda)}.
\end{align*}
The mean is $-\gamma\{H(A_{\bx})-P(A_{\bx})\}$, which is generally nonconstant. Without uniqueness, the two derivative terms in \eqref{eq:two-depth-process} are nonlinear in their respective arguments, and it would be incorrect to combine the bridges first and take a single linear derivative or to assert a Gaussian limit without further hypotheses. 
\end{proof}

\subsection{Technical Justification of the Results in Section~\ref{subsec:random-depth}}

Let $\mathcal H$ denote the class of all closed half-spaces
in $\mathbb R^d$. For a probability measure $P$, define
\[
D_P(\mathbf x)
=\inf_{\mathbf u\in\mathbb S^{d-1}}
P\{\mathbf z:\mathbf u^\top\mathbf z
\leq\mathbf u^\top\mathbf x\}.
\]
Let $U_1,U_2,\ldots$ be independent random directions,
uniformly distributed on $\mathbb S^{d-1}$. The random
half-space depth based on the first $k$ directions is
\[
D_{P,k}(\mathbf x)
=\min_{1\leq j\leq k}
P\{\mathbf z:U_j^\top\mathbf z
\leq U_j^\top\mathbf x\}.
\]
We assume that $P$ assigns zero probability to every
affine hyperplane.

\begin{proof}[Proof of \eqref{eq:random-depth-integrated-approx}]
Fix $\mathbf x\in\mathbb R^d$ and define
\[
h_P(\mathbf x,\mathbf u)
=P\{\mathbf z:\mathbf u^\top(\mathbf z-\mathbf x)
\leq0\}.
\]
For any sequence $\mathbf u_\ell\to\mathbf u$,
the corresponding indicators converge pointwise
except possibly on the hyperplane
\[
\{\mathbf z:\mathbf u^\top(\mathbf z-\mathbf x)=0\}.
\]
By assumption, this hyperplane has $P$-probability zero.
Consequently, the dominated convergence theorem implies
\[
h_P(\mathbf x,\mathbf u_\ell)
\longrightarrow h_P(\mathbf x,\mathbf u).
\]
Thus, for every fixed $\mathbf x$, the function
$\mathbf u\mapsto h_P(\mathbf x,\mathbf u)$ is
continuous on the unit sphere.

Since the directions are independently sampled from a
distribution with full support on $\mathbb S^{d-1}$,
the sequence $\{U_j\}_{j\geq1}$ is almost surely dense
in $\mathbb S^{d-1}$. To see this, consider a countable
basis $\{O_\ell\}_{\ell\geq1}$ of nonempty open subsets
of the sphere. For each $\ell$,
\[
\mathbb P(U_j\notin O_\ell
\text{ for every }j\geq1)
=
\lim_{k\to\infty}
\{1-\mathbb P(U_1\in O_\ell)\}^k=0.
\]
Taking a countable union establishes the assertion.

On this probability-one event, continuity gives
\[
\begin{aligned}
D_{P,k}(\mathbf x)
&=\min_{1\leq j\leq k}
h_P(\mathbf x,U_j)\\
&\downarrow
\inf_{\mathbf u\in\mathbb S^{d-1}}
h_P(\mathbf x,\mathbf u)
=D_P(\mathbf x).
\end{aligned}
\]
The density event is independent of $\mathbf x$,
so the convergence holds simultaneously for all
$\mathbf x$ on the same probability-one event.

Moreover, since
$0\leq D_{P,k}(\mathbf x),D_P(\mathbf x)\leq1$,
for every fixed probability measure $Q$,
\[
0\leq
\{D_{P,k}(\mathbf x)-D_P(\mathbf x)\}^2
\leq1.
\]
Applying the dominated convergence theorem with
respect to $Q$ yields
\[
\int_{\mathbb R^d}
\{D_{P,k}(\mathbf x)-D_P(\mathbf x)\}^2
\,dQ(\mathbf x)
\longrightarrow0
\qquad\text{almost surely}.
\]
This establishes \eqref{eq:random-depth-integrated-approx}.    
\end{proof}

\begin{proof}[Proof of \eqref{eq:random-depth-empirical-error}]
Let $\widehat P_n$ be the empirical measure based
on independent observations from $P$, and define
\[
E_n(P)
=
\sup_{A\in\mathcal H}
|\widehat P_n(A)-P(A)|.
\]

\paragraph{Proof of the uniform empirical bound.}
For any $\mathbf x$ and $\mathbf u$, consider
\[
A_{\mathbf x,\mathbf u}
=
\{\mathbf z:\mathbf u^\top\mathbf z
\leq\mathbf u^\top\mathbf x\}.
\]
Since $A_{\mathbf x,\mathbf u}\in\mathcal H$,
\[
|\widehat P_n(A_{\mathbf x,\mathbf u})
-P(A_{\mathbf x,\mathbf u})|
\leq E_n(P).
\]
Using the elementary inequality
\[
\left|\min_j a_j-\min_j b_j\right|
\leq\max_j|a_j-b_j|,
\]
we obtain
\[
\begin{aligned}
&|D_{\widehat P_n,k}(\mathbf x)
-D_{P,k}(\mathbf x)|\\
&\quad\leq
\max_{1\leq j\leq k}
|\widehat P_n(A_{\mathbf x,U_j})
-P(A_{\mathbf x,U_j})|\\
&\quad\leq E_n(P).
\end{aligned}
\]
Taking the supremum over $\mathbf x$ gives
\[
\|D_{\widehat P_n,k}-D_{P,k}\|_\infty
\leq E_n(P).
\]
The inequality holds simultaneously for every
$k\geq1$ and every collection of directions.

The class of half-spaces in $\mathbb R^d$ has
VC dimension $d+1$. Since $d$ is fixed,
the standard VC empirical-process bound implies
\[
E_n(P)=O_p(n^{-1/2}).
\]
Consequently,
\[
\|D_{\widehat P_n,k}-D_{P,k}\|_\infty
=O_p(n^{-1/2})
\]
uniformly over $k$. This establishes \eqref{eq:random-depth-empirical-error}.
\end{proof}

\begin{proof}[Proof of \eqref{eq:Tks_approx}]
Let $k=k_n$, and define
\[
\Delta_n(\mathbf x)
=
D_{\mathcal X}(\mathbf x)-D_{F_0}(\mathbf x),
\]
\[
\Delta_{n,k}(\mathbf x)
=
D_{\mathcal X,k}(\mathbf x)-D_{F_0,k}(\mathbf x).
\]
Write
\[
\varepsilon_{n,k}
=
\|D_{\mathcal X,k}-D_{\mathcal X}\|_\infty
+
\|D_{F_0,k}-D_{F_0}\|_\infty.
\]
The reverse triangle inequality implies
\[
\|\Delta_{n,k}-\Delta_n\|_\infty
\leq\varepsilon_{n,k}.
\]

\paragraph{Proof of the KS bound.}
Consider the exact-depth and random-depth
statistics evaluated over the same domain,
\[
T_n^{KS}
=
\sqrt n\sup_{\mathbf x\in\mathbb R^d}
|\Delta_n(\mathbf x)|,
\]
\[
\widetilde T_{n,k}^{KS}
=
\sqrt n\sup_{\mathbf x\in\mathbb R^d}
|\Delta_{n,k}(\mathbf x)|.
\]
For any bounded functions $f$ and $g$,
\[
\left|
\sup_{\mathbf x}|f(\mathbf x)|
-\sup_{\mathbf x}|g(\mathbf x)|
\right|
\leq\|f-g\|_\infty.
\]
Therefore,
\[
\begin{aligned}
|\widetilde T_{n,k}^{KS}-T_n^{KS}|
&\leq
\sqrt n\|\Delta_{n,k}-\Delta_n\|_\infty\\
&\leq\sqrt n\,\varepsilon_{n,k}.
\end{aligned}
\]
This proves \eqref{eq:Tks_approx}.
\end{proof}

\begin{proof}[Proof of \eqref{eq:Tcvm_approx}]
Define
\[
T_n^{CvM}
=
n\int\Delta_n^2(\mathbf x)\,dF_0(\mathbf x)
\]
and
\[
\widetilde T_{n,k}^{CvM}
=
n\int\Delta_{n,k}^2(\mathbf x)
\,dF_0(\mathbf x).
\]
The difference-of-squares identity yields
\[
\begin{aligned}
&|\Delta_{n,k}^2(\mathbf x)-\Delta_n^2(\mathbf x)|\\
&\quad=
|\Delta_{n,k}(\mathbf x)-\Delta_n(\mathbf x)|
|\Delta_{n,k}(\mathbf x)+\Delta_n(\mathbf x)|.
\end{aligned}
\]
Furthermore,
\[
|\Delta_{n,k}(\mathbf x)|
\leq|\Delta_n(\mathbf x)|+\varepsilon_{n,k}.
\]
Consequently,
\[
\begin{aligned}
&|\Delta_{n,k}^2(\mathbf x)-\Delta_n^2(\mathbf x)|\\
&\quad\leq
\varepsilon_{n,k}
\left(2\|\Delta_n\|_\infty+\varepsilon_{n,k}\right).
\end{aligned}
\]
Integrating with respect to $F_0$ gives
\[
\begin{aligned}
|\widetilde T_{n,k}^{CvM}-T_n^{CvM}|
&\leq
n\int
|\Delta_{n,k}^2-\Delta_n^2|\,dF_0\\
&\leq
n\varepsilon_{n,k}
\left(2\|\Delta_n\|_\infty+\varepsilon_{n,k}\right).
\end{aligned}
\]
This proves \eqref{eq:Tcvm_approx}.
\end{proof}

\bibliographystyle{unsrtnat}
\bibliography{cas-refs}

\begin{thebibliography}{38}
\providecommand{\natexlab}[1]{#1}
\providecommand{\url}[1]{\texttt{#1}}
\expandafter\ifx\csname urlstyle\endcsname\relax
  \providecommand{\doi}[1]{doi: #1}\else
  \providecommand{\doi}{doi: \begingroup \urlstyle{rm}\Url}\fi

\bibitem[Paraschiv-Ionescu et~al.(2013)Paraschiv-Ionescu, Buchser, and Aminian]{paraschiv2013unraveling}
Anisoara Paraschiv-Ionescu, Eric Buchser, and Kamiar Aminian.
\newblock Unraveling dynamics of human physical activity patterns in chronic pain conditions.
\newblock \emph{Scientific reports}, 3\penalty0 (1):\penalty0 1--10, 2013.

\bibitem[Newland et~al.(2016)Newland, Parade, Dickstein, and Seifer]{newland2016goodness}
Rebecca~P Newland, Stephanie~H Parade, Susan Dickstein, and Ronald Seifer.
\newblock Goodness of fit between prenatal maternal sleep and infant sleep: Associations with maternal depression and attachment security.
\newblock \emph{Infant behavior and development}, 44:\penalty0 179--188, 2016.

\bibitem[Daniel(1990)]{daniel1990kolmogorov}
Wayne~W Daniel.
\newblock Kolmogorov--smirnov one-sample test.
\newblock \emph{Applied nonparametric statistics}, 2, 1990.

\bibitem[Anderson(1962)]{anderson1962distribution}
Theodore~W Anderson.
\newblock On the distribution of the two-sample cramer-von mises criterion.
\newblock \emph{The Annals of Mathematical Statistics}, pages 1148--1159, 1962.

\bibitem[Anderson and Darling(1952)]{anderson1952asymptotic}
Theodore~W Anderson and Donald~A Darling.
\newblock Asymptotic theory of certain" goodness of fit" criteria based on stochastic processes.
\newblock \emph{The annals of mathematical statistics}, pages 193--212, 1952.

\bibitem[Gnanadesikan(2011)]{gnanadesikan2011methods}
Ram Gnanadesikan.
\newblock \emph{Methods for statistical data analysis of multivariate observations}.
\newblock John Wiley \& Sons, 2011.

\bibitem[Chambers et~al.(2018)Chambers, Cleveland, Kleiner, and Tukey]{chambers2018graphical}
John~M Chambers, William~S Cleveland, Beat Kleiner, and Paul~A Tukey.
\newblock \emph{Graphical methods for data analysis}.
\newblock Chapman and Hall/CRC, 2018.

\bibitem[Lorenz(1905)]{lorenz1905methods}
Max~O Lorenz.
\newblock Methods of measuring the concentration of wealth.
\newblock \emph{Publications of the American statistical association}, 9\penalty0 (70):\penalty0 209--219, 1905.

\bibitem[Paulson et~al.(1987)Paulson, Roohan, and Sullo]{paulson1987some}
AS~Paulson, P~Roohan, and Pasquale Sullo.
\newblock Some empirical distribution function tests for multivariate normality.
\newblock \emph{Journal of Statistical Computation and Simulation}, 28\penalty0 (1):\penalty0 15--30, 1987.

\bibitem[Koziol(1982)]{koziol1982class}
James~A Koziol.
\newblock A class of invariant procedures for assessing multivariate normality.
\newblock \emph{Biometrika}, 69\penalty0 (2):\penalty0 423--427, 1982.

\bibitem[Doornik and Hansen(2008)]{doornik2008omnibus}
Jurgen~A Doornik and Henrik Hansen.
\newblock An omnibus test for univariate and multivariate normality.
\newblock \emph{Oxford bulletin of economics and statistics}, 70:\penalty0 927--939, 2008.

\bibitem[Henze and Zirkler(1990)]{henze1990class}
N~Henze and B~Zirkler.
\newblock A class of invariant consistent tests for multivariate normality.
\newblock \emph{Communications in statistics-Theory and Methods}, 19\penalty0 (10):\penalty0 3595--3617, 1990.

\bibitem[Royston(1992)]{royston1992approximating}
Patrick Royston.
\newblock Approximating the shapiro-wilk w-test for non-normality.
\newblock \emph{Statistics and computing}, 2\penalty0 (3):\penalty0 117--119, 1992.

\bibitem[Dzaparidze and Nikulin(1975)]{dzaparidze1975modification}
KO~Dzaparidze and MS~Nikulin.
\newblock On a modification of the standard statistics of pearson.
\newblock \emph{Theory of Probability \& Its Applications}, 19\penalty0 (4):\penalty0 851--853, 1975.

\bibitem[Dhar et~al.(2014)Dhar, Chakraborty, and Chaudhuri]{dhar2014comparison}
Subhra~Sankar Dhar, Biman Chakraborty, and Probal Chaudhuri.
\newblock Comparison of multivariate distributions using quantile–quantile plots and related tests.
\newblock \emph{Bernoulli}, 20\penalty0 (3):\penalty0 1484--1506, 2014.
\newblock \doi{10.3150/13-BEJ530}.

\bibitem[Tukey(1975)]{tukey1975mathematics}
John~W Tukey.
\newblock Mathematics and the picturing of data.
\newblock In \emph{Proceedings of the international congress of mathematicians}, volume~2, pages 523--531, 1975.

\bibitem[Liu et~al.(1999)Liu, Parelius, and Singh]{liu1999multivariate}
Regina~Y. Liu, Jesse~M. Parelius, and Kesar Singh.
\newblock Multivariate analysis by data depth: descriptive statistics, graphics and inference, (with discussion and a rejoinder by liu and singh).
\newblock \emph{Ann. Statist.}, 27\penalty0 (3):\penalty0 783--858, 1999.
\newblock \doi{https://doi.org/10.1214/aos/1018031260}.

\bibitem[Nagy(2021)]{nagy2021characterize}
Stanislav Nagy.
\newblock Halfspace depth does not characterize probability distributions.
\newblock \emph{Statistical Papers}, 62\penalty0 (3):\penalty0 1135--1139, 2021.
\newblock \doi{10.1007/s00362-019-01130-x}.

\bibitem[{R Core Team}(2025)]{R}
{R Core Team}.
\newblock \emph{R: A Language and Environment for Statistical Computing}.
\newblock R Foundation for Statistical Computing, Vienna, Austria, 2025.
\newblock URL \url{https://www.R-project.org/}.

\bibitem[Dyckerhoff and Mozharovskyi(2016)]{dyckerhoff2016exact}
Rainer Dyckerhoff and Pavlo Mozharovskyi.
\newblock Exact computation of the halfspace depth.
\newblock \emph{Computational Statistics \& Data Analysis}, 98:\penalty0 19--30, 2016.

\bibitem[Cuesta-Albertos and Nieto-Reyes(2008)]{cuesta2008random}
Juan~Antonio Cuesta-Albertos and Alicia Nieto-Reyes.
\newblock The random tukey depth.
\newblock \emph{Computational Statistics \& Data Analysis}, 52\penalty0 (11):\penalty0 4979--4988, 2008.

\bibitem[Nagy et~al.(2020)Nagy, Dyckerhoff, and Mozharovskyi]{nagy2020uniform}
Stanislav Nagy, Rainer Dyckerhoff, and Pavlo Mozharovskyi.
\newblock Uniform convergence rates for the approximated halfspace and projection depth.
\newblock 2020.

\bibitem[Donoho and Gasko(1992)]{donoho1992breakdown}
David~L Donoho and Miriam Gasko.
\newblock Breakdown properties of location estimates based on halfspace depth and projected outlyingness.
\newblock \emph{The Annals of Statistics}, pages 1803--1827, 1992.

\bibitem[Struyf and Rousseeuw(1999)]{struyf1999halfspace}
Anja~J Struyf and Peter~J Rousseeuw.
\newblock Halfspace depth and regression depth characterize the empirical distribution.
\newblock \emph{Journal of Multivariate Analysis}, 69\penalty0 (1):\penalty0 135--153, 1999.

\bibitem[Nagy et~al.(2019)Nagy, Sch\"utt, and Werner]{MR3973130}
Stanislav Nagy, Carsten Sch\"utt, and Elisabeth~M. Werner.
\newblock Halfspace depth and floating body.
\newblock \emph{Stat. Surv.}, 13:\penalty0 52--118, 2019.
\newblock ISSN 1935-7516.
\newblock \doi{10.1214/19-ss123}.
\newblock URL \url{https://doi.org/10.1214/19-ss123}.

\bibitem[Laketa and Nagy(2021)]{laketa2021reconstruction}
Petra Laketa and Stanislav Nagy.
\newblock Reconstruction of atomic measures from their halfspace depth.
\newblock \emph{Journal of Multivariate Analysis}, 183:\penalty0 104727, 2021.

\bibitem[Azzalini and Valle(1996)]{azzalini1996multivariate}
Adelchi Azzalini and A~Dalla Valle.
\newblock The multivariate skew-normal distribution.
\newblock \emph{Biometrika}, 83\penalty0 (4):\penalty0 715--726, 1996.
\newblock \doi{https://doi.org/10.1093/biomet/83.4.715}.

\bibitem[Sidak et~al.(1999)Sidak, Sen, and Hajek]{sidak1999theory}
Zbynek Sidak, Pranab~K Sen, and Jaroslav Hajek.
\newblock \emph{Theory of rank tests}.
\newblock Academic press, 1999.

\bibitem[Dhar et~al.(2019)Dhar, Kundu, and Das]{8766871}
Subhra~Sankar Dhar, Debasis Kundu, and Ujjwal Das.
\newblock Tests for the parameters of chirp signal model.
\newblock \emph{IEEE Transactions on Signal Processing}, 67\penalty0 (16):\penalty0 4291--4301, 2019.
\newblock \doi{10.1109/TSP.2019.2928996}.

\bibitem[Fang and Santos(2019)]{fang2019inference}
Zheng Fang and Andres Santos.
\newblock Inference on directionally differentiable functions.
\newblock \emph{The Review of Economic Studies}, 86\penalty0 (1):\penalty0 377--412, 2019.

\bibitem[van~der Vaart(1998)]{vanderVaart1998}
A.~W. van~der Vaart.
\newblock \emph{Asymptotic Statistics}, volume~3 of \emph{Cambridge Series in Statistical and Probabilistic Mathematics}.
\newblock Cambridge University Press, 1998.
\newblock \doi{10.1017/CBO9780511802256}.

\bibitem[Webster(1977)]{webster1977spectral}
R~Webster.
\newblock Spectral analysis of gilgai soil.
\newblock \emph{Soil Research}, 15\penalty0 (3):\penalty0 191--204, 1977.
\newblock \doi{https://doi.org/10.1071/SR9770191}.

\bibitem[Venables and Ripley(2002)]{venables.ripley:modern}
W.~N. Venables and B.~D. Ripley.
\newblock \emph{Modern Applied Statistics with S}.
\newblock Springer, New York, fourth edition, 2002.
\newblock URL \url{http://www.stats.ox.ac.uk/pub/MASS4}.
\newblock ISBN 0-387-95457-0.

\bibitem[Rousseeuw and Ruts(1996)]{rousseeuw1996algorithm}
Peter~J. Rousseeuw and Ida Ruts.
\newblock Algorithm as 307: Bivariate location depth.
\newblock \emph{Journal of the Royal Statistical Society. Series C (Applied Statistics)}, 45\penalty0 (4):\penalty0 516--526, 1996.
\newblock ISSN 00359254, 14679876.
\newblock \doi{https://doi.org/10.2307/2986073}.

\bibitem[Ruts and Rousseeuw(1996)]{ruts1996computing}
Ida Ruts and Peter~J. Rousseeuw.
\newblock Computing depth contours of bivariate point clouds.
\newblock \emph{Computational Statistics \& Data Analysis}, 23\penalty0 (1):\penalty0 153 -- 168, 1996.
\newblock ISSN 0167-9473.
\newblock \doi{https://doi.org/10.1016/S0167-9473(96)00027-8}.
\newblock Classification.

\bibitem[Rousseeuw and Struyf(1998)]{rousseeuw1998computing}
Peter~J Rousseeuw and Anja Struyf.
\newblock Computing location depth and regression depth in higher dimensions.
\newblock \emph{Statistics and Computing}, 8\penalty0 (3):\penalty0 193--203, 1998.
\newblock ISSN 0960-3174.
\newblock \doi{https://doi.org/10.1023/A:1008945009397}.

\bibitem[Zuo(2019)]{zuo2019new}
Yijun Zuo.
\newblock A new approach for the computation of halfspace depth in high dimensions.
\newblock \emph{Communications in Statistics-Simulation and Computation}, 48\penalty0 (3):\penalty0 900--921, 2019.

\bibitem[Dyckerhoff et~al.(2021)Dyckerhoff, Mozharovskyi, and Nagy]{dyckerhoff2021approximate}
Rainer Dyckerhoff, Pavlo Mozharovskyi, and Stanislav Nagy.
\newblock Approximate computation of projection depths.
\newblock \emph{Computational Statistics \& Data Analysis}, 157:\penalty0 107166, 2021.

\end{thebibliography}
\end{document}